\documentclass[12pt,english]{article}
\usepackage{iftex}
\ifPDFTeX
\pdfoutput=1
\fi

\usepackage[utf8]{inputenc}
\usepackage[T1]{fontenc}
\usepackage{lmodern}
\usepackage{comment}

\usepackage{amsmath}
\usepackage{amssymb}
\usepackage{amsfonts}
\usepackage{mathtools}
\usepackage{mathrsfs}
\usepackage{bm}
\usepackage{stmaryrd}
\usepackage{tensor}
\usepackage{autobreak}
\usepackage{dsfont}
\mathtoolsset{centercolon}
\allowdisplaybreaks

\usepackage{cite}
\usepackage{graphicx}
\usepackage{multirow}
\usepackage{booktabs}
\usepackage{siunitx}
\graphicspath{{figures/}}
\usepackage[hang,flushmargin]{footmisc}
\usepackage{relsize}
\usepackage{enumitem}
\setlist{noitemsep, topsep=2pt}
\usepackage[dvipsnames]{xcolor}
\usepackage{tikz}
\usepackage{import}

\usepackage{tocloft}
\usepackage{etoolbox}
\usepackage{xurl}
\usepackage[unicode=true,bookmarks=true,bookmarksnumbered=false,
  bookmarksopen=false,breaklinks=false,pdfborder={0 0 1},backref=false,
  colorlinks=true]{hyperref}
\hypersetup{
    colorlinks=true,
    linkcolor=blue,
    urlcolor=blue,
    citecolor=blue
}

\makeatletter
\pretocmd{\l@section}{\hypersetup{linkcolor=black}}{}{}
\apptocmd{\l@section}{\hypersetup{linkcolor=blue}}{}{}
\pretocmd{\l@subsection}{\hypersetup{linkcolor=black}}{}{}
\apptocmd{\l@subsection}{\hypersetup{linkcolor=blue}}{}{}
\makeatother

\usepackage{cleveref}
\crefname{figure}{Fig.}{Figs.}
\Crefname{figure}{Fig.}{Figs.}
\crefname{equation}{Eq.}{Eqs.}
\Crefname{equation}{Eq.}{Eqs.}
\crefname{section}{Section}{Sections}
\Crefname{section}{Section}{Sections}

\newcommand{\dd}{\mathrm{d}}
\newcommand{\pair}[1]{\langle #1\rangle}

\newcommand{\g}{\mathsf{g}}

\newcommand{\Id}{\mathds{1}}
\newcommand{\bs}[1]{\boldsymbol{#1}}
\newcommand{\eps}{\varepsilon}
\newcommand{\rd}{\mathrm{d}}

\newcommand{\cv}[2]{\left(\begin{smallmatrix}#1\\#2\end{smallmatrix}\right)}
\DeclareMathOperator{\Res}{Res}

\newcommand{\sm}[1]{\textcolor{magenta}{\bf [SM: #1]}}

\begin{document}
\hypersetup{citecolor=blue,linkcolor=blue,urlcolor=blue}
\interfootnotelinepenalty=10000
\baselineskip=18pt
\vspace*{1cm}
\thispagestyle{empty}

\begin{center}
{\LARGE \bf
Gravitational Radiation from Extreme-Mass-Ratio Encounters\\ to All Orders in Velocity \\
}
\bigskip\vspace{1cm}{
{\large Sara Maggio,
Julio Parra-Martinez,
and Davide Usseglio}
} \\[7mm]
{\textit{Institut des Hautes \'Etudes Scientifiques, 91440 Bures-sur-Yvette, France}}
\end{center}

\bigskip
\centerline{\large\bf Abstract}
\begin{quote} \small
We present the first analytic self-force calculation of a gravitational
waveform with full velocity dependence. For a compact object scattering
off a Schwarzschild black hole, we compute the quadrupolar waveform in
retarded time at first order in the mass ratio. Our expansion in
Newton's constant $G$ at fixed incoming velocity $v$ extends through
sixth post-Minkowskian (PM) order, corresponding to five loops in a
scattering amplitude calculation. After integrating over frequency,
we use twisted cohomology to reduce the solution to eight master integrals at all PM orders, and
we evaluate them by solving canonical differential equations. Using the high perturbative orders at our disposal,
we find a differential factorization of the 6PM waveform in the time domain that resums the effects
of tails, orbital deflection, long-range wave propagation and time delays. Our approach opens the door to
systematic analytic self-force calculations of relativistic scattering, without requiring
a slow-motion expansion.
\end{quote}
\vfill
\noindent\today
\setcounter{footnote}{0}
\newpage
\tableofcontents

\newpage

\section{Introduction}
\label{sec:intro}

Models of the gravitational waves from coalescing black holes
and neutron stars~\cite{LIGOScientific:2016aoc,LIGOScientific:2017vwq}
rely on the post-Newtonian (PN) expansion in weak fields and
slow motion~\cite{Blanchet:2024mnz} to describe the
inspiral phase of the coalescence~\cite{Pompili:2023tna,LISAConsortiumWaveformWorkingGroup:2023arg}.
In a non-virialized scattering encounter, however, at
sufficiently large impact parameters, the binary components can undergo a small
deflection even at relativistic velocities. This is the setting of the post-Minkowskian (PM) expansion~\cite{Bel:1981be,Westpfahl:1985tsl,Bjerrum-Bohr:2022blt},
which treats the weak field at arbitrary incoming velocity.
The scattering regime is far from academic, as  observables for unbound motion can be used to construct the effective-one-body
Hamiltonian for the bound inspiral~\cite{Buonanno:1998gg,Damour:2016gwp,Damour:2017zjx,Buonanno:2024byg} and can often be directly related to the bound-motion observables relevant for experiment~\cite{Kalin:2019rwq,Kalin:2019inp,Cho:2021arx,Kalin:2026mtb,Adamo:2024oxy}.

A variety of methods can be used to understand relativistic gravitational scattering.
Recent advances in scattering amplitudes~\cite{Kosower:2018adc,Bern:2019nnu,Herrmann:2021lqe,Herrmann:2021tct,Bern:2021dqo,Bern:2021yeh}
and worldline methods~\cite{Damour:1992we,Damour:1995kt,Damour:1998jk,Goldberger:2004jt,Porto:2005ac,Kalin:2020mvi,Kalin:2020fhe,Mogull:2020sak,Dlapa:2021npj,Dlapa:2021vgp,Jakobsen:2022psy,Kalin:2022hph,Dlapa:2022lmu,Dlapa:2023hsl,Jakobsen:2023ndj,Jakobsen:2023hig,Dlapa:2024cje}
have pushed calculations of the scattering angle~\cite{Driesse:2024xad,Bern:2025wyd,Driesse:2026qiz,Bern:2026oqp,Dlapa:2025biy,Dlapa:2026oyq,Bern:2026ygf}
and the total radiated energy-momentum~\cite{Driesse:2024feo,Bern:2026ygf}
for two nonspinning black holes to fifth PM order. At arbitrary mass ratio, the waveform is known with full velocity
dependence at leading~\cite{Kovacs:1977uw,Kovacs:1978eu,Jakobsen:2021smu,Mougiakakos:2021ckm,Jakobsen:2021lvp,Cristofoli:2021vyo,DeAngelis:2023lvf,DeAngelis:2026kew}
and next-to-leading order~\cite{Brandhuber:2023hhy,Herderschee:2023fxh,Elkhidir:2023dco,Georgoudis:2023lgf,Caron-Huot:2023vxl,Georgoudis:2023eke,Bini:2024rsy,Brunello:2025eso,Heissenberg:2025fcr}.\footnote{For a massless particle of
energy $E$ scattering off a body of mass $m\ll E$, the waveform
has been obtained to all orders in $G$ at leading order in
$m/E$~\cite{Bohnenblust:2026ujk,Bohnenblust:2026ate}. For two massless particles, see Ref.~\cite{Rosi:2026zjp}.}
In the multipolar post-Minkowskian formalism~\cite{Blanchet:1985sp}, one can go to
higher orders in $G$ by also expanding in velocity~\cite{Bini:2023fiz,Bini:2024ijq,Bini:2026dvn,Bini:2026oct}.
Using the in-in worldline formalism, Brunello et al.~\cite{Brunello:2026gii}
recently computed the $G^4$ waveform through relative 6.5PN order.

When one body is much lighter than the other, the natural expansion is in the mass ratio treated by gravitational self-force
(GSF) theory. At first order in the mass ratio, the problem reduces to solving the linear
Teukolsky equation for the perturbations of a black hole spacetime sourced by a particle on a geodesic~\cite{Mino:1996nk,Poisson:2011nh,Barack:2009ux,Pound:2021qin,Teukolsky:1973ha,Teukolsky:1974yv}.
While this problem can be solved numerically at arbitrary
velocity~\cite{Hopper:2017qus,Long:2021ufh,Warburton:2025ymy} (see also Refs.~\cite{Barack:2022pde,Barack:2023oqp,Whittall:2023xjp,Long:2024ltn} for the scalar case),
analytic GSF calculations of scattering waveforms have so far
relied on the weak-field (PM) and slow-velocity (PN) expansions. Indeed, extending the methods
developed for bound orbits~\cite{Mano:1996vt,Mano:1996mf,Sasaki:2003xr,Fujita:2012cm,Bini:2013zaa,Bini:2013rfa,Kavanagh:2015lva}
to scattering~\cite{Bini:2024icd,Geralico:2025rof,Geralico:2026kbm,Geralico:2026efi,Geralico:2026jit}
has made it possible to compute the quadrupolar waveform for scattering encounters through
10PM, with each coefficient given as a velocity series through
20PN~\cite{Kavanagh:2026tdw}.

In this work we extend the methods of Ref.~\cite{Kavanagh:2026tdw} to
compute the PM coefficients analytically at arbitrary velocity at leading order in the mass ratio.
As a demonstration of our approach, we obtain the quadrupolar waveform of a compact object scattering off a Schwarzschild
black hole at
first order in the mass ratio through 6PM, corresponding to five loops in
a scattering amplitude calculation. Furthermore, comparing successive orders,
we uncover a \emph{differential factorization} common to all three
quadrupolar modes through 6PM. It determines part of each PM
coefficient from lower-order coefficients and their derivatives
with respect to retarded time. The key ideas that enable these computations are the use of an integral representation of the radial Teukolsky
solutions~\cite{Cipriani:2025ikx,Cipriani:2026xmx,Cipriani:2026cuj}, which allows us to
perform the Fourier transform to retarded time without expanding
in velocity, as well as an integration strategy using integration-by-parts (IBP) relations~\cite{Tkachov:1981wb,Chetyrkin:1981qh}, finite-field methods~\cite{vonManteuffel:2014ixa,Peraro:2016,Parra-Martinez:2026gwu} and differential equations for master integrals~\cite{Kotikov:1990kg,Remiddi:1997ny,Henn:2013pwa}, inspired by the methods of scattering amplitudes~\cite{Brunello:2024ibk,Brunello:2025rdh} and already used in part in the PM/PN expansion of Ref.~\cite{Kavanagh:2026tdw}.
Notably, the class of integrals that yield the waveform to all PM orders
can be conveniently organized and computed using the language of twisted cohomology~\cite{Mizera:2017rqa,Mastrolia:2018uzb,Frellesvig:2019kgj,Duhr:2025xyy}.

The complete analytic expressions for the quadrupolar waveform and
its factorized remainder through 6PM, together with Mathematica
notebooks illustrating their use, are available in a dedicated GitHub
repository\footnote{We also attach to the present manuscript the same results in a compact Parquet format with the appropriate scripts and instructions for extracting the full expressions.}~\cite{github_repo}. We chose to restrict our computations to 6PM not because our computational method reaches a limitation at this order,
but rather because the expressions of the result are large and become hard to store and share.

This paper is organized as follows. In Sec.~\ref{sec:setup} we set up
the scattering problem and derive the PM expansion of the radial
Teukolsky solutions. In Sec.~\ref{sec:waveform} we perform the Fourier
transform to retarded time and reduce the source integrals to eight
master integrals, which we evaluate by solving canonical differential
equations. In Sec.~\ref{sec:results} we present the quadrupolar waveform
through 6PM, analyze its structure and compare it with its PN expansion. In
Sec.~\ref{sec:factorized} we show how the differential factorization
relates successive PM orders. We conclude in
Sec.~\ref{sec:conclusions}. Appendix~\ref{app:twisted_cohomology}
gives an introduction to twisted cohomology and its use in our problem.
We give explicit expressions for the waveform and its remainder at low
PM orders in Appendix~\ref{app:explicit-results} and explain how we compute the
contribution of the outgoing solution at 5PM and 6PM in
Appendix~\ref{sec:outgoing}.

\section{Setup and radial Teukolsky solutions}
\label{sec:setup}

We consider a point particle of mass $\mu$ scattering off a Schwarzschild
black hole of mass $M$, with incoming speed $v$ and impact parameter $b$.
We write $\gamma=1/\sqrt{1-v^2}$ and set $c=1$.
At first order in $\mu/M$, the particle follows an unbound geodesic
of the background and sources a linear gravitational perturbation.

We work in the black hole's rest frame with the orbit in the equatorial
plane. We set the Schwarzschild time $t_{\rm S}$ to zero at closest
approach. In the \emph{source frame}, the particle then lies on the
positive $x$-axis and moves in the positive $y$-direction.

At future null infinity we use the retarded time $u=t_{\rm S}-r_*$,
where
$r_*=r+2GM\log(r/(2GM)-1)$ is the tortoise coordinate.
We define the PM expansion parameter $\g$ and the dimensionless
retarded time $U$ by
\begin{equation}
 \g=\frac{GM}{bv^2},\qquad U=\frac{\gamma v u}{b}.
\end{equation}
At fixed $b$ and $v$, we expand the strain in powers of $\g$
after factoring out $G\mu$. The $n$PM term in the strain is
therefore of order $G^{n+1}$, up to logarithms.

To rationalize the square roots that appear in the waveform,
we introduce
\begin{equation}\label{eq:kinematic-variables}
 x=\sqrt{\frac{1-v}{1+v}},\qquad
 t=U+\sqrt{1+U^2}.
\end{equation}
In these variables,
\begin{equation}
 \sqrt{1-v^2}=\frac{2x}{1+x^2},\qquad
 \sqrt{1+U^2}=\frac{1}{2}\left(t+\frac{1}{t}\right).
\end{equation}
For $0<v<1$ we have $0<x<1$ and $t>0$. The limits
$u\to-\infty$ and $u\to+\infty$ correspond to $t\to0^+$
and $t\to\infty$, respectively.

\subsection{Scattering waveform at first order in the mass ratio}
\label{sec:frames}

In the Teukolsky formalism the Weyl scalar $\psi_4$ describes the
radiation. We choose its sign and normalization so that at future
null infinity $\psi_4\to\tfrac12(\ddot h_+-i\ddot h_\times)$.
Here $h_+$ and $h_\times$ are the two strain polarizations and
dots denote derivatives with respect to $u$. We specify
the observation direction by the polar angle $\theta$ and azimuth
$\phi$. We use orthonormal spin-weighted spherical harmonics with
the Condon--Shortley phase and azimuthal dependence $e^{im\phi}$.
The mode decomposition is
\begin{equation}
 \psi_4=\frac{1}{r^4}\sum_{\ell,m}
 \int\frac{\dd\omega}{2\pi}\,
 R_{\ell m\omega}(r)\,
 {}_{-2}Y_{\ell m}(\theta,\phi)e^{-i\omega t_{\rm S}},
\end{equation}
where $\ell\geq2$ and $-\ell\leq m\leq\ell$.
The radial modes satisfy
\begin{equation}\label{eq:teuk}
 \Delta^2\frac{\dd}{\dd r}
 \left(\frac{1}{\Delta}\frac{\dd R_{\ell m\omega}}{\dd r}\right)
 +V_\ell(r)R_{\ell m\omega}=T_{\ell m\omega}(r),
\end{equation}
with $\Delta=r(r-2GM)$ and
\begin{equation}
 V_\ell(r)=
 \frac{\omega^2r^4+4i\omega(r-GM)r^2}{\Delta}
 -8i\omega r-(\ell-1)(\ell+2).
\end{equation}
The homogeneous equation is of confluent Heun type, with regular
singular points at $r=0,2GM$ and an irregular singular point at infinity.
The source follows from the particle's stress-energy tensor projected
onto the Kinnersley tetrad \cite{Pound:2021qin,Sasaki:2003xr}.
It contains radial delta functions and their first two derivatives
supported on the orbit, weighted by spin-weighted spherical harmonics
and their angular derivatives evaluated at the equator.

We suppress the mode labels henceforth. Let $R^{\rm in}$ be purely ingoing at
the horizon and $R^{\rm up}$ purely outgoing at infinity. The
retarded radial Green function is
\begin{equation}\label{eq:green}
 \mathcal G(r,r')
 =\frac{R^{\rm in}(r_<)R^{\rm up}(r_>)}
 {\mathcal W\Delta(r')^2},
\end{equation}
where $r_<=\min(r,r')$, $r_>=\max(r,r')$ and
$\mathcal W=(R^{\rm in}\partial_r R^{\rm up}-R^{\rm up}\partial_r R^{\rm in})/\Delta(r)$
is the constant Wronskian. The Green function is invariant under
rescaling either homogeneous solution. It is continuous at $r=r'$,
where its radial derivative has the jump
\begin{equation}
\left.\partial_r\mathcal G\right|_{r'^+}
 -\left.\partial_r\mathcal G\right|_{r'^-}
 =\frac{1}{\Delta(r')}.
\end{equation}
The retarded solution of Eq.~\eqref{eq:teuk} is
\begin{equation}
 R(r)=\int_{2GM}^{\infty}\!\dd r'\,\mathcal G(r,r')T(r').
\end{equation}

The outgoing solution behaves as
\begin{equation}
 R^{\rm up}(r)\sim C^{\rm trans}r^3e^{i\omega r_*},
 \qquad r\to\infty,
\end{equation}
and the outgoing amplitude is
\begin{equation}\label{eq:Z-infinity}
 Z^\infty_{\ell m\omega}
 =\frac{C^{\rm trans}_{\ell m\omega}}{\mathcal W_{\ell m\omega}}
 \int_{2GM}^{\infty}\!\dd r'\,
 \frac{R^{\rm in}_{\ell m\omega}(r')T_{\ell m\omega}(r')}
 {\Delta(r')^2}.
\end{equation}
Thus the radiation at future null infinity is
\begin{equation}
 \psi_4\sim\frac{1}{r}\sum_{\ell,m}
 \int\frac{\dd\omega}{2\pi}\,
 Z^\infty_{\ell m\omega}\,
 {}_{-2}Y_{\ell m}(\theta,\phi)e^{-i\omega u}.
\end{equation}
We integrate $2\psi_4$ twice in retarded time, setting the strain and
its first derivative to zero as $u\to-\infty$. We denote the coefficient
of ${}_{-2}Y_{\ell m}(\theta,\phi)$ in $h_+-ih_\times$ by $h_{\ell m}(u)$.

\subsection{Homogeneous solutions in the PM expansion}
\label{sec:homogeneous}

To evaluate the source integral in Eq.~\eqref{eq:Z-infinity} at
arbitrary velocity, we need the homogeneous solutions expanded in
$GM\omega$ at fixed $\omega r$. We use the representation of
Refs.~\cite{Cipriani:2025ikx,Cipriani:2026xmx} and set
\begin{equation}
 X=4iGM\omega,\qquad Y=2i\omega r.
\end{equation}
The renormalized angular momentum $\nu=\nu(X)$ of the
Mano--Suzuki--Takasugi (MST) formalism satisfies
$\nu=\ell+\mathcal O(X^2)$. For the quadrupole,
\begin{equation}
 \nu=2+\frac{107}{840}X^2+\mathcal O(X^4).
\end{equation}
We denote by $R_\rho$, with $\rho=\pm1$, a basis of two independent
far-zone solutions of the homogeneous radial Teukolsky equation.
The replacement $\nu\to-\nu-1$ exchanges the two branches.
In Sec.~\ref{sec:branch-matching} we combine them
to obtain $R^{\rm in}$ and $R^{\rm up}$.

To express both branches in terms of the Kummer function
${}_1F_1(p;q;Y)$, we introduce the common prefactor $\mathcal F$
and the branch-dependent parameters $p$ and $q$,
\begin{equation}\label{eq:cipriani-homogeneous}
\begin{gathered}
 \mathcal F=e^{-Y/2}
 \left(1-\frac{X}{Y}\right)^{2-X/2}Y^{-1-X/2},\\
 p=\tfrac52-\rho(\nu+\tfrac12)+\tfrac X2,\qquad q=1-\rho(2\nu+1).
\end{gathered}
\end{equation}
The coefficients $P_0$ and $\hat P_0$ multiply $Y^p\,{}_1F_1(p;q;Y)$
and its derivative with respect to $\log Y$, respectively,
\begin{equation}\label{eq:cipriani-radial}
 R_\rho(Y,X)=\mathcal F(Y,X)
 \left(P_0(Y,X)+\hat P_0(Y,X)Y\partial_Y\right)
 \left[Y^p\,{}_1F_1(p;q;Y)\right].
\end{equation}
Truncating at order $X^N$ gives two polynomials in $1/Y$,
\begin{equation}\label{eq:cipriani-polynomials}
\begin{aligned}
 P_0=1+\sum_{j=1}^{N}\sum_{k=0}^{j-1}
 c_{jk}(\nu,X)X^jY^{k-j},\qquad
 \hat P_0=\sum_{j=1}^{N}\sum_{k=0}^{j-1}
 \hat c_{jk}(\nu,X)X^jY^{k-j}.
\end{aligned}
\end{equation}
The homogeneous equation and its monodromy relation determine the
rational coefficients and $\nu(X)$~\cite{Cipriani:2026xmx}. Due to the non-trivial dependence of $p$ and $q$ on $X$, PM expanding
powers of $X$ and $Y$ with $X$-dependent exponents at fixed $Y$
generates $\log X$ and $\log Y$, including the logarithms in the
coefficients relating near- and far-zone solutions.

\begin{samepage}
For the Kummer function in Eq.~\eqref{eq:cipriani-radial} we use
Euler's integral representation,
\begin{equation}\label{eq:euler-kummer}
 {}_1F_1(p;q;Y)
 =\frac{\Gamma(q)}{\Gamma(p)\Gamma(q-p)}
 \int_0^1\!\dd\sigma\,e^{Y\sigma}\sigma^{p-1}(1-\sigma)^{q-p-1}.
\end{equation}
The integral in Eq.~\eqref{eq:euler-kummer} is the zeroth moment
$\mathcal I_0$ of the family
\begin{equation}\label{eq:homogeneous-euler-moments}
 \mathcal I_n(p,q;Y)
 =\int_0^1\!\dd\sigma\,
 e^{Y\sigma}\sigma^{p+n-1}(1-\sigma)^{q-p-1}.
\end{equation}
\end{samepage}
Outside the domain of convergence we define the moments by analytic
continuation in $p$ and $q$. For $R_+$ this step must precede the
expansion about $X=0$. Acting with $Y\partial_Y$ on $Y^p\mathcal I_0$
multiplies the integrand by $p+Y\sigma$, so only the first two
moments enter each branch,
\begin{equation}\label{eq:homogeneous-two-masters}
\begin{aligned}
 R_\rho
 =\mathcal F\,Y^p\frac{\Gamma(q)}{\Gamma(p)\Gamma(q-p)}\left[
 (P_0+p\hat P_0)\mathcal I_0
 +Y\hat P_0\mathcal I_1
 \right].
\end{aligned}
\end{equation}

Integrating the derivative of
$e^{Y\sigma}\sigma^{p+n}(1-\sigma)^{q-p}$ with respect to $\sigma$
from zero to one gives
\begin{equation}\label{eq:homogeneous-moment-recurrence}
 Y\mathcal I_{n+2}
 =(p+n)\mathcal I_n+(Y-q-n)\mathcal I_{n+1}.
\end{equation}
This recurrence reduces all higher moments to $\mathcal I_0$ and
$\mathcal I_1$. Differentiation with respect to the exponents of
$\sigma$ and $1-\sigma$ generates the $\log\sigma$ and $\log(1-\sigma)$
terms in the PM expansion.

\subsection{Boundary conditions and normalization of the radial solutions}
\label{sec:branch-matching}

To construct $R^{\rm in}$ for the Green function we must combine
$R_-$ and $R_+$ so that their outgoing waves cancel at the
horizon. Near the horizon each $R_\rho$ contains an ingoing wave
proportional to $\Delta^2e^{-i\omega r_*}$ and an outgoing wave.
The factors $g_\rho(X)$ in Eq.~(35) of Ref.~\cite{Cipriani:2026xmx}
relate the near- and far-zone normalizations. In terms of the
outgoing coefficients $F_\rho(X)$ we have
\begin{equation}\label{eq:horizon-connection-matrix}
 \left.g_\rho R_\rho\right|_{\rm out}
 \propto F_\rho e^{i\omega r_*},\qquad r\to2GM,
\end{equation}
where
\begin{equation}\label{eq:horizon-outgoing-coefficients}
 F_\rho
 =\frac{\Gamma\bigl(1+\rho(2\nu+1)\bigr)\Gamma(2-X)}
 {\Gamma\bigl(\tfrac12+\rho(\nu+\tfrac12)-\tfrac X2\bigr)
  \Gamma\bigl(\tfrac52+\rho(\nu+\tfrac12)-\tfrac X2\bigr)}\,.
\end{equation}
The proportionality factor in Eq.~\eqref{eq:horizon-connection-matrix}
is the same for both branches and cancels in their ratio.
Requiring a purely ingoing wave fixes $R^{\rm in}$ up to normalization,
\begin{equation}\label{eq:cipriani-connection}
\begin{gathered}
 R^{\rm in}\propto R_- -\beta_{\rm H}(X)R_+,\qquad
 \beta_{\rm H}(X)=\frac{g_+(X)}{g_-(X)}
          \frac{F_-(X)}{F_+(X)}\,.
\end{gathered}
\end{equation}
We compute $g_+/g_-$ from Eqs.~(59)--(62) of Ref.~\cite{Cipriani:2026xmx}, and obtain $R^{\rm up}$ by canceling the incoming wave
at infinity.

For the quadrupole we find
\begin{equation}\label{eq:branch-resonance}
 \beta_{\rm H}(X)=-\frac{7}{214}X^5+\mathcal O(X^6)\,,
\end{equation}
while $R_+=\mathcal O(X^{-1})$. The leading term of $\beta_{\rm H}(X)R_+$
is therefore of order $X^4$. Since it is proportional to $R_-$, it
only changes the normalization of $R^{\rm in}$ at this order.
The same factor multiplies $\mathcal W$, so this order-$X^4$
correction cancels in the ratio $R^{\rm in}/\mathcal W$ entering
the source integral. To isolate the surviving correction, we write
\begin{equation}\label{eq:regular-outgoing-decomposition}
 R^{\rm in}=A_{\rm in}(X)R_-+B_{\rm in}(X)R^{\rm up},
\end{equation}
and define
\begin{equation}
 \mathcal W_-
 =\frac{R_-\partial_rR^{\rm up}
       -R^{\rm up}\partial_rR_-}{\Delta}.
\end{equation}
Since the Wronskian of $R^{\rm up}$ with itself vanishes,
\begin{equation}\label{eq:normalized-branch-kernel}
\begin{aligned}
 \mathcal W=A_{\rm in}\,\mathcal W_-,\qquad
 \frac{R^{\rm in}}{\mathcal W}
 =\frac{R_-}{\mathcal W_-}
 +\frac{B_{\rm in}}{A_{\rm in}}\frac{R^{\rm up}}{\mathcal W_-}.
\end{aligned}
\end{equation}
With $R^{\rm up}$ normalized to have a finite leading term,
the ratio $B_{\rm in}/A_{\rm in}$ starts at order $X^5$.
We impose the horizon boundary condition at every order, but
$R_-/\mathcal W_-$ alone suffices through 4PM. The first correction
enters at 5PM. We evaluate it and the 6PM contribution separately in
Appendix~\ref{sec:outgoing}.

Using the radial solutions in
Eqs.~\eqref{eq:cipriani-homogeneous}--\eqref{eq:cipriani-polynomials},
we compute the Wronskian, its inverse and the Green function~\eqref{eq:green}
order by order in $X$, keeping the connection coefficients analytic.
Through $X^6$, the dimensionless Wronskian and its inverse contain
216 rational coefficients. We reconstructed them from their values
modulo seven primes with a combined modulus of 210 bits and verified
them independently using exact rational arithmetic.

\section{Master integrals for the time-domain waveform}
\label{sec:waveform}

At large radius $r_{\rm obs}$, Eq.~\eqref{eq:Z-infinity} gives
the strain mode
\begin{equation}\label{eq:strain-source-integral}
\begin{aligned}
 h_{\ell m}(u)
 ={}&-\frac{2}{r_{\rm obs}}
 \int_{-\infty}^{\infty}\!\frac{\dd\omega}{2\pi}\,
 \frac{e^{-i\omega u}}{(\omega+i0)^2}\,
 \frac{C^{\rm trans}_{\ell m\omega}}
      {\mathcal W_{\ell m\omega}}
 \int_{2GM}^{\infty}\!\dd r'\,
 \frac{R^{\rm in}_{\ell m\omega}(r')\,
       T_{\ell m\omega}(r')}{\Delta(r')^2}.
\end{aligned}
\end{equation}
The $+i0$ prescription enforces the initial conditions at $u\to-\infty$ such that the strain vanishes.
Our goal is then to evaluate the integrals in Eq.~\eqref{eq:strain-source-integral}.

\subsection{From the radial solution to a common family of integrals}
\label{sec:integrands}

For the $R_-$ term in Eq.~\eqref{eq:normalized-branch-kernel},
Eq.~\eqref{eq:cipriani-homogeneous} gives $p=\nu+3+X/2$ and $q=2\nu+2$.
In Euler's integral~\eqref{eq:euler-kummer}, $\omega r$ enters
only through the exponential $e^{Y\sigma}$.
We can therefore integrate over frequency first~\cite{Kavanagh:2026tdw}.
In the two Euler moments of Eq.~\eqref{eq:homogeneous-two-masters},
we separate the $X$-dependent powers from the integer powers,
\begin{equation}
\begin{aligned}
 \sigma^{p-1}(1-\sigma)^{q-p-1}
 ={}&\sigma^{\ell+2}(1-\sigma)^{\ell-2}
 \sigma^{\nu-\ell+X/2}(1-\sigma)^{\nu-\ell-X/2}.
\end{aligned}
\end{equation}
We expand the last two factors in $X$ but keep $e^{Y\sigma}$ intact.

In Eq.~\eqref{eq:strain-source-integral}, integration by parts
transfers derivatives of the radial delta functions to
$R^{\rm in}(r')/\Delta(r')^2$. The remaining integral runs along
the orbit, with phase $e^{i\omega t_{\rm p}}$, where $t_{\rm p}$
is the particle's Schwarzschild time. Following
Ref.~\cite{Kavanagh:2026tdw}, we introduce the dimensionless orbital
variables $T_{\rm orb}=vt_{\rm p}/b$ and $R_{\rm orb}=r/b$.
We use $y>0$ to parametrize the orbit. At zeroth order in $\g$
the particle moves on a straight line,
\begin{equation}
 T_{\rm orb}=\frac{y^2-1}{2y},\qquad
 R_{\rm orb}=\frac{1+y^2}{2y},\qquad
 \dd T_{\rm orb}=\frac{R_{\rm orb}}{y}\,\dd y,\qquad y>0.
\end{equation}
At fixed $y$ we expand the source and the orbit in $\g$.
We keep the phase on the straight line in the exponential and
Taylor expand the corrections to the phase. With $\bar\omega=b\omega$
and $Y=2i\bar\omega R_{\rm orb}$, the product
$e^{Y(\sigma-1/2)}e^{i\omega(t_{\rm p}-u)}$ on the straight line
is $e^{-i\bar\omega A}$, where
\begin{equation}\label{eq:phase}
 A=\frac{U}{\gamma v}-\frac{T_{\rm orb}}{v}-(2\sigma-1)R_{\rm orb}.
\end{equation}
Each insertion of a correction to $A$ brings down a factor of
$-i\bar\omega$ multiplying rational functions and logarithms of $y$.
All the frequency integrals thus involve powers and logarithms of
$-i\bar\omega+0$. We introduce a regulator $\varepsilon$ and use
\begin{equation}\label{eq:fourier}
 K_\varepsilon(A)=\int\frac{\dd\bar\omega}{2\pi}\,
 e^{-i\bar\omega A}(-i\bar\omega+0)^{-\varepsilon}
 =\frac{\Theta(A)A^{\varepsilon-1}}{\Gamma(\varepsilon)} .
\end{equation}
Here $\Theta$ is the Heaviside step function.
A factor $(-i\bar\omega)^j$ shifts $K_\varepsilon$ to
$K_{\varepsilon-j}=\partial_A^j K_\varepsilon$ for $j\geq0$.
Each $\log(-i\bar\omega+0)$ acts as $-\partial_\varepsilon$ on
the entire kernel, including $1/\Gamma(\varepsilon)$
\cite{Kavanagh:2026tdw,DeAngelis:2026kew}. These identities
extend by analytic continuation to distributions, with $K_0(A)=\delta(A)$.

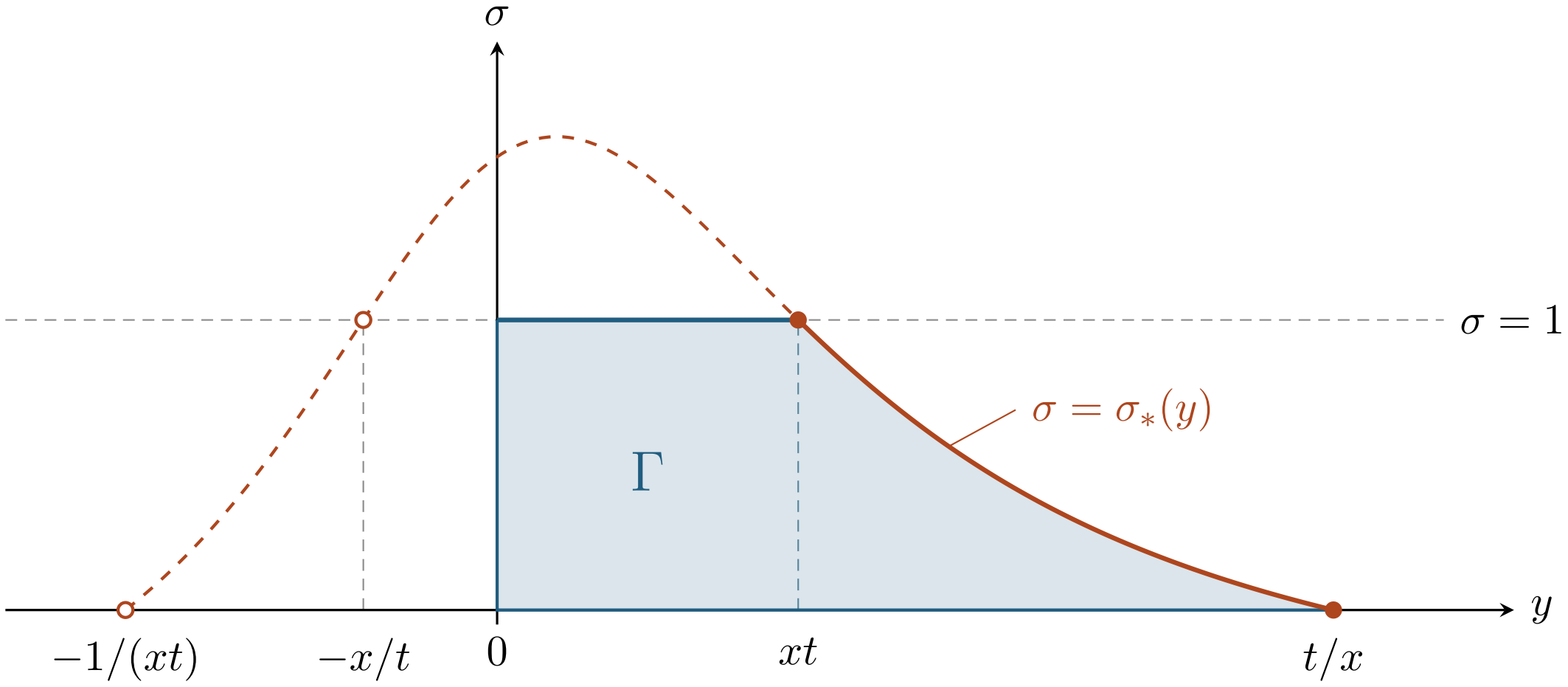
\begin{figure}[t]
 \centering
 \definecolor{contourblue}{HTML}{205D80}
 \definecolor{curveorange}{HTML}{AE461E}
 \def\plotX{0.6}
 \def\plotT{1.5}
 \pgfmathsetmacro{\ySwitch}{\plotX*\plotT}
 \pgfmathsetmacro{\yEnd}{\plotT/\plotX}
 \pgfmathsetmacro{\yLeft}{-1/\ySwitch}
 \pgfmathsetmacro{\yTop}{-\plotX/\plotT}
 \begin{tikzpicture}[
   x=3cm,y=2.6cm,font=\small,>=stealth,
   declare function={sigmastar(\z)=
     \plotX^2/(1-\plotX^2)*(\yEnd-\z)*(\z+1/\ySwitch)/(1+\z*\z);},
   arcplot/.style={domain=\ySwitch:\yEnd,samples=81},
   guide/.style={densely dashed,thin,black!45}]
  \fill[contourblue!16] (0,0) -- (0,1) -- (\ySwitch,1)
    -- plot[arcplot] (\x,{sigmastar(\x)}) -- cycle;
  \draw[guide] (-1.47,1) -- (2.83,1) node[right,black] {$\sigma=1$};
  \draw[guide] (\yTop,0) -- (\yTop,1);
  \draw[guide,contourblue!75] (\ySwitch,0) -- (\ySwitch,1);
  \draw[->,semithick] (-1.47,0) -- (3.04,0) node[right] {$y$};
  \draw[->,semithick] (0,-0.05) -- (0,1.96) node[above] {$\sigma$};
  \draw[contourblue,thick] (0,1) -- (0,0) -- (\yEnd,0);
  \draw[contourblue,very thick] (0,1) -- (\ySwitch,1);
  \draw[curveorange,dashed,thick]
    plot[domain=\yLeft:\ySwitch,samples=101] (\x,{sigmastar(\x)});
  \draw[curveorange,very thick] plot[arcplot] (\x,{sigmastar(\x)});
  \draw[curveorange,thin] (1.35,{sigmastar(1.35)}) -- (1.55,0.69)
    node[right] {$\sigma=\sigma_*(y)$};
  \node[contourblue,font=\large] at (0.45,0.48) {$\Gamma$};
  \draw[curveorange,thick,fill=white] (\yLeft,0) circle (1.9pt)
    (\yTop,1) circle (1.9pt);
  \fill[curveorange] (\ySwitch,1) circle (2.2pt) (\yEnd,0) circle (2.2pt);
  \foreach \pos/\lab in {\yLeft/{-1/(xt)},\yTop/{-x/t},0/0,\ySwitch/{xt},\yEnd/{t/x}}
    \node[below=3pt] at (\pos,0) {$\lab$};
 \end{tikzpicture}
 \caption{The shaded region is the integration contour $\Gamma$ for
 $x=3/5$ and $t=3/2$. The solid arc from $(xt,1)$ to $(t/x,0)$
 is the part of the curve $A=0$ that bounds $\Gamma$.}
 \label{fig:Gamma-contour}
\end{figure}

To determine the support of $K_\varepsilon$, we factor $A$ using
the rational parameterization in Eq.~\eqref{eq:kinematic-variables},
\begin{equation}\label{eq:sigma-star}
\begin{gathered}
 A=2R_{\rm orb}\big(\sigma_*(y)-\sigma\big),\qquad
 \sigma_*(y)=\frac{x^2}{1-x^2}
 \frac{(t/x-y)\big(y+1/(xt)\big)}{1+y^2}.
\end{gathered}
\end{equation}
Since $R_{\rm orb}>0$ for $y>0$, the step function $\Theta(A)$
restricts the integral to the part of the strip $0<\sigma<1$
below the curve $\sigma=\sigma_*(y)$ (Fig.~\ref{fig:Gamma-contour}).
For $0<x<1$ and $t>0$ the integration domain is
\begin{equation}\label{eq:Gamma_contour}
 \Gamma:\qquad 0<y<t/x,\qquad
 0<\sigma<\min\big(1,\sigma_*(y)\big).
\end{equation}
The rational functions from the orbit have finite poles only at
$y=0,\pm i$~\cite{Kavanagh:2026tdw}. The singular curve
$\sigma=\sigma_*(y)$ meets $\sigma=0$ at $y=t/x,-1/(xt)$
and $\sigma=1$ at $y=xt,-x/t$, since
\begin{equation}\label{eq:sigma-star-1}
 \sigma_*(y)-1=-\frac{(y-xt)(y+x/t)}{(1-x^2)(1+y^2)}.
\end{equation}
The upper limit in $\sigma$ changes from $1$ to $\sigma_*(y)$
at $y=xt$ and vanishes at $y=t/x$. All four roots enter the
reduction, including the two at negative $y$.

Inside $\Gamma$ we separate the factor $A^\varepsilon$ common to
all $K_{\varepsilon-j}$,
\begin{equation}
\begin{aligned}
 A^{\varepsilon-j-1}
 ={}&y^{-\varepsilon}(1+y^2)^\varepsilon
     (\sigma_*(y)-\sigma)^\varepsilon (2R_{\rm orb})^{-j-1}(\sigma_*(y)-\sigma)^{-j-1}.
\end{aligned}
\end{equation}
Since $2R_{\rm orb}=(1+y^2)/y$, changing $j$ shifts the integer powers of
$y$, $y\pm i$ and $\sigma_*(y)-\sigma$. The Jacobian $\dd T_{\rm orb}=(R_{\rm orb}/y)\dd y$
and the source also shift the powers of $y$ and $y\pm i$. For example,
the leading angular phase is
\begin{equation}
 e^{-im\arctan T_{\rm orb}}
 =e^{-i\pi m/2}\left(\frac{y+i}{y-i}\right)^m.
\end{equation}
The Euler moments supply powers of $\sigma$ and $1-\sigma$,
and the radial derivative introduces the term $Y\sigma=2i\bar\omega R_{\rm orb}\sigma$.

Following Ref.~\cite{Kavanagh:2026tdw}, we introduce the
auxiliary exponents $c_0,\eta_-,\eta_+,\eta_0,\eta_1$ to generate
products of logarithms in the PM expansion,
\begin{equation}\label{eq:log-generating-function}
\begin{gathered}
 \sum_{\substack{k_0,k_-,k_+\geq0\\ j_0,j_1\geq0}}
 \frac{(c_0\log y)^{k_0}}{k_0!}\;
 \frac{[\eta_-\log(y-i)]^{k_-}}{k_-!}\;
 \frac{[\eta_+\log(y+i)]^{k_+}}{k_+!}\;
 \frac{(\eta_0\log\sigma)^{j_0}}{j_0!}\;
 \frac{[\eta_1\log(1-\sigma)]^{j_1}}{j_1!}\\
 {}=y^{c_0}(y-i)^{\eta_-}(y+i)^{\eta_+}
 \sigma^{\eta_0}(1-\sigma)^{\eta_1}.
\end{gathered}
\end{equation}
For example, acting with $\partial_{c_0}^2\partial_{\eta_1}$ on the
right-hand side multiplies it by $\log^2 y\,\log(1-\sigma)$.

Combining this generating function with $A^\varepsilon$ gives a
single family of integrals which captures all terms in the PM expansion,
\begin{equation}\label{eq:family}
\begin{gathered}
 \mathcal J_{\bm n}(x,t)
 =\int_\Gamma \Phi\,\prod_{j=0}^{9}D_j^{-n_j}\,\dd y\wedge\dd\sigma,
 \qquad
 \Phi=D_0^{c_0-\varepsilon}D_1^{\varepsilon+\eta_-}
   D_2^{\varepsilon+\eta_+}D_7^{\eta_0}D_8^{\eta_1}D_9^\varepsilon,
\end{gathered}
\end{equation}
with $ \bm n\in\mathbb Z^{10}$, and linear factors
\begin{equation}\label{eq:propagators}
 (D_0,\ldots,D_9)=
 \left(y,\,y-i,\,y+i,\,y-\frac{t}{x},\,y+\frac{1}{xt},\,
 y-xt,\,y+\frac{x}{t},\,\sigma,\,1-\sigma,\,\sigma_*(y)-\sigma\right),
\end{equation}
which from now on we might refer to as ``propagators'', abusing the analogy with families of Feynman integrals.
For $j=0,\ldots,6$ we write $D_j=y-p_j$.
The Euler integral representation and the retarded prescription fix the
branch of $\Phi$ on $\Gamma$. We emphasize that the $c_0,\eta_0,\eta_1,\eta_\pm$
must be set to zero at the end, after differentiation.

For example, one term in the 1PM source for $m=0$ is proportional
to $R_{\rm orb}^{-7}\bar\omega^4\sigma^4$. The two time integrations
in Eq.~\eqref{eq:strain-source-integral} remove two powers of frequency,
leaving $K_{\varepsilon-2}$. Including the orbital Jacobian, the
rational part of the integrand is proportional to
\begin{equation}\label{eq:source-index-example}
 \frac{R_{\rm orb}}{y}\,R_{\rm orb}^{-7}\sigma^4
 (2R_{\rm orb})^{-3}(\sigma_*-\sigma)^{-3}
 =\frac{64y^8\sigma^4}{(1+y^2)^9(\sigma_*-\sigma)^3}.
\end{equation}
This gives $\bm n=(-8,9,9,0,0,0,0,-4,0,3)$ in Eq.~\eqref{eq:family}.
Expanding also in $\omega r$ would allow termwise integration over
$\sigma$, leaving the one-variable Lauricella family of integrals relevant for the PM/PN expansion of
Ref.~\cite{Kavanagh:2026tdw}.

\subsection{Reduction to master integrals}
\label{sec:twisted}
\label{sec:recurrences}
\label{sec:finite-fields}

At every order in the PM expansion of the waveform in
Eq.~\eqref{eq:strain-source-integral}, the $R_-$ contribution involves
integrals in the family~\eqref{eq:family}. The integer powers of the
propagators vary from term to term, while the weight $\Phi$ remains
unchanged.

The same integral representation applies to the $R^{\rm up}$ contribution in Eq.~\eqref{eq:normalized-branch-kernel}. Indeed, exchanging the two homogeneous branches amounts to replacing $\nu\to-\nu-1$ in the Kummer parameters, leaving the singularity structure of the integrand unchanged. Through 6PM, however, this contribution admits a particularly simple evaluation. At 5PM the Fourier transform localizes the orbital integral at a single point, while at 6PM it also generates one-dimensional tail integrals, which we evaluate directly in Appendix~\ref{sec:outgoing}.

For a rational factor $f(y,\sigma)$ we write
\begin{equation}\label{eq:generic_twist}
 \langle f\rangle=\int_\Gamma \Phi\,f\,\dd y\wedge\dd\sigma,
 \qquad
 \mathcal J_{\bm n}=\left\langle\prod_{j=0}^{9}D_j^{-n_j}\right\rangle .
\end{equation}
For generic complex exponents, the weight $\Phi$ is multivalued.
We call it the \emph{twist} and the integrals in
Eq.~\eqref{eq:generic_twist} \emph{twisted periods}.
Twisted cohomology (reviewed in Appendix~\ref{app:twisted_cohomology}) provides a systematic way to identify
independent integrands modulo integration-by-parts
identities for these classes of integrals~\cite{Mastrolia:2018uzb}. For the family of integrals
considered here, these independent classes are in one-to-one
correspondence with a set of basis integrals, $\bm I$, which we call \emph{master integrals}.
Any integral in the family can be written as a linear combination of masters,
\begin{equation}\label{eq:master-projection}
 \mathcal J_{\bm n} = C(\bm n)\,\bm I
 =\sum_{i} C_i(\bm n)\,I_i .
\end{equation}
As shown in Appendix~\ref{app:masters}, the same eight master integrals
$\bm I=(I_1,\ldots,I_8)^T$ suffice for the $R_-$ contribution to all
three quadrupolar modes at every PM order.
In terms of the propagators in Eq.~\eqref{eq:propagators},
we choose the basis
\begin{equation}\label{eq:masters8}
\begin{alignedat}{2}
 I_1&=\left\langle\frac{\eta_0}{D_1D_7}\right\rangle, &\qquad
 I_2&=\left\langle\frac{\eta_1}{D_1D_8}\right\rangle,\\[4pt]
 I_3&=\left\langle\frac{\eta_0}{D_2D_7}\right\rangle, &
 I_4&=\left\langle\frac{\eta_1}{D_2D_8}\right\rangle,\\[4pt]
 I_5&=\left\langle\frac{\eta_0}{D_3}
      \left(\frac{\eta_0+\varepsilon}{D_7}-\frac{\eta_1}{D_8}\right)\right\rangle, &
 I_6&=\left\langle\frac{\eta_0}{D_4}
      \left(\frac{\eta_0+\varepsilon}{D_7}-\frac{\eta_1}{D_8}\right)\right\rangle,\\[4pt]
 I_7&=\left\langle\frac{\eta_1}{D_5}
      \left(\frac{\eta_1+\varepsilon}{D_8}-\frac{\eta_0}{D_7}\right)\right\rangle, &
 I_8&=\left\langle\frac{\eta_1}{D_6}
      \left(\frac{\eta_1+\varepsilon}{D_8}-\frac{\eta_0}{D_7}\right)\right\rangle .
\end{alignedat}
\end{equation}

Before differentiating with respect to the auxiliary exponents, we write
each source contribution as a sum $\sum_{\bm n}a_{\bm n}\mathcal J_{\bm n}$.
Projecting each term onto the eight masters in Eq.~\eqref{eq:masters8}
gives an exact reduction of the sum,
\begin{equation}\label{eq:decom_masters}
 \sum_{\bm n}a_{\bm n}\mathcal J_{\bm n}
 =\left(\sum_{\bm n}a_{\bm n} C(\bm n)\right)\bm I .
\end{equation}

The reduction coefficients $C(\bm n)$ can be obtained by solving
a linear system of integration-by-parts identities
\cite{Laporta:2000dsw} or by direct projection using intersection
numbers
\cite{Mizera:2017rqa,Mastrolia:2018uzb,Frellesvig:2019kgj,Frellesvig:2019uqt,Frellesvig:2020qot,Brunello:2023rpq,Brunello:2025rdh}.
In the latter approach, the absence of $D_3,\ldots,D_6$ from
the twist $\Phi$ requires special care in constructing the dual
forms
\cite{Cho_Matsumoto_1995,Matsumoto:1998,Frellesvig:2019kgj,Frellesvig:2020qot,Caron-Huot:2021xqj}.
We use intersection numbers as an independent
check of the reduction through 6PM (Appendix~\ref{app:int_numb}).

For the present family, we derive closed recurrence relations
in the integer indices $\bm n$ that determine the reduction
coefficients without constructing dual forms or solving large
linear systems.

We first reduce the $\sigma$ integral at fixed $y$. Only $D_7,D_8,D_9$
depend on $\sigma$, and are all linear in this variable. For any integers $n_7,n_8,n_9$, partial fractions and
integration by parts reduce the integrand to two forms
$e_1^{(\sigma)}=\eta_0\,\dd\sigma/D_7$ and
$e_2^{(\sigma)}=\eta_1\,\dd\sigma/D_8$,
\begin{equation}\label{eq:fibrerow}
 \left(\prod_{j=7}^9 D_j^{-n_j}\right)\dd\sigma
 \simeq\sum_{A=1}^2 c_A(\sigma_*)\,e_A^{(\sigma)},\qquad
 c_A(\sigma_*)=\sum_{a,b\in\mathbb Z}c^{(A)}_{ab}\,\sigma_*^a(\sigma_*-1)^b .
\end{equation}
Here $\simeq$ denotes equality after integration over $\sigma$
at fixed $y$ with weight
$\Phi_\sigma=\sigma^{\eta_0}(1-\sigma)^{\eta_1}(\sigma_*-\sigma)^\varepsilon$.
The coefficients $c^{(A)}_{ab}$ depend on $n_7,n_8,n_9$ and the
exponents in $\Phi_\sigma$.
For example, the $\sigma$ dependence of Eq.~\eqref{eq:source-index-example}
reduces by expanding $\sigma^4=[\sigma_*-(\sigma_*-\sigma)]^4$,
\begin{equation}\label{eq:sigma-expansion}
 \frac{\sigma^4}{(\sigma_*-\sigma)^3}
 =\frac{\sigma_*^4}{(\sigma_*-\sigma)^3}-\frac{4\sigma_*^3}{(\sigma_*-\sigma)^2}
  +\frac{6\sigma_*^2}{\sigma_*-\sigma}-3\sigma_*-\sigma .
\end{equation}
Integration by parts reduces each term to the two forms above.
In general the sum over $a,b$ is finite, since the differences of
the three pole positions are $1$, $\sigma_*$ and $\sigma_*-1$.

Only two choices of $(n_7,n_8,n_9)$ remain, one for each form
in Eq.~\eqref{eq:fibrerow}. Including the normalization factors
$\eta_0$ and $\eta_1$, we collect their projection coefficients
in a $2\times8$ matrix,
\begin{equation}\label{eq:Tdef}
 \mathsf T(n_0,\ldots,n_6)=
 \begin{pmatrix}
  \eta_0\,C(n_0,\ldots,n_6,1,0,0)\\
  \eta_1\,C(n_0,\ldots,n_6,0,1,0)
 \end{pmatrix}.
\end{equation}
At $y=\pm i$ both forms give independent masters. At each moving
pole $y=p_3,\ldots,p_6$, the coefficient of $e_2^{(\sigma)}$ fixes the coefficient
of the single allowed combination in Eq.~\eqref{eq:masters8}.

To reduce the remaining $y$ integrals, we absorb the powers of
$\sigma_*$ and $\sigma_*-1$ into the propagators $D_1,\ldots,D_6$. From Eqs.~\eqref{eq:sigma-star}
and~\eqref{eq:sigma-star-1} we have
\begin{equation}\label{eq:fiber-factors}
 \sigma_*=\frac{x^2}{x^2-1}\frac{D_3D_4}{D_1D_2},\qquad
 \sigma_*-1=\frac{1}{x^2-1}\frac{D_5D_6}{D_1D_2}.
\end{equation}
For example, the denominator $(D_1D_2)^{a+b}$ in
$\sigma_*^a(\sigma_*-1)^b$ shifts both $n_1$ and $n_2$ by $a+b$.
Including the shifts from the numerator and writing $\mathsf T_A$
for row $A$ of $\mathsf T$, we obtain
\begin{equation}\label{eq:Cn}
\begin{aligned}
 C(\bm n)={}&\sum_{A=1}^2\sum_{a,b\in\mathbb Z}
 c^{(A)}_{ab}\,\frac{x^{2a}}{(x^2-1)^{a+b}}\\
 &\quad{}\times\mathsf T_A\big(n_0,n_1+a+b,n_2+a+b,n_3-a,n_4-a,n_5-b,n_6-b\big).
\end{aligned}
\end{equation}

In summary, partial fractions separate distinct poles, while integration
by parts lowers pole orders and polynomial degrees and eliminates the poles
at $\sigma=\sigma_*$ and $y=0$. Appendix~\ref{app:close_recurrences}
gives the explicit recurrences for $c_A$ and $\mathsf T$.

These recurrences involve only rational operations in $x,t$ and the
exponents. To avoid large intermediate expressions, we evaluate the
rational coefficients of the reduced source in Eq.~\eqref{eq:decom_masters}
over finite fields at nonsingular values of $x,t$. We recover them
in $\mathbb Q(i)(x,t)$ by interpolation and rational
reconstruction~\cite{Peraro:2016,Parra-Martinez:2026gwu} and check
them at additional points and modulo primes unused in the
reconstruction.\footnote{We ran the full calculation through 6PM
on one AMD EPYC node with 48 cores and 128\,GB of RAM.}
We keep the special functions, transcendental constants and logarithms
symbolic and retain the exponent dependence needed to generate
logarithmic insertions.

To determine how far to expand each master, we use a formal parameter
$\lambda$ to track the total degree in the six exponents of $\Phi$,
\begin{equation}\label{eq:exponent-rescaling}
 (c_0,\eta_-,\eta_+,\eta_0,\eta_1,\varepsilon)
 \longmapsto
 \lambda(c_0,\eta_-,\eta_+,\eta_0,\eta_1,\varepsilon).
\end{equation}
If a reduction coefficient has a pole of order $p$ at $\lambda=0$,
we must expand the corresponding master through order $\lambda^p$
to obtain the finite part. We set $\lambda=1$ after the expansion.
To generate logarithms we differentiate both the coefficients and
the masters with respect to the auxiliary exponents. We remove
the regulators only after summing the contributions to each mode.

\subsection{Canonical differential equations and their solution}
\label{sec:canonical}
\label{sec:solving-masters}

Differentiating a master integral with respect to $x$ or $t$
produces integrals in the same family. Applying the recurrences
to these derivatives gives a closed system for $\bm I$,
\begin{equation}\label{eq:DE8letters}
 \dd\bm I=\Omega\,\bm I,\qquad
 \Omega=\sum_{a\in\mathbb A}\mathsf M_a\,\dd\log a .
\end{equation}
The eight letters $a$ form the alphabet
\begin{equation}\label{eq:alphabet_xt}
 \mathbb A=\{t,\,x,\,1-x^2,\,1+t^2,\,t-ix,\,t+ix,\,1+ixt,\,1-ixt\}.
\end{equation}
The matrices $\mathsf M_a$ depend only on the six exponents in
$\Phi$ (Eqs.~\eqref{eq:Ma-t}--\eqref{eq:Ma-1mixt}).
Under the rescaling in Eq.~\eqref{eq:exponent-rescaling}, both diagonal
$4\times4$ blocks of each $\mathsf M_a$ scale as $\lambda$ in the
ordering of Eq.~\eqref{eq:masters8}.
The upper right block stays fixed and the lower left scales as
$\lambda^2$. Rescaling the four masters at the moving poles gives
the canonical form~\cite{Henn:2013pwa},
\begin{equation}\label{eq:canonical8}
 \widetilde{\bm I}=(I_1,\ldots,I_4,\lambda^{-1}I_5,\ldots,\lambda^{-1}I_8)^T,
 \qquad
 \dd\widetilde{\bm I}=\lambda\,\Omega\,\widetilde{\bm I},
\end{equation}
where $\Omega$ is evaluated at the unscaled exponents.

Given a boundary value at a regular point $(x_0,t_0)$, we solve
Eq.~\eqref{eq:canonical8} along a path $\mathcal C$ to $(x,t)$
using the path-ordered exponential,
\begin{equation}\label{eq:path-ordered-solution}
 \widetilde{\bm I}(x,t)
 =\mathcal P\exp\!\left(\lambda\int_{\mathcal C}\Omega\right)
 \widetilde{\bm I}(x_0,t_0).
\end{equation}
The matrices $\mathsf M_a$ need not commute. The operator $\mathcal P$
places factors encountered later along $\mathcal C$ to the left of
earlier ones. At order $\lambda^n$, the exponential gives $n$-fold
iterated integrals of the forms $\dd\log a$ weighted by ordered
products of the matrices $\mathsf M_a$~\cite{Chen:1977Iterated}.

Since the system is singular at $t=0$, we fix the integration constants
from the early-time asymptotics of the retarded integrals.
At fixed $x$, the entire $y$ interval shrinks
as $t\to0^+$. Setting $\xi=xy/t$ keeps its endpoints at $0$ and $1$
and the change of upper limit in $\sigma$ at $\xi=x^2$. With
$k=1-x^2=2v/(1+v)$ we have
\begin{equation}
 \sigma_*(t\xi/x)=\frac{(1-\xi)(1+t^2\xi)}{k(1+t^2\xi^2/x^2)}
 \ \longrightarrow\ \frac{1-\xi}{k}.
\end{equation}
The weight supplies a common factor $(t/x)^{c_0-\varepsilon}$.
In $I_5$ and $I_7$ the poles at $y=t/x$ and $y=xt$ compensate
the factor of $t$ in $\dd y$. The other six integrals are suppressed
by at least one power of $t$. Taking $k\to0^+$ after $t\to0^+$ gives
the two nonzero boundary values (Appendix~\ref{app:DEQ}),
\begin{equation}\label{eq:retarded-boundary}
\begin{aligned}
 \lim_{k\to0^+} k^\varepsilon
 \lim_{t\to0^+}(t/x)^{\varepsilon-c_0}I_j
 &=-e^{i\pi(\eta_+-\eta_-)/2}
 \frac{\Gamma(1+\varepsilon)\Gamma(1+c_0-\varepsilon)}
      {\Gamma(1+c_0)}\frac{\Gamma(1+\eta_0)\Gamma(1+\eta_1)}
      {\Gamma(1+\eta_0+\eta_1)}
 \,,\qquad j=5,7.
\end{aligned}
\end{equation}
To use Eq.~\eqref{eq:canonical8}, we rescale the exponents in
Eq.~\eqref{eq:retarded-boundary} by $\lambda$ and divide the two
nonzero entries by $\lambda$. Expanding the powers of $t/x$ and $k$
then gives the boundary logarithms at each order. We integrate
first in $k$ at leading order in $t$, then in $t$ at fixed $k$.
Each integration against $\dd\log a$ raises the weight by one.

The letters $a$ in Eq.~\eqref{eq:alphabet_xt} come from differences
between the singular points (punctures) $p_0,\ldots,p_6,\infty$
of the $y$ integral. Their positions are independent of PM order
and have a symmetry that simplifies the alphabet. The map
$y\mapsto-1/y$ fixes $p_1,p_2$ and exchanges the pairs
$(p_0,\infty)$, $(p_3,p_6)$ and $(p_4,p_5)$. In the Cayley
coordinate $z(y)=(y-i)/(y+i)$ it acts as $z\mapsto-z$.
With $\alpha=z(p_3)$ and $\beta=z(p_5)$ the punctures become
$\{0,\infty,\pm1,\pm\alpha,\pm\beta\}$, whose differences give
the equivalent alphabet
\begin{equation}\label{eq:new_alfabet}
 \{\alpha,\,\beta,\,1\pm\alpha,\,1\pm\beta,\,\alpha\pm\beta\},
 \qquad
 \alpha=\frac{t-ix}{t+ix},\quad \beta=\frac{xt-i}{xt+i}.
\end{equation}
For instance, two of the original letters factor as
\begin{equation}\label{eq:fiber-map}
 1-x^2=\frac{2(\alpha-\beta)}{(1-\beta)(1+\alpha)},\qquad
 1+t^2=-\frac{2(\alpha+\beta)}{(1-\alpha)(1-\beta)}.
\end{equation}
We start the integration at $(\alpha,\beta)=(0,-1)$. At this singular
point we keep only the constant term in the expansion in powers of
$\log\alpha$ and $\log(1+\beta)$.
We fix the integration constants at each order in $\lambda$ by matching
to the small-$t$ solution above. As $t\to0^+$ at fixed $x$,
$(\alpha,\beta)\to(-1,-1)$ with $(1+\beta)/(1+\alpha)\to x^2$.

At fixed $\beta$, the singularities in $\alpha$ lie at
$0,\pm1,\pm\beta$. They can coincide only at $\beta=0,\pm1$,
the zeros of the letters in $\beta$ alone. For a word
$\mathbf a=(a_1,\ldots,a_w)$ of length $|\mathbf a|=w$, we use
the recursive definition of the generalized polylogarithm
(GPL)~\cite{Goncharov:1998kja},
\begin{equation}
 G(a_1,\ldots,a_w;z)=\int_0^z\frac{\dd z'}{z'-a_1}
 G(a_2,\ldots,a_w;z'),\qquad G(\emptyset;z)=1,
\end{equation}
with $G(\underbrace{0,\ldots,0}_{w};z)=\log^w z/w!$.
At weight $w$ we use products of the form
\begin{equation}
 G(\mathbf a;\alpha)\,G(\mathbf b;\beta),\qquad
 |\mathbf a|+|\mathbf b|=w,\qquad
 a_j\in\{0,\pm1,\pm\beta\},\quad b_j\in\{0,\pm1\}.
\end{equation}
The second factor is a harmonic polylogarithm (HPL) in
$\beta$~\cite{Remiddi:1999ew}.
For the GPLs we write
\begin{equation}\label{eq:fiber-GPLs}
 \mathcal G_{\mathbf a}=G(\mathbf a;\alpha),\qquad
 \mathcal H_{\mathbf b}=G(\mathbf b;\beta).
\end{equation}
Thus $\mathcal H$ follows the GPL sign convention.

To evaluate the GPLs, we first integrate in $\beta$ at fixed $\alpha=0$,
where $\dd\log(\alpha\pm\beta)$ reduces to $\dd\log\beta$.
We follow a path from $-1$ to $\beta$ below the real axis.
By the path composition formula~\cite{Chen:1977Iterated}, the iterated
integral along this path with letters $b_1,\ldots,b_d$ is
\begin{equation}
 \sum_{j=0}^d(-1)^{d-j}\mathcal H_{b_1,\ldots,b_j}
 \operatorname{Reg}_{z=-1}G(b_d,\ldots,b_{j+1};z),
 \label{eq:beta-connection}
\end{equation}
where the empty word gives $1$ and $\operatorname{Reg}_{z=-1}$ selects
the term independent of $\log(1+z)$ as $z\to-1$.
We then hold $\beta$ fixed and integrate in $\alpha$ along the
straight line from $0$ to $\alpha$.
This path fixes the branches $-\pi<\arg\alpha,\arg\beta<0$ and
the constants in the change of basis.


\section{Results}
\label{sec:results}

Using the procedure outlined in the previous section we have computed the quadrupolar modes for $m=0,1,2$ through
6PM. Let us now describe the structure of this results, as well as some checks and comparisons.

\subsection{Structure of the quadrupolar waveform}

We factor out a normalization $\mathcal N_{2m}$ and denote the
coefficient of $(\g/\gamma^2)^n$ by $W^{(n)}_{2m}$,
\begin{equation}
 h_{2m}(u)=\mathcal N_{2m}\sum_{n\ge1}
 \left(\frac{\g}{\gamma^2}\right)^n W^{(n)}_{2m}(x,t),
 \qquad
 \mathcal N_{2m}
 =-\frac{4\pi G\mu}{3r_{\rm obs}\gamma^3}\,
 {}_{-2}Y_{2m}\!\left(\frac{\pi}{2},0\right).
\end{equation}
The $W^{(n)}_{2m}$ are polynomials in polylogarithms and
transcendental constants with coefficients rational in $(x,t)$.
They also have polynomial dependence on the tail logarithm
\begin{equation}
 L=\log(4GM/b)=\log\g+2\log v+2\log2.
\end{equation}

\subsubsection{PM expansion of the modes}

Table~\ref{tab:functions} gives the generator counts at each PM order, pooling the three quadrupolar modes. The counts use the $(t,k=1-x^2)$ GPL representation, with letters $0,\pm i,\pm ix,\pm i/x$ in $t$ and $0,1$ in $k$. Shuffle identities express the waveform as a polynomial in GPLs indexed by Lyndon words~\cite{Radford:1979Shuffle,Duhr:2019tlz}. For a fixed ordering of the letters, a Lyndon word is smaller than each of its nonempty proper suffixes. At each weight, we identify the independent combinations of these GPLs over $\mathbb Q(i)$. We count each generator whether it appears on its own or only inside a product.

\begin{table*}[t]
\centering
\small
\begin{tabular}{lccl}
\toprule
Order & Generators by weight $(F,N)$ & Total $F$ & Explicit constants\\
\midrule
1PM & $(4,0)$ & 4 & $1$\\
2PM & $(8,0),\,(5,0)$ & 13 & $1$\\
3PM & $(9,1),\,(14,1),\,(6,0)$ & 29 & $1,\pi,\pi^2$\\
4PM & $(9,1),\,(16,1),\,(22,1),\,(3,0)$ & 50
    & $1,\pi,\pi^2,\zeta_3$\\
5PM & $(9,1),\,(19,1),\,(67,2),\,(28,1),\,(5,0)$ & 128
    & $\pi^j\ (0\le j\le4),\ \zeta_3$\\
6PM & $(9,1),\,(19,1),\,(94,2),\,(80,2),\,(32,2),\,(5,0)$ & 239
    & $\pi^j\ (0\le j\le4),\
       \pi^j\zeta_3\ (0\le j\le2),\ \zeta_5$\\
\bottomrule
\end{tabular}
\caption{\label{tab:functions}
\small{Generators and explicit constants in $W^{(n)}_{2m}$, pooled over
the three quadrupolar modes. The pairs $(F,N)$ are listed in order
of increasing weight, starting at weight one. Here $F$ counts
generators in the $(t,k)$ basis and $N$ counts explicit constants
in the coefficients, including products of constants. We assign
weight one to $\pi$ and weight $j$ to $\zeta_j=\zeta(j)$, and
list $1$ separately at weight zero. The counts exclude $L$, the
normalization $\mathcal N_{2m}$, and constants introduced by
rewriting the functions in the $(\alpha,\beta)$ basis.}}
\end{table*}

\paragraph{1PM.}
The three modes share four logarithmic combinations, whose independence follows from their branch-cut discontinuities. After matching the frame and static offset, we find agreement with Ref.~\cite{DeAngelis:2026kew}. Appendix~\ref{app:remainder} gives the coefficients for $m=0$.
\paragraph{2PM.}
The waveform consists of a rational term, terms linear in logarithms, and weight-two terms. The number of weight-one generators increases from four to eight, and five dilogarithmic combinations enter alongside products of logarithms. The factorized remainder uses the same five dilogarithmic combinations, grouped with four logarithmic products in Appendix~\ref{app:remainder}. The tail logarithm $L$ enters linearly, and no zeta values appear explicitly.
\paragraph{3PM.}
We organize the waveform into a weight-zero term, a linear combination
of eight logarithms, and functions $\mathcal B_{w,j}$ of weights two
and three built from polylogarithms and products of lower-weight
functions. With coefficients $R^{(m)}_{w,j}$ rational in $(x,t)$ and
polynomial in $\pi$ and $L$, we write
\begin{equation}
\begin{aligned}
 W^{(3)}_{2m}={}&R^{(m)}_{0,1}
 +\sum_{j=1}^{8}R^{(m)}_{1,j}\ell_j
 +\sum_{j=1}^{19}R^{(m)}_{2,j}\mathcal B_{2,j}
 +\sum_{j=1}^{7}R^{(m)}_{3,j}\mathcal B_{3,j}.
\end{aligned}
\label{eq:3pm-weight-decomposition}
\end{equation}
The eight logarithms in the linear term are
\begin{subequations}\label{eq:explicit-logarithms}
\begin{alignat}{2}
 \ell_1&=\log k &&\quad{}=\log 2+i\pi+\mathcal H_0+\mathcal G_{\beta}
                        -\mathcal H_1-\mathcal G_{-1},\\
 \ell_2&=\log(x^2) &&\quad{}=\mathcal H_{-1}-\mathcal H_1
                        +\mathcal G_1-\mathcal G_{-1},\\
 \ell_3&=\log t &&\quad{}=\tfrac12\bigl(i\pi+\mathcal G_{-1}-\mathcal G_1
                         +\mathcal H_{-1}-\mathcal H_1\bigr),\\
 \ell_4&=\log(1+t^2) &&\quad{}=\log 2+i\pi+\mathcal H_0+\mathcal G_{-\beta}
                         -\mathcal G_1-\mathcal H_1,\\
 \ell_5&=\log(1+it/x) &&\quad{}=\log 2+i\pi+\mathcal G_0-\mathcal G_1,\\
 \ell_6&=\log(1-it/x) &&\quad{}=\log 2-\mathcal G_1,\\
 \ell_7&=\log(1-ixt) &&\quad{}=\log 2-\mathcal H_1,\\
 \ell_8&=\log(1+ixt) &&\quad{}=\log 2+i\pi+\mathcal H_0-\mathcal H_1.
\end{alignat}
\end{subequations}
Equation~\eqref{eq:3pm-weight-decomposition} groups terms by their
total weight. Table~\ref{tab:functions} counts each independent
generator at its own weight, even when it appears only in a product.
For example, $\mathcal B_{2,6}=\ell_2\ell_3$ has weight two, but both
factors are already counted at weight one.

In the $(t,k)$ basis, products in $\mathcal B_{3,4}$ and
$\mathcal B_{3,5}$ involve $\log(1+it)$ and $\log(1-it)$ separately.
Their sum and difference are
\begin{equation*}
 \log(1+it)+\log(1-it)=\ell_4,\qquad
 \log(1+it)-\log(1-it)=2i\arctan t.
\end{equation*}
The sum is one of the eight logarithms in Eq.~\eqref{eq:explicit-logarithms}.
The difference gives the ninth weight-one generator.

Of the fourteen weight-two generators, ten enter the nineteen
functions $\mathcal B_{2,j}$ and four appear only as factors in
the weight-three functions $\mathcal B_{3,j}$. These seven functions
require six weight-three generators, since
$\mathcal B_{3,3}=\tfrac16\ell_2^3+2\ell_2\ell_3^2$
uses only logarithms.

Appendix~\ref{app:3pm-classical} gives all the functions
$\mathcal B_{w,j}$ in a common GPL notation. Those involving only the letters
$\{0,\pm1\}$ can be written compactly in terms of harmonic
polylogarithms. With $\alpha$ and $\beta$ as defined in
Eq.~\eqref{eq:new_alfabet}, set
\begin{equation}
 \Delta H_{\mathbf a}(x,t)
 =H_{\mathbf a}(\alpha)-H_{\mathbf a}(\beta),
 \qquad a_j\in\{0,\pm1\},
\end{equation}
where $H_{\mathbf a}$ uses the standard HPL convention
$H_1(z)=-\log(1-z)$. Two examples are
\begin{equation}
\begin{aligned}
 \mathcal B_{2,19}
 &=\Delta H_{1,0}+i\pi\Delta H_1,\\
 \mathcal B_{3,7}
 &=4\bigl(
       \Delta H_{0,1,1}+\Delta H_{0,1,-1}
      +\Delta H_{0,-1,1}+\Delta H_{0,-1,-1}
     \bigr)\\
 &\quad+2i\pi\bigl(\Delta H_{0,1}+\Delta H_{0,-1}\bigr)
       -\tfrac12\pi^2\Delta H_0.
\end{aligned}
\label{eq:3pm-fiber-example}
\end{equation}
The repository~\cite{github_repo} gives the rational prefactors for $m=0,1,2$.
\paragraph{4PM--6PM.}
The total number of generators grows from $50$ at 4PM to $239$
at 6PM. At 4PM, three generators reach weight four. The
weight-six sector cancels at 5PM, and the weight-seven sector
cancels at 6PM, leaving five generators of maximal weight at
each of these two orders. The constant $\zeta_3$ first appears explicitly at 4PM. At 6PM,
the coefficients also contain $\zeta_5$ and products
$\pi^j\zeta_3$. The highest power of the scale logarithm increases
from $L^4$ at 5PM to $L^5$ at 6PM. 

The contribution from $R^{\rm up}$ is rational in $(x,t)$ at
5PM. At 6PM, its endpoint and tail terms combine into rational
functions and single logarithms of letters in
Eq.~\eqref{eq:alphabet_xt}. Euler's constant cancels between
the two terms.

\subsubsection{Function space of the waveform}
\label{sec:waveform-symbols}

Writing the waveform in a minimal basis of functions leads to very
long expressions for the rational coefficients in $(x,t)$. We
therefore retain a larger set of functions in our explicit results.

To characterize the function space independently of this choice,
we use symbols~\cite{Goncharov:2010jf,Duhr:2011zq}. We define the
symbol of a polylogarithm $F$ of weight $w$ recursively from its
differential,
\begin{equation}\label{eq:symbol-definition}
 \dd F=\sum_a F_a\,\dd\log a
 \qquad\Longrightarrow\qquad
 \mathcal S_w(F)=\sum_a\mathcal S_{w-1}(F_a)\otimes a.
\end{equation}
At weight one, $\mathcal S_1(\log a)=a$ and constants have zero
symbol. For $w>1$, we append the letter $a$ to the right of each
word in the symbol of the weight-$(w-1)$ function $F_a$. This gives
a linear combination of words $a_1\otimes\cdots\otimes a_w$.

\begin{samepage}
For example, to differentiate $\mathcal B_{2,19}$ in
Eq.~\eqref{eq:3pm-fiber-example}, we use $\dd H_1(z)=-\dd\log(1-z)$
and $\dd H_{1,0}(z)=\log z\,\dd H_1(z)$. We obtain
\begin{equation}\label{eq:symbol-example}
\begin{aligned}
 \dd\mathcal B_{2,19}
 &=-(\log\alpha+i\pi)\,\dd\log(1-\alpha)
   +(\log\beta+i\pi)\,\dd\log(1-\beta),\\
 \mathcal S_2(\mathcal B_{2,19})
 &=-\alpha\otimes(1-\alpha)+\beta\otimes(1-\beta).
\end{aligned}
\end{equation}
The constant $i\pi$ drops out because $\mathcal S_1(\log z+i\pi)=z$.
\end{samepage}

We consider the span over $\mathbb Q(i)$ of the symbols of the
functions multiplying independent rational coefficients in the
waveform, treating powers of $L$, $\pi$ and zeta values as part
of the coefficients. In the symbols of $\mathcal B_{3,4}$ and
$\mathcal B_{3,5}$, for instance, the letters $1\pm it$ combine into $1+t^2$.
Table~\ref{tab:functions} counts generators once, while products
contribute to the symbol through shuffles~\cite{Duhr:2011zq}.
At 6PM the five weight-six generators and products of lower-weight
functions give seven independent weight-six symbols.

Two letters are \emph{adjacent} if they occupy consecutive positions
in a word. In Eq.~\eqref{eq:symbol-example}, $\alpha$ is followed by
$1-\alpha$ and $\beta$ by $1-\beta$. Adjacency conditions constrain
the coefficients of such ordered pairs anywhere in a word.

\begin{figure}[t]
 \centering
 \definecolor{mirrorblue}{HTML}{205D80}
 \definecolor{pointorange}{HTML}{AE461E}
 \begin{tikzpicture}[
   font=\small,
   mirror/.style={draw=mirrorblue,line width=0.85pt},
   markpoint/.style={inner sep=0pt,outer sep=0pt,minimum size=7.5pt},
   two/.style={markpoint,circle,fill=pointorange,draw=white,line width=0.7pt},
   three/.style={markpoint,circle,fill=white,draw=mirrorblue,line width=1.1pt},
   four/.style={markpoint,rectangle,fill=mirrorblue,draw=white,line width=0.7pt}]
  \begin{scope}[x=1.4cm,y=1.4cm]
   \draw[black!55,dashed] (-1.5,-1.5) rectangle (2.5,2.5);
   \foreach \pos/\val in {-1/-1,0/0,1/1,2/\infty} {
    \draw[mirror] (\pos,-1.5) -- (\pos,2.5) node[above,black] {$\alpha=\val$};
    \draw[mirror] (2.5,\pos) -- (-1.5,\pos) node[left,black] {$\beta=\val$};
   }
   \draw[mirror] (-1.5,-1.5) -- (2.5,2.5);
   \draw[mirror] (-1.5,1.5) -- (1.5,-1.5) (1.5,2.5) -- (2.5,1.5);
   \foreach \p in {-1,1} {
    \foreach \q in {0,2} {
     \node[two] at (\p,\q) {};
     \node[two] at (\q,\p) {};
    }
    \node[three] at (\p,1) {};
    \node[three] at (\p,-1) {};
   }
   \node[two] at (0,2) {};
   \node[two] at (2,0) {};
   \node[four] at (0,0) {};
   \node[four] at (2,2) {};
  \end{scope}
  \matrix[anchor=north,column sep=2pt,nodes={anchor=center}] at (0.7,-2.35) {
   \node[two] {};   & \node {Double point};    &[15pt]
   \node[three] {}; & \node {Triple point};    &[15pt]
   \node[four] {};  & \node {Quadruple point}; \\
  };
 \end{tikzpicture}
 \caption{Singular curves on the product of two real projective lines.
 The coordinates are $\arctan\alpha$ and $\arctan\beta$ modulo $\pi$,
 with opposite edges identified. Each of the ten orange points
 gives one adjacency condition in Eq.~\eqref{eq:double-point-adjacency}.}
 \label{fig:B3-arrangement}
\end{figure}
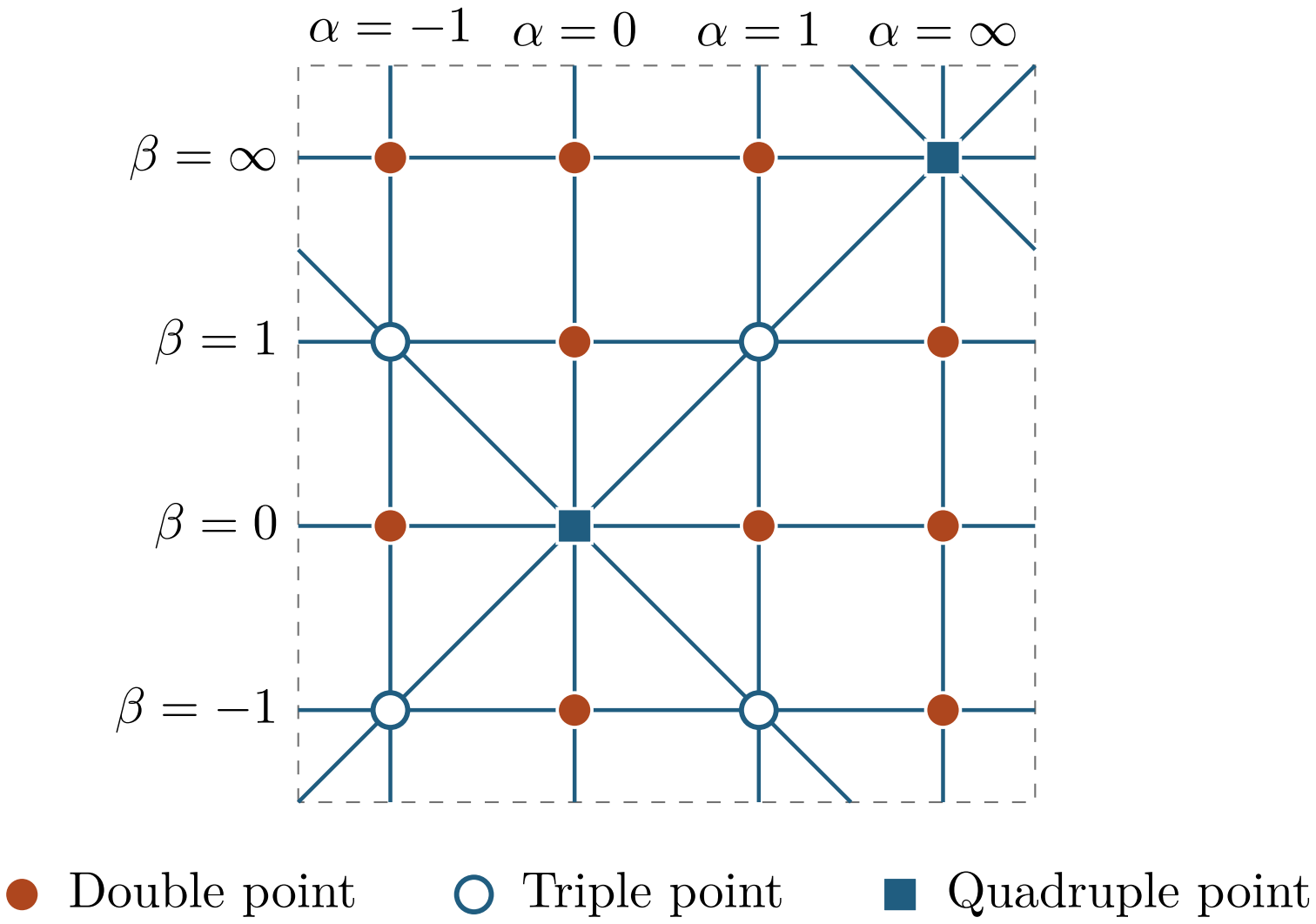

The zeros of the eight letters in Eq.~\eqref{eq:new_alfabet}
define eight lines in the $(\alpha,\beta)$ plane.
Together with the line at infinity they form the $B_3$ reflection
arrangement in $\mathbb P^2$~\cite{OrlikTerao}. To study adjacency
it is useful to let $\alpha$ and $\beta$ go to infinity independently.
On $\mathbb P^1_\alpha\times\mathbb P^1_\beta$ the logarithmic
differentials have poles along the curves shown in
Fig.~\ref{fig:B3-arrangement},
\begin{equation}\label{eq:singular-curves}
 \alpha=p,\qquad \beta=q,\qquad \alpha=\pm\beta,
 \qquad p,q\in\{0,1,-1,\infty\}.
\end{equation}
Exactly two curves meet at $(p,q)$ whenever $p\ne\pm q$.
There are ten such double points, four at finite values of
$\alpha,\beta$ and six at infinity.

To see what happens at a double point, fix all but two consecutive
entries of the symbol and denote the coefficient of $a\otimes b$
in these entries by $c_{ab}$. Integrability requires~\cite{Chen:1977Iterated,Duhr:2011zq}
\begin{equation}
 \sum_{a,b}c_{ab}\,\dd\log a\wedge\dd\log b=0.
\end{equation}
At $(0,1)$, for example, only $\alpha$ and $1-\beta$ vanish.
Taking residues at $\alpha=0$ and $\beta=1$ gives
$c_{\alpha,1-\beta}=c_{1-\beta,\alpha}$. In the waveform
both coefficients vanish separately, so $\alpha$ and $1-\beta$
never occur next to each other in either order.

This stronger condition follows from the canonical differential
equations~\eqref{eq:canonical8}. Denote the residues of $\Omega$
along $\alpha=p$ and $\beta=q$ by $\mathsf M_{\alpha=p}$ and
$\mathsf M_{\beta=q}$, respectively. At infinity we take the
residue in the coordinate $1/\alpha$ or $1/\beta$. Multiplying
the matrices in Appendix~\ref{app:DEQ} gives, for arbitrary
values of the exponents,
\begin{equation}\label{eq:double-point-adjacency}
 \mathsf M_{\alpha=p}\mathsf M_{\beta=q}
 =\mathsf M_{\beta=q}\mathsf M_{\alpha=p}=0
 \qquad (p\ne\pm q).
\end{equation}
Iterating the differential equations associates a product of
matrices with each symbol word. Taking residues in two adjacent
entries therefore gives zero at every double point, in either
order. This identity survives differentiation with respect to
the auxiliary exponents. The contribution from $R^{\rm up}$
contains at most single logarithms through 6PM.

At infinity a single residue can involve several letters.
For example, $\dd\log b$ has residue $-1$ at $\beta=\infty$
for each of the five letters that depend on $\beta$. The point
$(-1,\infty)$ therefore gives
\begin{equation}
 \sum_{b\in\{\beta,\,1\pm\beta,\,\alpha\pm\beta\}}c_{1+\alpha,b}=0
\end{equation}
and the same relation with the entries reversed. Two of the
conditions at infinity are particularly simple in the $(x,t)$
alphabet. At $(0,\infty)$ the residue matrices are
$\mathsf M_{t-ix}$ and $\mathsf M_{1-ixt}$, so $t-ix$ and
$1-ixt$ never occur next to one another. The point $(\infty,0)$
similarly excludes the pair $(t+ix,1+ixt)$.

Differentiating a weight-$w$ function gives a sum of logarithmic
differentials multiplied by functions of weight $w-1$, as in
Eq.~\eqref{eq:symbol-definition}.\footnote{The same functions $F_a$
enter the $(w-1,1)$ component of the coproduct,
$\Delta_{w-1,1}F=\sum_a F_a\otimes\log a$~\cite{Goncharov:2002Galois,Duhr:2012fh,Dixon:2013eka}.
The symbol of $F_a$ is the coefficient of the final letter $a$
in the symbol of $F$.}
Remarkably, through 6PM, the symbols of these lower-weight functions
can always be expressed in terms of those already present in the
waveform. We refer to this property as closure under differentiation.
It does not follow from the canonical differential equations
alone.\footnote{For comparison, the symbols of the master integrals
span spaces of dimensions $8$, $39$, $142$, $381$, $842$ and
$1\,671$ at weights one through six, respectively.}

Consider the weight-six column of Table~\ref{tab:symbol-dimensions}.
The space of integrable linear combinations of the $8^6=262\,144$
words has dimension $37\,969$. Imposing adjacency at the ten double
points reduces this to $8\,427$. To impose closure under differentiation,
we use the space spanned by the weight-five symbols of the waveform.
Its dimension is $37$ (last row of the preceding column). Requiring
the coefficient of each final letter to lie in this space leaves $27$
independent weight-six symbols. The three modes together span a
seven-dimensional subspace.

\begin{table}[!htb]
\centering
\small
\begin{tabular}{@{}lrrrrrr@{}}
\toprule
Weight $w$ & 1 & 2 & 3 & 4 & 5 & 6\\
\midrule
All words in $\mathbb A$       & 8 & 64 & 512 & $4\,096$ & $32\,768$ & $262\,144$\\
Integrability                  & 8 & 49 & 272 & $1\,441$ & $7\,448$  & $37\,969$\\
Adjacency at the ten double points & 8 & 39 & 164 & 637 & $2\,356$ & $8\,427$\\
Closure under differentiation  & 8 & 39 & 128 & 215 & 104 & 27\\
\midrule
Waveform through 6PM           & 8 & 34 & 86  & 83 & 37 & 7\\
\bottomrule
\end{tabular}
\caption{\label{tab:symbol-dimensions}
\small{Each column starts with all $8^w$ words. The next three rows
give the dimensions that remain after imposing each condition in turn.
The products of GPLs in Sec.~\ref{sec:solving-masters} give
$\sum_{j=0}^w5^j3^{w-j}$ independent integrable symbols (second row).
The last row counts independent symbols in the three modes before
factorization, including products. To impose closure at weight $w$,
we use the last row at weight $w-1$, with the unit at weight zero.}}
\end{table}

At weight two, the ten adjacency conditions in
Eq.~\eqref{eq:double-point-adjacency} reduce the dimension from $49$
to $39$. Closure adds no constraint since the weight-one symbols
span all eight letters. The waveform spans a $34$-dimensional
subspace at weight two (last row).

Repeated differentiation removes letters from the right. By closure,
fixing all but the first two entries of a higher-weight symbol in the
waveform therefore gives a linear combination of $a\otimes b$ in this
$34$-dimensional space. Pairs later in the symbol need not lie in
this space. If we include
all adjacent pairs from the waveform through 6PM, holding the other
entries fixed, the dimension increases from $34$ to $38$, one less
than the $39$ allowed by adjacency. In the alphabet of
Eq.~\eqref{eq:new_alfabet}, the additional constraint is
\begin{equation}\label{eq:waveform-pair-relation}
 c_{\alpha+\beta,\alpha+\beta}
 +2\sum_{b\in\{1\pm\alpha,\,1\pm\beta\}}c_{\alpha+\beta,b}=0.
\end{equation}
This relation holds for the waveform through 6PM but fails for
generic values of the exponents in Eq.~\eqref{eq:family}. We do
not impose it when counting allowed symbols in
Table~\ref{tab:symbol-dimensions}.

Under $t\mapsto-t$, $\alpha$ and $\beta$ go to their inverses,
so $\dd\log\alpha$ and $\dd\log\beta$ are odd. The six even
differentials admit a basis $\dd\log a$ in the $C_2$ alphabet of
four-point integrals with one off-shell leg~\cite{Gehrmann:2000zt,Chicherin:2020umh},
\begin{equation}
 a\in\{u_C,v_C,1-u_C,1-v_C,u_C+v_C,1-u_C-v_C\},
\end{equation}
where $u_C=-t^2$ and $v_C=-x^2(1+t^2)/(1-x^2)$.
Cluster adjacency forbids nine pairs of coordinates that belong
to no common cluster~\cite{Drummond:2017ssj}. Only two of these
pairs are absent in the waveform through 6PM. With $z_1=u_C$ and
$z_2=v_C$ in Eq.~(10) of Ref.~\cite{Chicherin:2020umh}, the
double points $(-1,0)$ and $(-1,\infty)$ together exclude
$(a_2,a_5)$, while $(0,1)$ and $(\infty,1)$ exclude $(a_3,a_6)$,
in both orders.

\subsection{Checks}
\label{sec:checks}

At each PM order we checked the Teukolsky equation for the radial
solutions and the Green function~\eqref{eq:green} separately for the
coefficients of $\mathcal I_0$ and $\mathcal I_1$. We verified
exactly that the Wronskian is constant and that the Green function
is continuous at $r=r'$ with the required jump in its radial
derivative. Independent sums of the near- and far-zone MST series
differ from our solutions by terms of the first omitted PM order.
The transmission amplitude of $R^{\rm up}$ agrees with the value
computed using the Black Hole Perturbation Toolkit~\cite{BHPToolkit}.

For the waveform itself, we verified that all three modes vanish
as $u\to-\infty$ ($t\to0^+$) at every order through 6PM, as
required by our choice of integration constants in
Sec.~\ref{sec:frames}. The late-time strain therefore gives the
gravitational-wave memory, the net change in
strain~\cite{Zeldovich:1974gvh,Braginsky:1985vlg,Braginsky:1987kwo}.
This linear memory arises from the deflection of the
particle~\cite{Riva:2023xxm,Kavanagh:2026tdw}.
At 1PM the leading soft-graviton
theorem~\cite{Weinberg:1964ew,Weinberg:1965nx,Strominger:2014pwa,Laddha:2018rle}
independently predicts this change in the transverse-traceless
strain in the direction $\hat n$,
\begin{equation}
 \Delta h_{ij}^{\rm TT}
 =\frac{4G}{r_{\rm obs}}
 \Delta\left[
 \frac{E\,v_i v_j}{1-\hat n\cdot\bm v}
 \right]^{\rm TT},
\end{equation}
where $E$ and $\bm v$ are the particle's energy and velocity, and
$\Delta$ denotes the outgoing value minus the incoming value.
Using the leading-order scattering angle
$\chi=2\g(1+v^2)+\mathcal O(\g^2)$ and projecting onto the
quadrupolar modes, we find
$\Delta W^{(1)}_{20}=\Delta W^{(1)}_{21}=0$ and
\begin{equation}\label{eq:quadrupole-memory}
 \Delta W^{(1)}_{22}
 =\frac{12i\gamma^2(1+v^2)}{v^3}
 \left[\gamma^4 v(3-5v^2)+3\log x\right],
\end{equation}
in agreement with the $u\to+\infty$ limits of our modes.

The soft theorems also constrain how the modes approach their
limiting values~\cite{Sen:2024qzb,Karan:2026jzs}. The logarithmic term
in the subleading soft theorem~\cite{Laddha:2018myi,Laddha:2018vbn,Sahoo:2018lxl,Saha:2019tub}
reproduces the $1/u$ tails at both early and late times at 1PM and
at early times at 2PM. At 2PM the logarithmic term in the
subsubleading soft theorem~\cite{Sahoo:2020ryf,Sahoo:2021ctw}
also reproduces the coefficients of $\log|u|/u^2$ as
$u\to\pm\infty$. These checks hold for all three source-frame modes
at arbitrary velocity.

To compare waveforms at finite $u$, we must also specify the
initial strain. Since $\psi_4$ fixes the second time derivative
of the strain, it leaves an additive constant undetermined.
After matching axes and helicity conventions, we find that our 1PM
$(2,0)$ and $(2,1)$ modes agree with those of Ref.~\cite{DeAngelis:2026kew}. We recover
their $(2,2)$ mode by subtracting half the memory,
\begin{equation}\label{eq:static-offset}
 W^{(1)}_{22}(x,t)\ \longrightarrow\
 W^{(1)}_{22}(x,t)-\frac12\Delta W^{(1)}_{22}.
\end{equation}
The early- and late-time values become $-\Delta W^{(1)}_{22}/2$ and
$+\Delta W^{(1)}_{22}/2$, leaving the memory unchanged. The two
waveforms then agree at all incoming velocities and retarded times. At first order in the mass ratio, our 2PM modes also agree with
those of Ref.~\cite{2-loop-WF}.

We compared the PN expansion of our 6PM waveform~\cite{github_repo}
with the 20PN results of Ref.~\cite{Kavanagh:2026tdw} and found
agreement for all three quadrupolar modes at every point tested.
Using the methods of Sec.~\ref{sec:recurrences}, we extended the
direct PN calculation to 100PN at 1PM and 2PM and found full
agreement at all retarded times.

\begin{figure}[t]
 \centering
 \includegraphics[width=\linewidth]{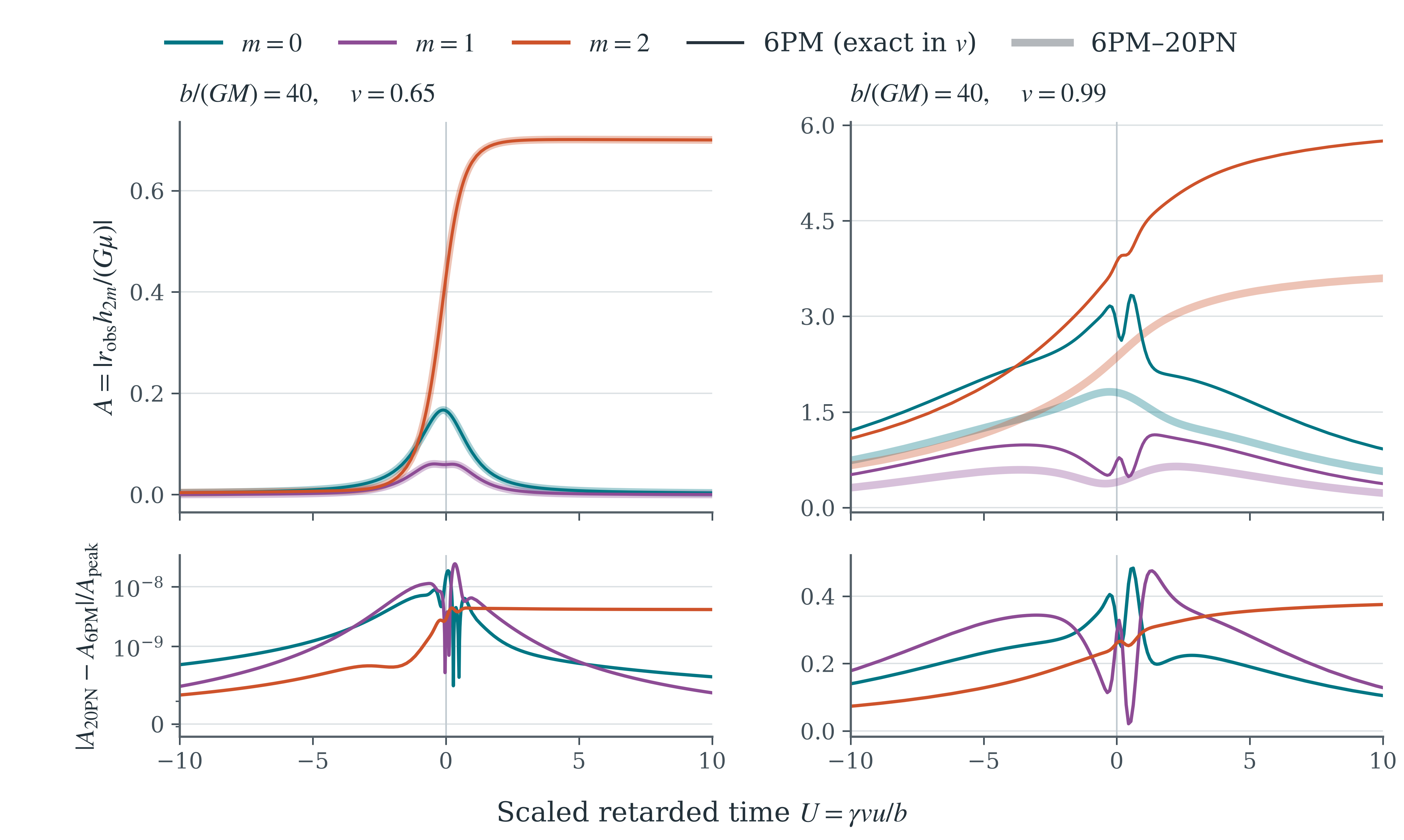}
 \caption{\small Quadrupolar amplitudes
 $A_{2m}=\lvert r_{\rm obs}h_{2m}/(G\mu)\rvert$
 at $b/(GM)=40$ for $v=0.65$ and $0.99$.
 The thin curves retain the full velocity dependence through 6PM.
 The thicker, lighter curves show the 20PN expansion.
 The lower panels show
 $\lvert A_{2m}^{\rm 6PM\text{--}20PN}-A_{2m}^{\rm 6PM}\rvert
 /A_{2m,\rm peak}^{\rm 6PM}$, with the peak taken separately for each
 mode over the displayed time interval.}
 \label{fig:quadrupole-amplitude}
\end{figure}

\subsection{Comparison with the 20PN expansion}
\label{sec:pn-comparison}

\begin{figure}[t]
 \centering
 \includegraphics[width=\linewidth]{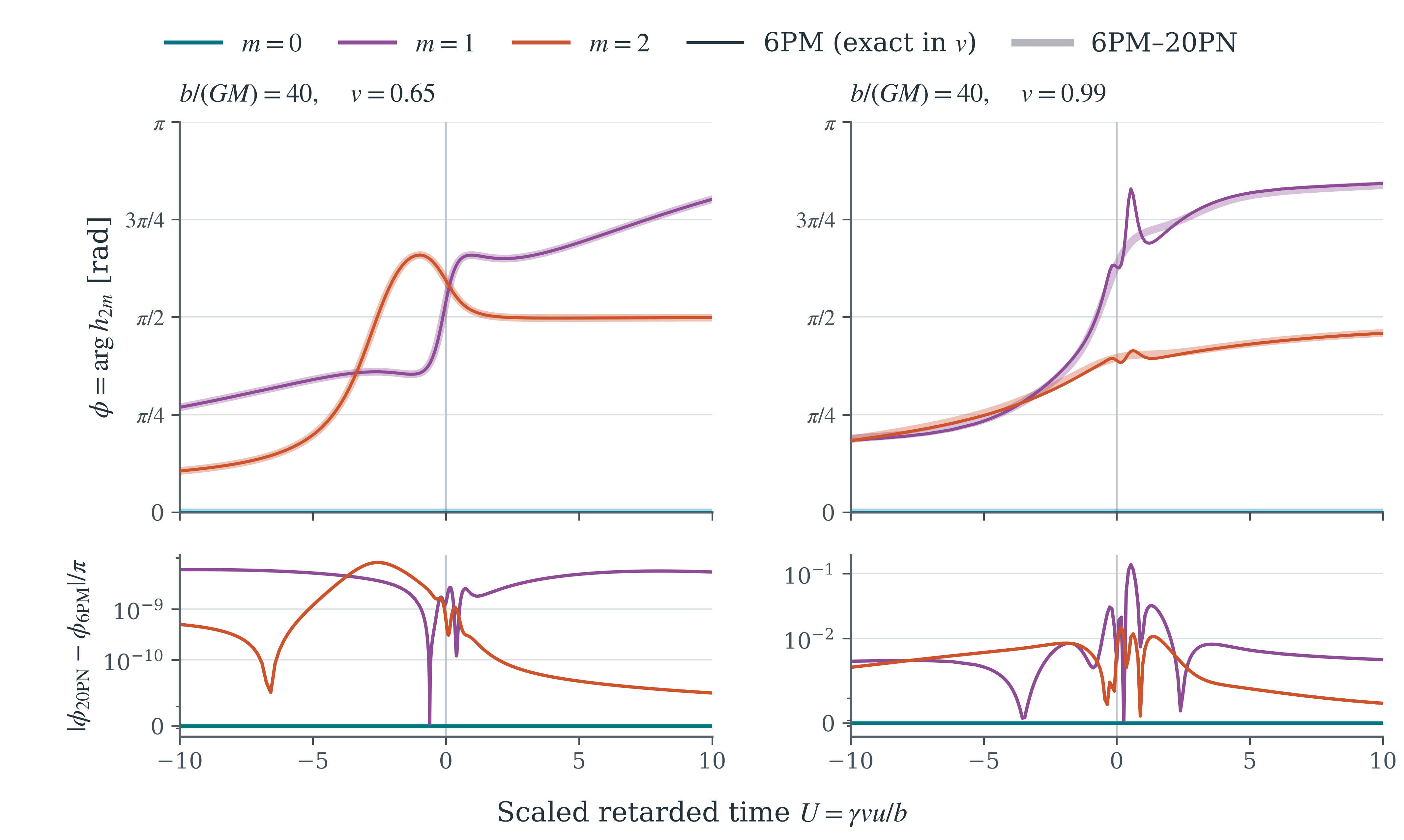}
 \caption{\small Quadrupolar phases for the encounters in
 Fig.~\ref{fig:quadrupole-amplitude}, with the same line styles.
 The upper panels show $\arg h_{2m}$ on $[0,\pi]$.
 The lower panels show the magnitude of the shortest angular
 difference between the two curves, divided by $\pi$.}
 \label{fig:quadrupole-phase}
\end{figure}

To illustrate the effect of truncating the velocity expansion,
Figs.~\ref{fig:quadrupole-amplitude} and~\ref{fig:quadrupole-phase}
compare two encounters at $b/(GM)=40$, with incoming speeds
$v=0.65$ and $0.99$. We work in the source frame with zero incoming
strain and plot both encounters against $U=\gamma vu/b$, where
$\gamma=(1-v^2)^{-1/2}$. We denote the modes summed through 6PM by
$h_{2m}^{\rm 6PM}$ and their 20PN expansions~\cite{Kavanagh:2026tdw} by
$h_{2m}^{\rm 6PM\text{--}20PN}$. The phases are displayed on
$[0,\pi]$. The real $m=0$ mode remains positive in both encounters
throughout the plotted interval, so its phase is zero.

At $v=0.65$, the two calculations are visually indistinguishable
on the amplitude and phase plots. At $v=0.99$, the amplitude
difference reaches about $48\%$ of the peak 6PM amplitude in
$m=0$, and the phase difference reaches about $0.43$ radians in
$m=1$.

\begin{samepage}
The 20PN approximation is thus less accurate for the encounter
with the smaller deflection. At~$b=40GM$,
Eq.~\eqref{eq:scattering-angle} gives $\chi\simeq0.186$ radians
at $v=0.65$ and $\chi\simeq0.109$ radians at $v=0.99$.\par
\end{samepage}

Since both waveforms are computed through 6PM and at first order
in the mass ratio, the differences shown in the lower panels
isolate the error from truncating the velocity expansion at 20PN.
Comparing $h_{2m}^{\rm 6PM}$ with numerical GSF waveforms for the
same encounters would allow us to assess the PM truncation error
separately.

\section{Factorized waveform in the time domain}
\label{sec:factorized}

Comparing successive PM orders through 6PM, we find that all three
quadrupolar modes admit the same differential factorization.
It combines a rotation and a shift in retarded time with a
differential operator acting on a simpler waveform.

At every order through 6PM, $L=\log(4GM/b)$ enters the waveform
only in the combination $u-2GM L$. Taylor expanding the 1PM
waveform in this shift generates the highest power of $L$ at
each order, from $L$ at 2PM to $L^5$ at 6PM. Applying the same
shift to the $L$-independent terms at 2PM and above generates
the remaining powers of $L$.

This constant shift is part of a more general time delay. For
radiation emitted long before closest approach, both the particle's
motion and the propagation of the wave contribute logarithms of
$r$ to the retarded time. On the incoming branch, the particle's
Schwarzschild time $t_{\rm p}$ satisfies~\cite{Fucito:2024wlg}
\begin{equation}\label{eq:incoming-log-coefficient}
\begin{aligned}
 \frac{\dd t_{\rm p}}{\dd r}
 &=-\frac{\gamma}{(1-2GM/r)
 \sqrt{\gamma^2-(1-2GM/r)(1+\gamma^2 v^2 b^2/r^2)}}\\
 &=-\frac{1}{v}-\frac{GM}{r}\,\kappa+\mathcal O(r^{-2}),
 \qquad \kappa=\frac{3v^2-1}{v^3}.
\end{aligned}
\end{equation}
The $1/r$ term integrates to a logarithmic correction to uniform
motion with coefficient $-GM\kappa$. Denoting the integration
constant by $-\Delta u_{\rm p}$, we find
\begin{equation}\label{eq:factorized-incoming-asymptote}
 t_{\rm p}(r)=-\frac{r}{v}-GM\kappa\log\frac{2r}{b}
 -\Delta u_{\rm p}+\mathcal O(r^{-1}).
\end{equation}
Setting $t_{\rm p}=0$ at closest approach fixes $\Delta u_{\rm p}$.
The wave acquires a further logarithmic delay from the tortoise
coordinate $r_*=r+2GM\log(r/(2GM)-1)$. The coefficient of
$\log(2r/b)$ in $t_{\rm p}-r_*$ is therefore $-GM(2+\kappa)$.

We can follow both logarithms through the Fourier transform
using the usual factorization of frequency-domain
waveforms~\cite{Fucito:2023afe,Fucito:2024wlg,Ivanov:2025ozg,Parra-Martinez:2026gwu}.
Let $\nu_\ell$ denote the renormalized angular momentum of
Sec.~\ref{sec:homogeneous} at fixed $\ell$. With the retarded
prescription, the radial power, Coulomb phase and gamma functions
combine to give
\begin{equation}\label{eq:frequency-tail-factors}
 (-2i\omega r)^{\nu_\ell-\ell}(-4iGM\omega)^{2iGM\omega}
 \frac{\Gamma(2\ell+2)}{\Gamma(\ell-1)}
 \frac{\Gamma(\nu_\ell-1-2iGM\omega)}{\Gamma(2\nu_\ell+2)}.
\end{equation}
In the time domain $-iGM\omega$ acts as $\mathscr D=GM\partial_u$.
We write $\nu_\ell(\mathscr D)$ for $\nu_\ell$ evaluated at
$X=-4\mathscr D$ and suppress its argument below.

By Eq.~\eqref{eq:factorized-incoming-asymptote}, the source phase
$e^{i\omega t_{\rm p}}$ contains $(2r/b)^{-iGM\omega\kappa}$.
At early times $2r/b=y+1/y\sim1/y$ on the unperturbed orbit.
Multiplying the source phase by Eq.~\eqref{eq:frequency-tail-factors},
we collect the powers that generate logarithms of $y$ and frequency
into $y^{c_0}(-i\bar\omega+0)^{-\varepsilon}$, where
\begin{equation}
 c_0=\ell-\nu_\ell-\kappa\mathscr D,\qquad
 \varepsilon=\ell-\nu_\ell+2\mathscr D .
\end{equation}
The exponent of $t/x$ in the early-time integrals is therefore
$c_0-\varepsilon=-(2+\kappa)\mathscr D$, with the same $2+\kappa$
that appears in $t_{\rm p}-r_*$.

The orbital integral also produces gamma functions of $c_0$
and $\varepsilon$. To match the Fourier normalization of
Eq.~\eqref{eq:fourier}, we divide the early-time $\sigma_*$ integral in
Eq.~\eqref{eq:boundary-s-integral} by
$\Gamma(1+\varepsilon)=\varepsilon\Gamma(\varepsilon)$.
This leaves the ratio
\begin{equation}\label{eq:source-gamma-ratio}
 \frac{\Gamma(1+c_0-\varepsilon)}{\Gamma(1+c_0)}
 =\frac{\Gamma\big(1-(2+\kappa)\mathscr D\big)}
        {\Gamma\big(\ell+1-\nu_\ell-\kappa\mathscr D\big)}.
\end{equation}
Combining this ratio with the gamma functions in
Eq.~\eqref{eq:frequency-tail-factors} defines the operator
\begin{equation}\label{eq:factorization-gamma}
\begin{aligned}
 \mathcal T_\ell(\mathscr D)
 ={}&\frac{\Gamma(2\ell+2)\,\Gamma\big(\nu_\ell-1+2\mathscr D\big)}
           {\Gamma(\ell-1)\,\Gamma(2\nu_\ell+2)}
 \frac{\Gamma\big(1-(2+\kappa)\mathscr D\big)}
      {\Gamma\big(\ell+1-\nu_\ell-\kappa\mathscr D\big)}.
\end{aligned}
\end{equation}
Here $\nu_\ell(0)=\ell$ and $\mathcal T_\ell(0)=1$.

With $k=1-x^2=2v/(1+v)$, the $\sigma_*$ integral also gives the factor
$k^{-\varepsilon}=k^{\nu_\ell-\ell}k^{-2\mathscr D}$.
We include the first factor in the propagation operator
$\mathcal T_\ell(\mathscr D)\,k^{\nu_\ell-\ell}$. The second
combines with $(4GM/b)^{-2\mathscr D}$ from the Coulomb phase
to shift the argument of the waveform from $u$ to $u-2GM\log(4GMk/b)$.
Since $\log(4GMk/b)=L+\log k$, the Coulomb phase supplies the
shift $-2GM L$ and the $\sigma_*$ integral contributes $-2GM\log k$.

The logarithms in $t_{\rm p}-r_*$ determine how the delay varies
along the orbit. At the endpoint $y=t/x$ in
Eq.~\eqref{eq:Gamma_contour}, we have $2r/b\sim x/t$ as $t\to0^+$.
The orbital correction to $-r/v$ in
Eq.~\eqref{eq:factorized-incoming-asymptote} thus becomes
$GM\kappa\log(t/x)-\Delta u_{\rm p}$, while wave propagation
contributes the remaining $2GM\log t$.

To absorb both delays into the argument of the waveform, recall
that $u=b(t-1/t)/(2\gamma v)$ by Eq.~\eqref{eq:kinematic-variables}.
We define $\widetilde t$ by the same relation after subtracting
the delays from $u$. Evaluating them at $\widetilde t$ gives
\begin{equation}\label{eq:factorized-time-map}
\begin{aligned}
 u={}&\frac{b}{2\gamma v}
 \left(\widetilde t-\frac{1}{\widetilde t}\right)
 +GM\kappa\log\frac{\widetilde t}{x}-\Delta u_{\rm p}
 +2GM\log\frac{4GMk\widetilde t}{b}.
\end{aligned}
\end{equation}
At fixed $u$ we choose the positive solution that tends to $t$
as $G\to0$. For $v=1/2$ we have $\kappa=-2$, so the logarithms
of $\widetilde t$ cancel and only a constant shift in $u$ remains.

To isolate the phase due to orbital deflection, we introduce
the \emph{incoming frame}. Its positive $y$-axis points along
the incoming velocity and its positive $x$-axis along the impact
parameter vector. At fixed incoming data these axes are independent
of $G$. In the source frame of Sec.~\ref{sec:frames}, the $y$-axis
bisects the scattering angle $\chi$. We therefore
obtain the incoming frame by rotating the source-frame axes
about the $z$-axis by $-\chi/2$. This rotation increases the
azimuth by $\chi/2$. The factor $e^{im\phi}$ in the spherical
harmonics then gives
\begin{equation}\label{eq:frame-rotation}
 h_{\ell m}^{\rm inc}(u)=e^{-im\chi/2}h_{\ell m}^{\rm src}(u).
\end{equation}

We can now test the differential factorization at arbitrary $u$. In the
incoming frame we apply the propagation operator to a dimensionless
remainder $\widetilde h_{2m}$ evaluated at $\widetilde t(u)$.
Rotating back to the source frame using Eq.~\eqref{eq:frame-rotation}
supplies the phase $e^{im\chi/2}$.

Suppressing the $x$ dependence
of the remainder, we write
\begin{equation}\label{eq:time-factorization}
\boxed{
\begin{aligned}
 h_{2m}(u)={}&\mathcal N_{2m}\,e^{im\chi/2}\,
 \mathcal T_2(\mathscr D) k^{\nu_2(\mathscr D)-2}\,
 \widetilde h_{2m}\big(\widetilde t(u)\big).
\end{aligned}
}
\end{equation}
In the $(t,k)$ basis, this formula resums the zeta values
and all explicit powers of $\pi$, $L$, $\log t$ and $\log k$.
We checked this through 6PM for all three modes at a sample of
kinematic points over finite fields, retaining the full velocity
dependence and both $R_-$ and $R^{\rm up}$.

To see how the constants arise, we expand
Eq.~\eqref{eq:time-factorization} at fixed $u$, $b$ and $v$.
Each power of $\mathscr D$ raises the PM order by one. Since
the remainder starts at 1PM, we need the phase, propagation
operator and time shift through $G^5$ to recover the 6PM waveform.
For a Schwarzschild geodesic the scattering angle is
\begin{align}
 \frac{\chi}{2}
 ={}&\g(1+v^2)+\frac{3\pi}{8}\g^2 (4v^2+v^4)+\frac{\g^3}{3}(-1+15v^2+45v^4+5v^6)+\frac{105\pi}{128}\g^4 (16v^4+16v^6+v^8) \nonumber\\
 &+\frac{\g^5}{5}(1-15v^2+210v^4+1050v^6+525v^8+21v^{10})
 +\mathcal O(\g^6). \label{eq:scattering-angle}
\end{align}
Expanding $e^{im\chi/2}$ mixes PM orders. For instance, the
2PM term in $\chi$ multiplies the 1PM waveform and generates
a contribution proportional to $im\pi$ at 3PM.

For the quadrupole the renormalized angular momentum is
\begin{equation}\label{eq:nu2-expansion}
 \nu_2(\mathscr D)
 =2+\frac{214}{105}\mathscr D^2
   -\frac{3390466}{1157625}\mathscr D^4
   +\mathcal O(\mathscr D^6).
\end{equation}
The propagation operator then has the expansion
\begin{equation}
\begin{aligned}
 &\mathcal T_2(\mathscr D)\,k^{\nu_2(\mathscr D)-2}=1+
 \left[
  2(2+\kappa)\zeta_2
  +\frac{214}{105}\left(\log k-\frac{137}{30}\right)
 \right]\mathscr D^2+\mathcal O(\mathscr D^3).
\end{aligned}
\end{equation}
Acting on the 1PM waveform, the $\mathscr D^2$ term generates
contributions at 3PM proportional to $\zeta_2=\pi^2/6$ and to
the tail logarithm $\log k=\log v+\log[2/(1+v)]$. At higher
orders the gamma functions in $\mathcal T_2$ generate higher
zeta values and $k^{\nu_2-2}$ generates powers of $\log k$.

Since the operator has no term linear in $\mathscr D$, only the
rotation and the time shift affect the 2PM coefficient. To invert
Eq.~\eqref{eq:factorized-time-map} at fixed $u$, we need the
constant part of the orbital delay. Expanding the geodesic in
$\g$ gives
\begin{equation}\label{eq:geodesic-time-delay}
\begin{aligned}
 \frac{\Delta u_{\rm p}}{GM}
 ={}&\frac{1}{v^3}+\frac{15\pi}{4}\g v
   +\frac{\g^2}{2v^3}(1-7v^2+35v^4+35v^6)\\
 &+\frac{105\pi}{32}\g^3 v^3(8+3v^2)\\
 &+\frac{\g^4}{4v^3}(-1+11v^2-66v^4+462v^6+1155v^8+231v^{10})
 +\mathcal O(\g^5).
\end{aligned}
\end{equation}
At fixed $\widetilde t$ we denote the first-order shift in $u$
by $GM\tau_1(\widetilde t)$. Reading off this shift from
Eq.~\eqref{eq:factorized-time-map} and inverting at fixed $u$ gives
\begin{align}
 \tau_1(t)&=(2+\kappa)\log t-\kappa\log x+2\log k+2L-v^{-3},\\
 \widetilde t(u)&=t(u)-\frac{2GM\gamma v}{b}
 \frac{t^2}{1+t^2}\,\tau_1(t)+\cdots .
 \label{eq:shifted-time-expansion}
\end{align}
The factor multiplying $-GM\tau_1(t)$ is $\dd t/\dd u$.
To reconstruct $h_{2m}$ we expand $\widetilde t(u)$ before
applying the derivatives in Eq.~\eqref{eq:time-factorization}.

Extracting the remainder from $h_{2m}$ reverses this order.
After dividing by $\mathcal N_{2m}e^{im\chi/2}$, we apply the
inverse propagation operator at fixed $u$. We then substitute
$u=u(\widetilde t)$ from Eq.~\eqref{eq:factorized-time-map} and
expand at fixed $\widetilde t$. The 1PM coefficient is unchanged.
Denoting the 2PM coefficient of the remainder by $\widetilde W^{(2)}_{2m}$,
we have
\begin{equation}\label{eq:factorized-remainder-leading}
 \widetilde h_{2m}(\widetilde t)
 =\frac{\g}{\gamma^2}\,W^{(1)}_{2m}(x,\widetilde t)
 +\left(\frac{\g}{\gamma^2}\right)^2\widetilde W^{(2)}_{2m}(x,\widetilde t)
 +\mathcal O\!\left[\left(\frac{\g}{\gamma^2}\right)^3\right].
\end{equation}
Evaluating the $W^{(n)}_{2m}$ at $(x,\widetilde t)$ and removing
the rotation and the first-order time shift gives
\begin{equation}\label{eq:remainder-2pm-from-waveform}
 \widetilde W^{(2)}_{2m}
 =W^{(2)}_{2m}-im\gamma^2(1+v^2)W^{(1)}_{2m}
       +\tau_1(\widetilde t)\frac{k^3\widetilde t^2}{4x^3(1+\widetilde t^2)}
        \partial_{\widetilde t} W^{(1)}_{2m}.
\end{equation}
The derivative term has a plus sign because we now expand $u$
at fixed $\widetilde t$. The $2L$ term in $\tau_1$ thus cancels
the $L$ dependence of $W^{(2)}_{2m}$.

After this cancellation we can write the result in terms of the
logarithms $\ell_j$ of Eq.~\eqref{eq:explicit-logarithms} and nine
weight-two functions $F_j$. Evaluating $\ell_j$ and $\alpha,\beta$
at $(x,\widetilde t)$ and denoting the rational coefficients by
$B_j^{(m)},C_j^{(m)}$, we find
\begin{equation}\label{eq:remainder-2pm}
\begin{aligned}
 \widetilde W^{(2)}_{2m}
 ={}& B^{(m)}_0+\sum_{j=2}^{8} B^{(m)}_j\ell_j
             +\sum_{j=1}^{9} C^{(m)}_j F_j ,
\end{aligned}
\end{equation}
with $B_3^{(m)}=0$ for all three modes. For example, the function
$F_5=\ell_2(\ell_7-\ell_4)$ becomes
\begin{equation}
 F_5=\ell_2\bigl(\mathcal G_{1}-\mathcal G_{-\beta}
                              -\mathcal H_{0}-i\pi\bigr).
\end{equation}
Appendix~\ref{app:remainder} gives the functions $F_j$ and the
rational coefficients for $m=0$. The repository~\cite{github_repo} provides
the complete remainder for $m=0,1,2$ through 6PM.

Through 6PM the symbol spaces of the remainder close under
differentiation. At each weight the symbol space at a given PM
order contains that of the preceding order.

The differential factorization also restricts the first entry of the symbol.
The letters $\widetilde t$ and $1-x^2$ occur only in later
entries, leaving six possible first entries,
\begin{equation}\label{eq:remainder-first-entries}
 \{x,\,1+\widetilde t^2,\,\widetilde t\pm ix,\,1\pm ix\widetilde t\}.
\end{equation}
Of the ten double points in Fig.~\ref{fig:B3-arrangement}, only
$(0,\infty)$ and $(\infty,0)$ still give vanishing consecutive
residues after factorization. In the $(x,\widetilde t)$ alphabet
this excludes the pairs $(\widetilde t-ix,\,1-ix\widetilde t)$ and
$(\widetilde t+ix,\,1+ix\widetilde t)$ in both orders. The other
eight conditions already fail at weight two.

At weight six, the first-entry condition, integrability
and adjacency leave $15\,704$ independent symbols. Requiring the
coefficient of each final letter to lie in the span of the $36$
weight-five symbols of the remainder reduces this number to $31$.
The three modes span seven of these.

The $\ell$ dependence of Eq.~\eqref{eq:factorization-gamma}
suggests that the same propagation operator may also apply to
higher multipoles. For the quadrupole, geodesic motion and wave
propagation in Schwarzschild spacetime determine the resummed
factors through 6PM. Up to this order, the correction due to the
decaying solution $R_+$ in Eq.~\eqref{eq:cipriani-connection}
involves only rational functions and single logarithms
(see Appendix~\ref{sec:outgoing}). Starting at 7PM, we expect
additional transcendental terms from this solution to require
a modification of the differential factorization in
Eq.~\eqref{eq:time-factorization}.
\section{Conclusions}
\label{sec:conclusions}

In this paper, we have shown how to combine black-hole perturbation
theory with techniques developed for multiloop scattering amplitudes
to compute gravitational waveforms analytically at arbitrary velocity.
Applying these methods to the scattering of a compact object off a
Schwarzschild black hole, we obtained the quadrupolar waveform through
6PM at first order in the mass ratio.

Perhaps the most interesting outcome of our calculation is the insight
it provides into the structure of the waveform to all PM orders.
The appearance of a single family of integrals at every order places
strong constraints on the functions that can enter the waveform.
Moreover, the differential factorization uncovered by comparing
successive orders allows us to predict parts of the waveform from
lower-order results. It would be interesting to explore whether these
two observations could form the basis of a bootstrap approach to
gravitational waveforms.

We expect that the methods introduced in this paper will enable many more results in post-Minkowskian and gravitational self-force theory in the near future. More broadly, this work opens the relativistic scattering regime to systematic analytical self-force calculations at high orders in the weak-field expansion, without requiring a slow-motion approximation. We believe that these developments will lead to significant advances in the analytical description of the relativistic two-body scattering.

\section*{Acknowledgments}

We thank Donato Bini, Thibault Damour, Stefano De Angelis and Vincent He for useful discussions and/or collaboration on related topics. We are especially grateful to Niels Warburton for sharing the numerical data we used for comparisons. SM is grateful to Andrzej Pokraka for discussions and clarifications on delta-forms.
DU acknowledges sponsorship of the Italian Gruppo Nazionale per la Fisica Matematica (GNFM). The work of S.M. and J.P.-M. is supported by the European Research Council (ERC) under the European Union’s Horizon 2020 research and innovation programme, grant agreement ERC-StG-101221094 GravitaS.

\textit{Use of AI}. We used artificial intelligence tools to help
develop and automate code. We independently verified all results
and their scientific interpretation.

\bibliographystyle{utphys}
\IfFileExists{bibliography.bib}{%
  \bibliography{bibliography}%
}{%
  \bibliography{outputs/bibliography}%
}

\clearpage

\appendix


\section{A primer on twisted cohomology}
\label{app:twisted_cohomology}
\subsection{Basics}
\label{app:twisted_basics}
To count the independent source integrals in Eq.~\eqref{eq:family},
we write them as
\begin{equation}
\int_{\Gamma}\Phi\,\varphi\,,
\end{equation}
where $\varphi$ is a rational differential form and $\Phi$ is the multivalued
\emph{twist}. A \emph{twisted cycle} $\Gamma$ specifies a contour and
a branch of $\Phi$ along it. For reviews and applications in physics,
see Refs.~\cite{yoshida_hypergeometric_1997,AomotoKita,Mastrolia:2018uzb,Mizera:2019gea,Frellesvig:2019uqt,Frellesvig:2020qot,matsumoto_relative_2019-1,Brunello:2023rpq,Caron-Huot:2021xqj,Chen:2022lzr,e-collaboration:2025frv}.

The twist generally takes the form
\begin{equation}
\label{eq:twist}
\Phi = P_1(\bs{z})^{\mu_1}\ldots  P_r(\bs{z})^{\mu_r}\,,
\end{equation}
where the $P_k$ are polynomials in $\bs{z}\in\mathbb C^n$ and
the $\mu_k$ are noninteger exponents, as in Eq.~\eqref{eq:family}.
Let $\Sigma$ be the union of the branch divisors of $\Phi$.
For distinct irreducible factors $P_k$ in Eq.~\eqref{eq:twist},
\begin{align}\label{twistedvariety}
\Sigma=\bigcup_{k=1}^r\{\bs{z}\in\mathbb C^n:P_k(\bs{z})=0\}\,.
\end{align}
Let $D$ run over the irreducible divisors on which the family
allows poles of $\varphi$. The union of the untwisted divisors is
\begin{align}\label{onshellvariety}
    D_-=\bigcup_{D\not\subseteq\Sigma}D\,.
\end{align}
For the family in Eq.~\eqref{eq:family},
Eqs.~\eqref{twistedvariety} and~\eqref{onshellvariety} give
\begin{equation}
\begin{split}
    \Sigma &= D_0\cup D_1\cup D_2 \cup D_7\cup D_8 \cup D_9\,, \\
    D_- &= D_3\cup D_4\cup D_5 \cup D_6\,,
    \end{split}
\end{equation}
where $D_i$ in a union denotes the set $D_i=0$.

In Eqs.~\eqref{eq:family} and~\eqref{eq:generic_twist}, total
derivatives integrate to zero over $\Gamma$ when the boundary term
vanishes. Under the integral sign we write
\begin{equation}
    \rd(\Phi\,\zeta)=0\,,
    \label{eq:ibp_twist}
\end{equation}
where $\zeta$ is an $(n-1)$-form and $\rd$ acts on the integration
variables. With the covariant derivative
\begin{equation}
\nabla_\varpi=\rd+\varpi\,\wedge\,,\quad \varpi=\rd\!\log \Phi\,,
\end{equation}
Eq.~\eqref{eq:ibp_twist} becomes
\begin{equation}
\Phi\, \nabla_\varpi\zeta=0\,\Rightarrow\nabla_\varpi\zeta=0,
\label{eq:IBP_twisted}
\end{equation}
where the last equality holds under integration with weight $\Phi$.
Forms that differ by a twisted exact term are equivalent,
\begin{equation}
    \varphi \sim \varphi +\nabla_\varpi\zeta\,,
\end{equation}
so the integral depends only on the class of $\varphi$.
On $\mathcal X=\mathbb C^n\setminus(\Sigma\cup D_-)$, the space of
$\nabla_\varpi$-closed $n$-forms modulo $\nabla_\varpi$-exact forms
is the twisted cohomology group $H^n_{\mathrm{dR}}(\mathcal X,\nabla_\varpi)$.

Choose forms $\varphi_i$ and cycles $\Gamma_j$ representing bases of
twisted cohomology and homology. They define the \emph{period matrix}
\begin{equation}
    \bs{P}_{ij}=\int_{\Gamma_j}\Phi\,\varphi_i\,.
\end{equation}
For the cycle $\Gamma_j$, column $j$ gives the master integrals
for the unrestricted family in Eq.~\eqref{eq:generic_twist}.
Their number equals the dimension
of the twisted cohomology group.\footnote{Symmetries can affect this
count~\cite{Duhr:2026elp}. They do not affect it here.}
Under the assumptions of
Refs.~\cite{Lee:2013hzt,Bitoun:2017nre,Bitoun:2018afx,Duhr:2026elp},
this dimension follows from the Euler characteristic of $\mathcal X$,
\begin{equation}
   \dim H^n_{\mathrm{dR}}(\mathcal X,\nabla_\varpi)=|\chi_{\rm E}(\mathcal X)|\,.
\end{equation}
For the waveform, we restrict to the subspace in which the residue
along each component of $D_-$ vanishes after integration over $\sigma$.

Differentiation with respect to the kinematic variables $\bs{\xi}$
acts on both the form and the twist,
\begin{equation}
 \rd_{\bs{\xi}}\bs{P}_{ij}
 =\int_{\Gamma_j}\Phi\big(\rd_{\bs{\xi}}\varphi_i
     +(\rd_{\bs{\xi}}\log \Phi)\,\varphi_i\big).
\end{equation}
These integrals belong to the same family. Their reduction gives
\begin{equation}
\label{eq:DEQ_period}
\rd_{\bs{\xi}} \bs P_{ij}=\bs\Omega_{ik} \bs P_{kj}\,.
\end{equation}

\subsection{The master integrals}
\label{app:masters}
We reduce the waveform integrals one variable at a
time~\cite{Mizera:2017rqa,Mastrolia:2018uzb,Frellesvig:2019uqt, Frellesvig:2020qot},
first in $\sigma$ at fixed $y$ (the \emph{fiber}) and then in $y$
(the \emph{base}). The only denominator coupling the variables,
$D_9=\sigma_*(y)-\sigma$, is linear in $\sigma$. Its numerator is
quadratic in $y$ after clearing the denominator $1+y^2$.

For generic $\sigma_*$, the fiber is the complex projective line
punctured at $0,1,\sigma_*,\infty$. We use
\begin{equation}
   \chi_{\rm E}(A\setminus B)=\chi_{\rm E}(A)-\chi_{\rm E}(B)\,,
   \label{eq:generic_euler_diff}
\end{equation}
to obtain
\begin{equation}
   |\chi_{\rm E}(\mathbb{CP}^1\setminus\{0,1,\sigma_*,\infty\})|
   =|\chi_{\rm E}(\mathbb{CP}^1)-4\chi_{\rm E}(\textrm{pt})|=2\,,
   \label{eq:euler_fiber}
\end{equation}
since $\chi_{\rm E}(\mathbb{CP}^1)=2$ and a point has Euler characteristic
one. The twisted cohomology of the fiber has dimension two.

Logarithmic forms with simple poles at the punctures often yield
canonical differential equations~\cite{Henn:2013pwa,Chen:2020uyk}.
They supply the initial values for the recurrences, and their
residues determine which masters enter the waveform. We choose
the normalized forms
\begin{equation}
   e_1^{(\sigma)}= \eta_0\,\frac{\dd\sigma}{\sigma}\quad \textrm{and}\quad
e_2^{(\sigma)}= \eta_1\,\frac{\dd\sigma}{(1-\sigma)}\,.
\label{eq:fiber_basis}
\end{equation}
The column $\bs{e}^{(\sigma)}=(e_1^{(\sigma)},e_2^{(\sigma)})^T$
is independent of $\sigma_*$. To reduce $\rd\sigma/(\sigma_*-\sigma)$, we use
the weight at fixed $y$ and its logarithmic derivative in $\sigma$,
\begin{equation}
 \Phi_\sigma=\sigma^{\eta_0}(1-\sigma)^{\eta_1}(\sigma_*-\sigma)^\varepsilon,\qquad
 \varpi_\sigma=\partial_\sigma\log \Phi_\sigma
 =\frac{\eta_0}{\sigma}-\frac{\eta_1}{1-\sigma}-\frac{\eps}{\sigma_*-\sigma}.
\end{equation}
Setting $\zeta=1$ in Eq.~\eqref{eq:IBP_twisted} relates the three
simple poles,
\begin{equation}
    0\simeq\varpi_\sigma\,\dd\sigma
    =e_1^{(\sigma)}-e_2^{(\sigma)}-\eps\frac{\rd\sigma}{\sigma_*-\sigma}\,.
\end{equation}
Solving for the form with a pole at $\sigma=\sigma_*$ gives
\begin{equation}
    \frac{\rd\sigma}{\sigma_*-\sigma}\simeq
    \frac{e_1^{(\sigma)}-e_2^{(\sigma)}}{\eps}\,.
    \label{eq:red_sigma}
\end{equation}

The source denominators in $y$ are $y$ and $1+y^2$. Factoring $\sigma_*$ and $\sigma_*-1$ in the reduction over $\sigma$ introduces the lines $y=p_i$ for $i=3,\ldots,6$, whose positions depend on $x$ and $t$. Since the original source integrand has zero residue on each of these lines, we choose a basis adapted to this property. In particular, we require the residue of each master integrand at a moving pole to be exact under the twisted differential in $\sigma$, so that it integrates to zero over the fiber.

At $y=p_3,p_4$ we have $\sigma_*=0$, and at $y=p_5,p_6$ we have $\sigma_*=1$.
The logarithmic derivatives of $\Phi_\sigma$ at these points are
\begin{align}
 \left.\dd_\sigma\log \Phi_\sigma\right|_{\sigma_*=0}
 &= (\eta_0+\varepsilon)\frac{\dd\sigma}{\sigma}
    -\eta_1\frac{\dd\sigma}{1-\sigma},\\
 \left.\dd_\sigma\log \Phi_\sigma\right|_{\sigma_*=1}
 &= \eta_0\frac{\dd\sigma}{\sigma}
    -(\eta_1+\varepsilon)\frac{\dd\sigma}{1-\sigma}.
\end{align}
Multiplication by $\Phi_\sigma$ gives a total derivative in $\sigma$.
For generic exponents, only one independent combination of basis
forms at each moving pole has this property. In $I_{i+2}$ of
Eq.~\eqref{eq:masters8}, the factor multiplying $\dd y/D_i$ is
$\eta_0$ times the first expression for $i=3,4$ and $-\eta_1$
times the second for $i=5,6$.

The pole $p_5=xt$ lies within the range of $y$. Contours passing
above and below it differ by a small tube around $D_5=0$ whose
contribution vanishes upon integration over $\sigma$. Both give
the same $I_7$. In principle, one could omit the overall factors $\eta_0$ and $-\eta_1$ in the definition of the masters associated with the moving poles, obtaining a differential system directly linear in $\lambda$ without the additional rescaling in Eq.~\eqref{eq:canonical8}. We have verified, however, that this choice introduces spurious poles in $\eta_0$ and $\eta_1$ in both the residue matrices and the boundary conditions. We therefore retain the normalization of Eq.~\eqref{eq:masters8}, which simplifies the expansion in the auxiliary exponents.

Integration by parts in $y$ eliminates the pole at $p_0=0$.
At each of the fixed poles $p_1=i$ and $p_2=-i$, both basis forms
in $\sigma$ contribute, giving $I_1,\ldots,I_4$. The single allowed
combination at each of the four moving poles gives $I_5,\ldots,I_8$.

\subsection{Differential equations}
\label{app:DEQ}

At fixed $y$, the two integrals over $\sigma$ depend on $x$ and $t$
only through $\sigma_*(y)$. Denoting the twisted cycle on
$0<\sigma<\min(1,\sigma_*(y))$ by $\Gamma_\sigma$, we write
\begin{equation}
    \bs{J}(\sigma_*)=\int_{\Gamma_\sigma} \Phi_\sigma\,\bs{e}^{(\sigma)}\,.
\end{equation}
These integrals satisfy
\begin{equation}\label{eq:fiber}
\begin{gathered}
  \partial_{\sigma_*}\bs{J}=\Big(\frac{\mathsf A_0}{\sigma_*}+\frac{\mathsf A_1}{\sigma_*-1}\Big)\bs{J},\\
  \mathsf A_0=\begin{pmatrix}\eta_0+\varepsilon&-\eta_0\\0&0\end{pmatrix},\quad
  \mathsf A_1=\begin{pmatrix}0&0\\-\eta_1&\eta_1+\varepsilon\end{pmatrix},
\end{gathered}
\end{equation}
a logarithmic system with residue matrices linear in the exponents.
In $\bs{J}(\sigma_*)$ the only factor depending on $\sigma_*$ is $(\sigma_*-\sigma)^\eps$,
so differentiation in $\sigma_*$ multiplies the integrand by
$\varepsilon/(\sigma_*-\sigma)$. Partial fractions and Eq.~\eqref{eq:red_sigma}
reduce the result to the two basis forms.

The Fourier transform replaces the exponential in
Eq.~\eqref{eq:euler-kummer} with a power of the delay. The factor
$(\sigma_*-\sigma)^\varepsilon$ has a branch point at $\sigma=\sigma_*$ for
generic $\varepsilon$. The logarithmic form of Eq.~\eqref{eq:fiber}
explains why polylogarithms appear in the time-domain waveform.

We can also use Eq.~\eqref{eq:fiber} to evaluate the boundary
values of the master integrals at early times. Setting $\xi=xy/t$,
we find that $\dd y/D_i$ becomes $\dd\xi/(\xi-1)$ for $i=3$
and $\dd\xi/(\xi-x^2)$ for $i=5$.
For the other four poles it vanishes as $t\to0^+$. At leading
order $\sigma_*=(1-\xi)/k$, so these two measures become $\dd\sigma_*/\sigma_*$ and
$\dd\sigma_*/(\sigma_*-1)$, respectively. Their numerators in
Eq.~\eqref{eq:masters8} are precisely the two rows of
Eq.~\eqref{eq:fiber} acting on $\bs J$. Hence
\begin{equation}\label{eq:boundary-periods}
 \lim_{t\to0^+}(t/x)^{\varepsilon-c_0}
 \begin{pmatrix}I_5\\I_7\end{pmatrix}
 =-e^{i\pi(\eta_+-\eta_-)/2}
 \int_0^{1/k}\!\dd\sigma_*\,(1-k\sigma_*)^{c_0-\varepsilon}\partial_{\sigma_*}\bs J(\sigma_*).
\end{equation}
The phase comes from $y\pm i\to\pm i$ and the minus sign from
the reversed limits in $\sigma_*$. For $\Re\varepsilon,\Re\eta_0,\Re\eta_1>0$
and $\Re(c_0-\varepsilon)>-1$, we differentiate under the integral
and exchange the order of the $\sigma_*$ and $\sigma$ integrations.
At fixed $0<\sigma<1$ the $\sigma_*$ integral is
\begin{equation}\label{eq:boundary-s-integral}
 \varepsilon\!\int_\sigma^{1/k}\!\dd\sigma_*\,
 (1-k\sigma_*)^{c_0-\varepsilon}(\sigma_*-\sigma)^{\varepsilon-1}
 =k^{-\varepsilon}(1-k\sigma)^{c_0}
 \frac{\Gamma(1+\varepsilon)\Gamma(1+c_0-\varepsilon)}
      {\Gamma(1+c_0)}.
\end{equation}
After removing the factor $k^{-\varepsilon}$, the remaining
$\sigma$ integral at $k=0$ is
\begin{equation}
 \int_0^1\!\dd\sigma\,\sigma^{\eta_0}(1-\sigma)^{\eta_1}
 \begin{pmatrix}\eta_0/\sigma\\ \eta_1/(1-\sigma)\end{pmatrix}
 =\frac{\Gamma(1+\eta_0)\Gamma(1+\eta_1)}
        {\Gamma(1+\eta_0+\eta_1)}
 \begin{pmatrix}1\\1\end{pmatrix}.
\end{equation}
Analytic continuation in the exponents gives
Eq.~\eqref{eq:retarded-boundary}.

Away from the early-time limit we keep the full dependence of
$\sigma_*$ on $y$, $x$ and $t$. We include the remaining factors
of the weight in the vector
\begin{equation}
\bm F(y)=D_0^{c_0-\varepsilon}D_1^{\varepsilon+\eta_-}
 D_2^{\varepsilon+\eta_+}\bs{J}(\sigma_*(y))\,.
\label{eq:2masters+twist}
\end{equation}
Applying the chain rule to $\bs J(\sigma_*(y))$ and using
Eq.~\eqref{eq:fiber}, we obtain
\begin{equation}
    \bm F'=\mathsf B_y\bm F,\qquad
    \mathsf B_y=\sum_{i=0}^{6}\frac{\mathsf R_i}{D_i}\,,
    \label{eq:DEQ_base}
\end{equation}
with simple poles at
\begin{equation}
  (p_0,\dots,p_6)=\big(0,\  i,\ - i,\ t/x,\ -1/(xt),\ xt,\ -x/t\big),
\end{equation}
and residue matrices
\begin{equation}\label{eq:residues}
\begin{gathered}
  \mathsf R_0=(c_0-\varepsilon)\Id,\quad
  \mathsf R_{1}=(\varepsilon+\eta_-)\Id-\mathsf A_0-\mathsf A_1,\\
  \mathsf R_{2}=(\varepsilon+\eta_+)\Id-\mathsf A_0-\mathsf A_1,
  \mathsf R_{3}=\mathsf R_4=\mathsf A_0, \mathsf R_{5}=\mathsf R_6=\mathsf A_1 .
\end{gathered}
\end{equation}

We obtain $\mathsf M_a$ in Eq.~\eqref{eq:DE8letters} by differentiating
$(I_1,\ldots,I_8)$ with respect to $x$ and $t$ and applying the
reduction of Sec.~\ref{sec:recurrences}. The pairs $(I_1,I_2)$
and $(I_3,I_4)$ do not couple directly because $p_1-p_2=2i$ is constant.

\begin{subequations}\label{eq:Ma}
\begingroup
\scriptsize
\setlength{\abovedisplayskip}{5pt}
\setlength{\belowdisplayskip}{5pt}
\setlength{\arraycolsep}{2.3pt}
\begin{equation}\label{eq:Ma-t}
 \mathsf M_{t}=\begin{pmatrix}
  -\eta_0{-}\varepsilon & \eta_0 & 0 & 0 & 0 & 1 & 0 & 0\\
  \eta_1 & -\eta_1{-}\varepsilon & 0 & 0 & 0 & 0 & 0 & 1\\
  0 & 0 & -\eta_0{-}\varepsilon & \eta_0 & 0 & 1 & 0 & 0\\
  0 & 0 & \eta_1 & -\eta_1{-}\varepsilon & 0 & 0 & 0 & 1\\[2pt]
  \begin{gathered}(\eta_-{-}\eta_0)(\eta_0{+}\varepsilon)\\[-4pt]-\eta_0\eta_1\end{gathered} & \eta_0(\eta_0{+}\eta_1{+}\varepsilon{-}\eta_-) & \begin{gathered}(\eta_+{-}\eta_0)(\eta_0{+}\varepsilon)\\[-4pt]-\eta_0\eta_1\end{gathered} & \eta_0(\eta_0{+}\eta_1{+}\varepsilon{-}\eta_+) & c_0{-}\varepsilon & 2(\eta_0{+}\varepsilon) & 0 & -2\eta_0\\[2pt]
  0 & 0 & 0 & 0 & 0 & \begin{gathered}-c_0{-}\varepsilon\\[-4pt]-\eta_-{-}\eta_+\end{gathered} & 0 & 0\\[2pt]
  \eta_1(\eta_0{+}\eta_1{+}\varepsilon{-}\eta_-) & \begin{gathered}(\eta_-{-}\eta_1)(\eta_1{+}\varepsilon)\\[-4pt]-\eta_0\eta_1\end{gathered} & \eta_1(\eta_0{+}\eta_1{+}\varepsilon{-}\eta_+) & \begin{gathered}(\eta_+{-}\eta_1)(\eta_1{+}\varepsilon)\\[-4pt]-\eta_0\eta_1\end{gathered} & 0 & -2\eta_1 & c_0{-}\varepsilon & 2(\eta_1{+}\varepsilon)\\[2pt]
  0 & 0 & 0 & 0 & 0 & 0 & 0 & \begin{gathered}-c_0{-}\varepsilon\\[-4pt]-\eta_-{-}\eta_+\end{gathered}
 \end{pmatrix},
\end{equation}
\begin{equation}\label{eq:Ma-x}
 \mathsf M_{x}=\begin{pmatrix}
  0 & 0 & 0 & 0 & 1 & 1 & 0 & 0\\
  0 & 0 & 0 & 0 & 0 & 0 & 0 & 0\\
  0 & 0 & 0 & 0 & 1 & 1 & 0 & 0\\
  0 & 0 & 0 & 0 & 0 & 0 & 0 & 0\\[2pt]
  0 & 0 & 0 & 0 & \begin{gathered}2\eta_0{+}\varepsilon{-}c_0\\[-4pt]-\eta_-{-}\eta_+\end{gathered} & 0 & 0 & 0\\[2pt]
  0 & 0 & 0 & 0 & 0 & \begin{gathered}2\eta_0{+}\varepsilon{-}c_0\\[-4pt]-\eta_-{-}\eta_+\end{gathered} & 0 & 0\\[2pt]
  \eta_1(\eta_0{+}\eta_1{+}\varepsilon{-}\eta_-) & \begin{gathered}(\eta_-{-}\eta_1)(\eta_1{+}\varepsilon)\\[-4pt]-\eta_0\eta_1\end{gathered} & \eta_1(\eta_0{+}\eta_1{+}\varepsilon{-}\eta_+) & \begin{gathered}(\eta_+{-}\eta_1)(\eta_1{+}\varepsilon)\\[-4pt]-\eta_0\eta_1\end{gathered} & -2\eta_1 & -2\eta_1 & c_0{+}\varepsilon{+}2\eta_1 & 0\\[2pt]
  \eta_1(\eta_0{+}\eta_1{+}\varepsilon{-}\eta_-) & \begin{gathered}(\eta_-{-}\eta_1)(\eta_1{+}\varepsilon)\\[-4pt]-\eta_0\eta_1\end{gathered} & \eta_1(\eta_0{+}\eta_1{+}\varepsilon{-}\eta_+) & \begin{gathered}(\eta_+{-}\eta_1)(\eta_1{+}\varepsilon)\\[-4pt]-\eta_0\eta_1\end{gathered} & -2\eta_1 & -2\eta_1 & 0 & c_0{+}\varepsilon{+}2\eta_1
 \end{pmatrix},
\end{equation}
\endgroup
\begingroup
\footnotesize
\setlength{\abovedisplayskip}{5pt}
\setlength{\belowdisplayskip}{5pt}
\setlength{\arraycolsep}{4.2pt}
\begin{equation}\label{eq:Ma-1mx2}
 \mathsf M_{1-x^2}=\begin{pmatrix}
  -\eta_0{-}\varepsilon & \eta_0 & 0 & 0 & 0 & 0 & 0 & 0\\
  \eta_1 & -\eta_1{-}\varepsilon & 0 & 0 & 0 & 0 & 0 & 0\\
  0 & 0 & -\eta_0{-}\varepsilon & \eta_0 & 0 & 0 & 0 & 0\\
  0 & 0 & \eta_1 & -\eta_1{-}\varepsilon & 0 & 0 & 0 & 0\\
  0 & 0 & 0 & 0 & -\eta_0{-}\varepsilon & 0 & \eta_0 & 0\\
  0 & 0 & 0 & 0 & 0 & -\eta_0{-}\varepsilon & 0 & \eta_0\\
  0 & 0 & 0 & 0 & \eta_1 & 0 & -\eta_1{-}\varepsilon & 0\\
  0 & 0 & 0 & 0 & 0 & \eta_1 & 0 & -\eta_1{-}\varepsilon
 \end{pmatrix},
\end{equation}
\begin{equation}\label{eq:Ma-1pt2}
 \mathsf M_{1+t^2}=\begin{pmatrix}
  0 & 0 & 0 & 0 & 0 & 0 & 0 & 0\\
  0 & 0 & 0 & 0 & 0 & 0 & 0 & 0\\
  0 & 0 & 0 & 0 & 0 & 0 & 0 & 0\\
  0 & 0 & 0 & 0 & 0 & 0 & 0 & 0\\
  0 & 0 & 0 & 0 & \eta_0{+}\varepsilon & -\eta_0{-}\varepsilon & 0 & 0\\
  0 & 0 & 0 & 0 & -\eta_0{-}\varepsilon & \eta_0{+}\varepsilon & 0 & 0\\
  0 & 0 & 0 & 0 & 0 & 0 & \eta_1{+}\varepsilon & -\eta_1{-}\varepsilon\\
  0 & 0 & 0 & 0 & 0 & 0 & -\eta_1{-}\varepsilon & \eta_1{+}\varepsilon
 \end{pmatrix},
\end{equation}
\begin{equation}\label{eq:Ma-tmix}
 \mathsf M_{t-ix}=\begin{pmatrix}
  \eta_0{+}\varepsilon & -\eta_0 & 0 & 0 & -1 & 0 & 0 & 0\\
  -\eta_1 & \eta_1{+}\varepsilon & 0 & 0 & 0 & 0 & 0 & -1\\
  0 & 0 & 0 & 0 & 0 & 0 & 0 & 0\\
  0 & 0 & 0 & 0 & 0 & 0 & 0 & 0\\
  (\eta_0{-}\eta_-)(\eta_0{+}\varepsilon){+}\eta_0\eta_1 & \eta_0(\eta_-{-}\eta_0{-}\eta_1{-}\varepsilon) & 0 & 0 & \eta_-{-}\eta_0 & 0 & 0 & \eta_0\\
  0 & 0 & 0 & 0 & 0 & 0 & 0 & 0\\
  0 & 0 & 0 & 0 & 0 & 0 & 0 & 0\\
  \eta_1(\eta_-{-}\eta_0{-}\eta_1{-}\varepsilon) & (\eta_1{-}\eta_-)(\eta_1{+}\varepsilon){+}\eta_0\eta_1 & 0 & 0 & \eta_1 & 0 & 0 & \eta_-{-}\eta_1
 \end{pmatrix},
\end{equation}
\begin{equation}\label{eq:Ma-tpix}
 \mathsf M_{t+ix}=\begin{pmatrix}
  0 & 0 & 0 & 0 & 0 & 0 & 0 & 0\\
  0 & 0 & 0 & 0 & 0 & 0 & 0 & 0\\
  0 & 0 & \eta_0{+}\varepsilon & -\eta_0 & -1 & 0 & 0 & 0\\
  0 & 0 & -\eta_1 & \eta_1{+}\varepsilon & 0 & 0 & 0 & -1\\
  0 & 0 & (\eta_0{-}\eta_+)(\eta_0{+}\varepsilon){+}\eta_0\eta_1 & \eta_0(\eta_+{-}\eta_0{-}\eta_1{-}\varepsilon) & \eta_+{-}\eta_0 & 0 & 0 & \eta_0\\
  0 & 0 & 0 & 0 & 0 & 0 & 0 & 0\\
  0 & 0 & 0 & 0 & 0 & 0 & 0 & 0\\
  0 & 0 & \eta_1(\eta_+{-}\eta_0{-}\eta_1{-}\varepsilon) & (\eta_1{-}\eta_+)(\eta_1{+}\varepsilon){+}\eta_0\eta_1 & \eta_1 & 0 & 0 & \eta_+{-}\eta_1
 \end{pmatrix},
\end{equation}
\begin{equation}\label{eq:Ma-1pixt}
 \mathsf M_{1+ixt}=\begin{pmatrix}
  \eta_0{+}\varepsilon & -\eta_0 & 0 & 0 & 0 & -1 & 0 & 0\\
  -\eta_1 & \eta_1{+}\varepsilon & 0 & 0 & 0 & 0 & -1 & 0\\
  0 & 0 & 0 & 0 & 0 & 0 & 0 & 0\\
  0 & 0 & 0 & 0 & 0 & 0 & 0 & 0\\
  0 & 0 & 0 & 0 & 0 & 0 & 0 & 0\\
  (\eta_0{-}\eta_-)(\eta_0{+}\varepsilon){+}\eta_0\eta_1 & \eta_0(\eta_-{-}\eta_0{-}\eta_1{-}\varepsilon) & 0 & 0 & 0 & \eta_-{-}\eta_0 & \eta_0 & 0\\
  \eta_1(\eta_-{-}\eta_0{-}\eta_1{-}\varepsilon) & (\eta_1{-}\eta_-)(\eta_1{+}\varepsilon){+}\eta_0\eta_1 & 0 & 0 & 0 & \eta_1 & \eta_-{-}\eta_1 & 0\\
  0 & 0 & 0 & 0 & 0 & 0 & 0 & 0
 \end{pmatrix},
\end{equation}
\begin{equation}\label{eq:Ma-1mixt}
 \mathsf M_{1-ixt}=\begin{pmatrix}
  0 & 0 & 0 & 0 & 0 & 0 & 0 & 0\\
  0 & 0 & 0 & 0 & 0 & 0 & 0 & 0\\
  0 & 0 & \eta_0{+}\varepsilon & -\eta_0 & 0 & -1 & 0 & 0\\
  0 & 0 & -\eta_1 & \eta_1{+}\varepsilon & 0 & 0 & -1 & 0\\
  0 & 0 & 0 & 0 & 0 & 0 & 0 & 0\\
  0 & 0 & (\eta_0{-}\eta_+)(\eta_0{+}\varepsilon){+}\eta_0\eta_1 & \eta_0(\eta_+{-}\eta_0{-}\eta_1{-}\varepsilon) & 0 & \eta_+{-}\eta_0 & \eta_0 & 0\\
  0 & 0 & \eta_1(\eta_+{-}\eta_0{-}\eta_1{-}\varepsilon) & (\eta_1{-}\eta_+)(\eta_1{+}\varepsilon){+}\eta_0\eta_1 & 0 & \eta_1 & \eta_+{-}\eta_1 & 0\\
  0 & 0 & 0 & 0 & 0 & 0 & 0 & 0
 \end{pmatrix}.
\end{equation}
\endgroup
\end{subequations}

\subsection{Recurrence relations}
\label{app:close_recurrences}

\subsubsection{Recurrences for the integrals over \texorpdfstring{$\sigma$}{sigma}}
\label{app:close_recurrences_sigma}

To compute $c_A(\sigma_*)$ in Eq.~\eqref{eq:fibrerow}, we reduce powers of
$\sigma$, $1-\sigma$ and $\sigma_*-\sigma$ to simple poles. For a rational
function $\zeta(\sigma)$, integration by parts with weight $\Phi_\sigma$
and $\varpi_\sigma=\partial_\sigma\log \Phi_\sigma$ gives
\begin{equation}\label{eq:fibreIBP}
 \big(\partial_\sigma\zeta+\varpi_\sigma\,\zeta\big)\dd\sigma\simeq0 .
\end{equation}
We use the partial-fraction identities
\begin{equation}\label{eq:pfsigma}
\begin{aligned}
\frac{1}{\sigma(1-\sigma)}&=\frac1\sigma+\frac1{1-\sigma},\\
\frac{1}{\sigma(\sigma_*-\sigma)}&=\frac1{\sigma_*}\Big(\frac1\sigma+\frac1{\sigma_*-\sigma}\Big),\\
\frac{1}{(1-\sigma)(\sigma_*-\sigma)}&=\frac1{\sigma_*-1}\Big(\frac1{1-\sigma}-\frac1{\sigma_*-\sigma}\Big),
\end{aligned}
\end{equation}
and the binomial expansion of numerators to write the integrand in
Eq.~\eqref{eq:fibrerow} as a linear combination of $\sigma^n$
for $n\geq0$ and $\sigma^{-j}$, $(1-\sigma)^{-j}$ and
$(\sigma_*-\sigma)^{-j}$ for $j\geq1$. Each coefficient is a sum of
products of integer powers of $\sigma_*$ and $\sigma_*-1$.

Equation~\eqref{eq:fibreIBP} reduces polynomials and higher-order
poles to the basis in $\sigma$. For example, $\zeta=\sigma^{1-j}$ gives
\begin{equation}
(\eta_0+1-j)\frac{\dd\sigma}{\sigma^{j}}\simeq
\frac{\eta_1\,\dd\sigma}{\sigma^{j-1}(1-\sigma)}+\frac{\varepsilon\,\dd\sigma}{\sigma^{j-1}(\sigma_*-\sigma)},
\end{equation}
where the pole at $\sigma=0$ on the right has order at most $j-1$.

We write
$\sigma^n\dd\sigma\simeq f_n\cdot\bs{e}^{(\sigma)}$,
$\sigma^{-j}\dd\sigma\simeq g_j\cdot\bs{e}^{(\sigma)}$,
$(1-\sigma)^{-j}\dd\sigma\simeq k_j\cdot\bs{e}^{(\sigma)}$ and
$(\sigma_*-\sigma)^{-j}\dd\sigma\simeq h_j\cdot\bs{e}^{(\sigma)}$.
Substituting $\zeta=\sigma^{n+1}$, $\sigma^{1-j}$,
$(1-\sigma)^{1-j}$ and $(\sigma_*-\sigma)^{1-j}$, respectively, into
Eq.~\eqref{eq:fibreIBP} and using Eq.~\eqref{eq:pfsigma} gives
\begin{subequations}\label{eq:families}
\begin{align}
&(n+1+\eta_0+\eta_1+\varepsilon)\,f_n=\big(\sigma_*^{n+1},1-\sigma_*^{n+1}\big)-\textstyle\sum_{m=0}^{n-1}\big(\eta_1+\varepsilon \sigma_*^{n-m}\big)f_m,\\[3pt]
&(\eta_0+1-j)\,g_j=\big(\sigma_*^{1-j},1-\sigma_*^{1-j}\big)+\textstyle\sum_{m=1}^{j-1}\big(\eta_1+\varepsilon \sigma_*^{m-j}\big)g_m,\\[3pt]
&(\eta_1+1-j)\,k_j=\big(1-(1-\sigma_*)^{1-j},(1-\sigma_*)^{1-j}\big)+\textstyle\sum_{m=1}^{j-1}\big(\eta_0+\varepsilon(1-\sigma_*)^{m-j}\big)k_m,\\[3pt]
&(\varepsilon+1-j)\,h_j=\big(\sigma_*^{1-j},-(\sigma_*-1)^{1-j}\big)+\textstyle\sum_{m=1}^{j-1}\big(\eta_0\sigma_*^{m-j}+\eta_1(\sigma_*-1)^{m-j}\big)h_m.
\end{align}
\end{subequations}
The substitution $\sigma\to1-\sigma$ maps the recurrence for $g_j$
to that for $k_j$ by exchanging $\eta_0$ with $\eta_1$, $\sigma_*$ with
$1-\sigma_*$ and the two components of each row. At $j=1$,
Eqs.~\eqref{eq:families} give
\begin{equation}\label{eq:fibreseeds}
g_1=\frac{(1,0)}{\eta_0},\qquad k_1=\frac{(0,1)}{\eta_1},\qquad h_1=\frac{(1,-1)}{\varepsilon}.
\end{equation}
The normalization in Eq.~\eqref{eq:fiber_basis} fixes the first
two values. Integration by parts with $\zeta=1$ gives the third
via Eq.~\eqref{eq:red_sigma}.

For $j\geq2$, the recurrence for $h_j$ also follows from the equation for
$\bs{J}(\sigma_*)$ in Eq.~\eqref{eq:fiber}. Since $\partial_{\sigma_*}$ acts on
both the weight and the form,
$\partial_{\sigma_*}\!\int \Phi_\sigma(\sigma_*-\sigma)^{1-j}\dd\sigma=(\varepsilon-j+1)\int \Phi_\sigma(\sigma_*-\sigma)^{-j}\dd\sigma$,
which gives
\begin{equation}\label{eq:hjGM}
h_j=\frac{\partial_{\sigma_*}h_{j-1}+h_{j-1}\Big(\dfrac{\mathsf A_0}{\sigma_*}+\dfrac{\mathsf A_1}{\sigma_*-1}\Big)}{\varepsilon-j+1}.
\end{equation}

\subsubsection{Recurrences for the integrals over \texorpdfstring{$y$}{y}}

Write $\bm n_b=(n_0,\ldots,n_6)$ and let $\bm e_i$ be the unit
vector in the $n_i$ direction. The two rows of $\mathsf T(\bm n_b)$
in Eq.~\eqref{eq:Tdef} give the projections onto the eight masters
of the two components of the integral
\begin{equation}
 \int_0^{t/x}\!\left(\prod_{j=0}^{6}D_j^{-n_j}\right)\bm F(y)\,\dd y .
\end{equation}
For any rational function $q(y)$, integrating $\dd(q\bm F)$
and using Eq.~\eqref{eq:DEQ_base} gives
\begin{equation}\label{eq:baseIBP}
 0=\int\big(q'\Id+q\,\mathsf B_y\big)\bm F(y)\,\dd y .
\end{equation}
For $0\leq i\leq6$ and $k\geq1$, let $S_{i,k}=\mathsf T(k\bm e_i)$
be the coefficient matrix for the projection of
$\int \bm F(y)\,\dd y/D_i^k$ onto the eight masters.

Setting $q=1$ in Eq.~\eqref{eq:baseIBP} gives
$\sum_{i=0}^6\mathsf R_i S_{i,1}=0$.
Let $\bm u_k$ be the $k$th standard basis row vector, so that
$\bm u_k\bm I=I_k$. At the fixed poles $p_i$ with $i=1,2$,
the two rows of $S_{i,1}$ select $I_{2i-1}$ and $I_{2i}$.

At each moving pole $p_i$, we divide the coefficient of $e_2^{(\sigma)}$
by its factor in $I_{i+2}$. With the normalization in
Eq.~\eqref{eq:fiber_basis}, this factor for $e_2^{(\sigma)}$ is
$-\eta_0$ for $i=3,4$ and $\eta_1+\varepsilon$ for $i=5,6$.
The projection in Eq.~\eqref{eq:Tdef} is exact for the sum of source
terms because their residues cancel at each moving pole. The initial
values are
\begin{equation}\label{eq:seeds8}
 S_{i,1}=
 \begin{cases}
  \begin{pmatrix}\bm u_{2i-1}\\ \bm u_{2i}\end{pmatrix},
      & i=1,2,\\[6pt]
  -\dfrac{1}{\eta_0}\cv01\bm u_{i+2}, & i=3,4,\\[6pt]
  \dfrac{1}{\eta_1+\varepsilon}\cv01\bm u_{i+2}, & i=5,6 .
 \end{cases}
\end{equation}
Using $\mathsf R_0=(c_0-\varepsilon)\Id$,
$\mathsf A_0\cv01=-\eta_0\cv10$ and
$\mathsf A_1\cv01=(\eta_1+\varepsilon)\cv01$, we eliminate the pole at $y=0$,
\begin{equation}\label{eq:baseseed}
 S_{0,1}=-\frac{1}{c_0-\varepsilon}\Big[
 \mathsf R_1 S_{1,1}+\mathsf R_2 S_{2,1}
 +\cv10(\bm u_5+\bm u_6)+\cv01(\bm u_7+\bm u_8)\Big].
\end{equation}

For a pole of order $k\geq2$, choosing $q=D_i^{1-k}$ gives
\begin{equation}\label{eq:Sik}
 S_{i,k}=-\big[\mathsf R_i-(k-1)\Id\big]^{-1}
 \sum_{\substack{0\leq j\leq6\\j\neq i}}\mathsf R_j\,\mathsf T\big((k-1)\bm e_i+\bm e_j\big).
\end{equation}
To reduce $\int y^d\bm F(y)\,\dd y$ for $d\geq0$, we take
$q=y^{d+1}$ and use
$\sum_{i=0}^6\mathsf R_i=(c_0+\varepsilon+\eta_-+\eta_+)\Id$
from Eq.~\eqref{eq:residues}. This gives
\begin{equation}\label{eq:Pd}
 \mathsf T(-d\bm e_0)=-\frac{\displaystyle\sum_{i=0}^6\mathsf R_i
 \left(p_i^{d+1}S_{i,1}+\sum_{h=1}^{d}p_i^h\mathsf T\big(-(d-h)\bm e_0\big)\right)}
 {d+1+c_0+\varepsilon+\eta_-+\eta_+}.
\end{equation}
The identities $D_i-D_j=p_j-p_i$ and $D_j=D_0-p_j$ reduce the
rational factors in the $y$ integrals to monomials in $y$ and terms
with a single pole of any order. For $\mathsf T$ this gives
\begin{equation}\label{eq:pfy}
\begin{aligned}
 \mathsf T(\bm n_b)&=\frac{\mathsf T(\bm n_b-\bm e_i)-\mathsf T(\bm n_b-\bm e_j)}{p_j-p_i},
 && n_i,n_j>0,\ i\neq j,\\
 \mathsf T(\bm n_b)&=\mathsf T(\bm n_b+\bm e_j-\bm e_i)+(p_i-p_j)\,\mathsf T(\bm n_b+\bm e_j),
 && n_i>0>n_j,\\
 \mathsf T(\bm n_b)&=\mathsf T(\bm n_b+\bm e_j-\bm e_0)-p_j\,\mathsf T(\bm n_b+\bm e_j),
 && \bm n_b\leq0,\ n_j<0,\ j\neq0 .
\end{aligned}
\end{equation}
Here $\bm n_b\leq0$ means that all seven entries are nonpositive.
Repeated use of the first identity separates distinct poles.
The second lowers the numerator degree and the third leaves
only powers of $y$.

\begin{samepage}
As an example, consider the simple pole $1/(\sigma_*-\sigma)$ in Eq.~\eqref{eq:sigma-expansion}.
Integrating $\partial_\sigma\Phi_\sigma$ over
$0<\sigma<\min(1,\sigma_*)$ replaces this pole by
$(\eta_0/D_7-\eta_1/D_8)/\varepsilon$ under the integral.
For a simple pole at $y=i$, we combine $h_1$ from
Eq.~\eqref{eq:fibreseeds} with $S_{1,1}$ from Eq.~\eqref{eq:seeds8}
to obtain
\begin{equation}\label{eq:reduction-example}
 \frac{1}{\Gamma(\varepsilon)}
 \left\langle\frac{1}{D_1D_9}\right\rangle
 =\frac{I_1-I_2}{\Gamma(1+\varepsilon)}
 \ \longrightarrow\ \int_{xt}^{t/x}\frac{\dd y}{y-i}
 =\log(1+it/x)-\log(1+ixt).
\end{equation}
Here the Fourier normalization cancels the $1/\varepsilon$ from the
reduction. As the exponents tend to zero from the convergence
region, $\eta_0\sigma^{\eta_0-1}$ in $I_1$ localizes at $\sigma=0$
for $0<y<t/x$. In $I_2$, $\eta_1(1-\sigma)^{\eta_1-1}$ localizes at
$\sigma=1$, which the contour reaches only for $0<y<xt$.
Subtracting the two leaves precisely the interval on which
$\sigma=\sigma_*(y)$ lies between zero and one.
\end{samepage}

\subsection{Intersection numbers}
\label{app:int_numb}
Twisted intersection numbers give the reduction coefficients
independently of integration by parts~\cite{Mastrolia:2018uzb,Frellesvig:2019uqt,Frellesvig:2020qot}.
Let $e_k$ be a basis of forms and $e_j^\vee$ a basis of dual forms with
connection $-\varpi$. Pairing $\varphi$ with each $e_j^\vee$ gives its
coefficients in the basis $e_k$ through
\begin{equation}\label{eq:proj}
C(\varphi)=\big(\langle\varphi|e_j^\vee\rangle\big)_j\,\mathbf C^{-1},\qquad
\mathbf C_{kj}=\langle e_k|e_j^\vee\rangle .
\end{equation}
As in Appendix~\ref{app:masters}, we compute the pairing first in
$\sigma$ at fixed $y$ and then in $y$~\cite{Frellesvig:2019uqt,Frellesvig:2020qot}.
The $\sigma$ integrals have scalar weight $\Phi_\sigma$. The components
of $\bm F(y)$ are coupled by
$\mathsf B_y=\sum_i\mathsf R_i/(y-p_i)$ in Eq.~\eqref{eq:DEQ_base}.

Ordinary intersection numbers follow from the residue
formula~\cite{Cho_Matsumoto_1995,Mizera:2019gea}
\begin{equation}\label{eq:pair}
\langle\varphi|e_j^\vee\rangle=\sum_{p}\Res_{y=p}\big(\psi_p\,e_j^\vee\big),\qquad
\dd\psi_p+\psi_p\,\mathsf B_y\,\dd y=\varphi ,
\end{equation}
where the sum runs over the finite poles of $\mathsf B_y$ and
infinity. The row $\psi_p$ is a local Laurent series solution
about $p$.

For the $\sigma$ integral we replace $y$ by $\sigma$ and
$\mathsf B_y\,\dd y$ by $\varpi_\sigma\,\dd\sigma$. For generic
exponents, the three finite poles in $\sigma$ are branch points of
$\Phi_\sigma$. Equation~\eqref{eq:pair} then reproduces the
coefficients of Eqs.~\eqref{eq:families}.

The four moving poles in $y$ correspond to the untwisted lines
$D_3=0,\ldots,D_6=0$ that form $D_-$ in Appendix~\ref{app:twisted_basics}.
The dual space is the first twisted cohomology group of the $y$ base
relative to these poles, with coefficients in the dual local
system~\cite{matsumoto_relative_2019-1,Caron-Huot:2021xqj,Brunello:2023rpq}.
We represent its classes by \emph{relative dual forms} consisting of
dual forms regular at these poles and one $\delta$-form $\delta_k$
per pole. Pairing $\delta_k$ with a
logarithmic form extracts its residue along $D_k=0$. For the
construction of these $\delta$-forms, see
Refs.~\cite{matsumoto_relative_2019-1,Caron-Huot:2021iev,Caron-Huot:2021xqj,Giroux:2022wav}.
For $I_5,\ldots,I_8$ the pairing with $\delta_k$ vanishes because
multiplying the residue by $\Phi_\sigma$ gives a total derivative in $\sigma$
(Appendix~\ref{app:masters}).

We compared the coefficients of the eight masters from
Eq.~\eqref{eq:proj} and the recurrences for every distinct integral
in the
$R_-/\mathcal W_-$ term of Eq.~\eqref{eq:normalized-branch-kernel}
through 6PM for all three quadrupolar modes. The coefficients agreed
exactly at all nonsingular values of $x$, $t$ and the exponents
tested in three prime fields, using both embeddings of $i$ in
each field. The residue pairings vanished for every combination
of source terms tested.

\section{Explicit expressions for the waveform and its remainder}
\label{app:explicit-results}

\subsection{3PM waveform in the \texorpdfstring{$\alpha,\beta$}{alpha,beta} basis}
\label{app:3pm-classical}
\label{app:3pm-assembly}

The repository~\cite{github_repo} gives the rational coefficients
$\mathcal R^{(m)}_{w,j;r,s}$ of the powers of $\pi$ and $L$ in
Eq.~\eqref{eq:3pm-weight-decomposition},
\begin{equation}\label{eq:3pm-ancillary-assembly}
 R^{(m)}_{w,j}
 =\sum_{\substack{r,s\geq0,\;rs=0\\ r+s\leq\min(2,3-w)}}
 \pi^r L^s\,\mathcal R^{(m)}_{w,j;r,s}(x,t).
\end{equation}
Each $\mathcal B_{w,j}$ is a linear combination of products
$\mathcal G_{\mathbf a}\mathcal H_{\mathbf b}$ in the notation
of Eq.~\eqref{eq:fiber-GPLs}. The coefficients depend on the
choice of branches.
For the retarded solution we take the finite parts in $\log\alpha$
and $\log(1+\beta)$ at $(\alpha,\beta)=(0,-1)$ using
\begin{align}
 \log(ix)&=\tfrac12\bigl(\log(1+\beta)-\log 2+i\pi\bigr)+o(1),\\
 \log\bigl(1-t/(ix)\bigr)&=\log\alpha+\log 2+i\pi+o(1),\\
 \log(1-k)&=\log(1+\beta)-\log 2+o(1).
\end{align}
These finite parts and the change of base point in
Eq.~\eqref{eq:beta-connection} fix the constants below.
All GPLs evaluated at $1$ in the following expressions converge.

\begingroup
\allowdisplaybreaks[4]
\setlength{\jot}{2pt}
Two of the weight-two functions are quadratic in the logarithms
$\ell_2$ and $\ell_3$,
\begin{equation}
 \mathcal B_{2,4}=\tfrac12\ell_2^2+2\ell_3^2,\qquad
 \mathcal B_{2,6}=\ell_2\ell_3.
\end{equation}
Equation~\eqref{eq:3pm-fiber-example} gives $\mathcal B_{2,19}$.
The remaining functions are
\begin{align}
 \mathcal B_{2,1}=&4\mathcal G_{1,0} -5\mathcal G_{1,1} -\mathcal G_{1,-1} -4\mathcal G_{1,-\beta} -2\mathcal G_{-1,0} +3\mathcal G_{-1,1} +2\mathcal G_{-1,-1} -\mathcal G_{-1,\beta} +4\mathcal G_{-1,-\beta} +2\mathcal G_{\beta,0} \notag\\
 &-\mathcal G_{\beta,-1} +\mathcal G_{\beta,\beta} -8\mathcal G_{\beta,-\beta} -4\mathcal G_{-\beta,0} +8\mathcal G_{-\beta,-\beta} +\mathcal H_{0,0} -3\mathcal H_{0,1} +2\mathcal H_{0,-1} +\mathcal H_{1,0} -5\mathcal H_{1,-1} \notag\\
 &-4\mathcal H_{-1,0} +7\mathcal H_{-1,1} +\mathcal H_{-1,-1} +\log 2\bigl[6\mathcal G_{1} -5\mathcal G_{-1} +5\mathcal G_{\beta} -4\mathcal G_{-\beta} +3\mathcal H_{0} +5\mathcal H_{1} -8\mathcal H_{-1}\bigr] \notag\\
 &-i\pi\bigl[\mathcal G_{1} -2\mathcal G_{-1} +\mathcal G_{\beta} -\mathcal H_{0} +3\mathcal H_{-1}\bigr] +\tfrac{1}{2}\log^{2}2 +3i\pi\log 2 +\tfrac{2}{3}(i\pi)^{2} -\mathcal G_{1}\bigl[4\mathcal H_{0} -5\mathcal H_{1} \notag\\
 &+\mathcal H_{-1}\bigr] +\mathcal G_{-1}\bigl[3\mathcal H_{0} -4\mathcal H_{1} +\mathcal H_{-1}\bigr] -3\mathcal G_{\beta}\bigl[\mathcal H_{0} -\mathcal H_{1}\bigr] +4\mathcal G_{-\beta}\bigl[\mathcal H_{0} -\mathcal H_{1}\bigr]
\end{align}
\begin{align}
 \mathcal B_{2,2}=&4\mathcal G_{1,0} -5\mathcal G_{1,1} -\mathcal G_{1,-1} -4\mathcal G_{1,-\beta} +2\mathcal G_{-1,1} +2\mathcal G_{-1,-1} +\mathcal G_{\beta,1} -\mathcal G_{\beta,-1} -4\mathcal G_{\beta,-\beta} -4\mathcal G_{-\beta,0} \notag\\
 &+8\mathcal G_{-\beta,-\beta} -\mathcal H_{0,1} +\mathcal H_{0,-1} -2\mathcal H_{1,-1} -\mathcal H_{-1,1} +\mathcal H_{-1,-1} +2\log 2\bigl[3\mathcal G_{1} -2\mathcal G_{-1} +2\mathcal G_{\beta} \notag\\
 &-2\mathcal G_{-\beta} +\mathcal H_{1}\bigr] -i\pi\bigl[\mathcal G_{1} -\mathcal G_{-1} +\mathcal H_{1} -\mathcal H_{-1}\bigr] -2\log^{2}2 +\tfrac{1}{2}(i\pi)^{2} -\mathcal G_{1}\bigl[4\mathcal H_{0} -5\mathcal H_{1} +\mathcal H_{-1}\bigr] \notag\\
 &-\mathcal G_{\beta}\bigl[\mathcal H_{1} -\mathcal H_{-1}\bigr] +4\mathcal G_{-\beta}\bigl[\mathcal H_{0} -\mathcal H_{1}\bigr]
\end{align}
\begin{equation}
 \mathcal B_{2,3}=\ell_1\ell_2+4\ell_3^2-\mathcal B_{2,2}.
\end{equation}
\begin{align}
 \mathcal B_{2,5}=&\tfrac{1}{2}\bigl[8\mathcal G_{1,0} -12\mathcal G_{1,1} +\mathcal G_{1,-1} -\mathcal G_{1,\beta} -8\mathcal G_{1,-\beta} +9\mathcal G_{-1,1} -2\mathcal G_{-1,-1} +\mathcal G_{-1,\beta} -\mathcal G_{\beta,1} +\mathcal G_{\beta,-1} \notag\\
 &-8\mathcal G_{\beta,-\beta} -8\mathcal G_{-\beta,0} +16\mathcal G_{-\beta,-\beta} +3\mathcal H_{0,1} -3\mathcal H_{0,-1} -\mathcal H_{1,0} -10\mathcal H_{1,1} +7\mathcal H_{1,-1} +\mathcal H_{-1,0} \notag\\
 &-\mathcal H_{-1,1}\bigr] +\tfrac{1}{2}\log 2\bigl[11\mathcal G_{1} -7\mathcal G_{-1} +8\mathcal G_{\beta} -8\mathcal G_{-\beta} +3\mathcal H_{1} +\mathcal H_{-1}\bigr] -\tfrac{1}{2}i\pi\bigl[\mathcal G_{1} -\mathcal G_{\beta} +\mathcal H_{0} \notag\\
 &-2\mathcal H_{1} -\mathcal H_{-1}\bigr] -2\log^{2}2 -\tfrac{3}{2}i\pi\log 2 -\tfrac{1}{3}(i\pi)^{2} -\tfrac{9}{2}\mathcal G_{1}\bigl[\mathcal H_{0} -\mathcal H_{1}\bigr] +\tfrac{1}{2}\mathcal G_{-1}\bigl[\mathcal H_{0} -\mathcal H_{-1}\bigr] \notag\\
 &-\tfrac{1}{2}\mathcal G_{\beta}\bigl[\mathcal H_{1} -\mathcal H_{-1}\bigr] +4\mathcal G_{-\beta}\bigl[\mathcal H_{0} -\mathcal H_{1}\bigr]
\end{align}
\begin{align}
 \mathcal B_{2,7}=&\tfrac{1}{2}\bigl[\mathcal G_{0,1} -10\mathcal G_{1,0} +12\mathcal G_{1,1} -2\mathcal G_{1,\beta} +14\mathcal G_{1,-\beta} -2\mathcal G_{-1,0} -8\mathcal G_{-1,1} +2\mathcal G_{\beta,0} -2\mathcal G_{\beta,1} +10\mathcal G_{\beta,-\beta} \notag\\
 &+10\mathcal G_{-\beta,0} +2\mathcal G_{-\beta,1} +2\mathcal G_{-\beta,\beta} -24\mathcal G_{-\beta,-\beta} -\mathcal H_{0,1} -2\mathcal H_{1,0} +8\mathcal H_{1,1} +2\mathcal H_{1,-1} +2\mathcal H_{-1,0} \notag\\
 &-2\mathcal H_{-1,1}\bigr] -\tfrac{1}{2}\log 2\bigl[\mathcal G_{0} +12\mathcal G_{1} -8\mathcal G_{-1} +10\mathcal G_{\beta} -10\mathcal G_{-\beta} -\mathcal H_{0} +10\mathcal H_{1} -2\mathcal H_{-1}\bigr] -i\pi\bigl[\mathcal G_{-1} \notag\\
 &-\mathcal G_{-\beta} -\mathcal H_{-1}\bigr] +3\log^{2}2 -i\pi\log 2 +\tfrac{1}{12}(i\pi)^{2} +\mathcal G_{1}\bigl[6\mathcal H_{0} -5\mathcal H_{1} -\mathcal H_{-1}\bigr] -\mathcal G_{\beta}\bigl[\mathcal H_{0} -\mathcal H_{1}\bigr] \notag\\
 &-\mathcal G_{-\beta}\bigl[5\mathcal H_{0} -4\mathcal H_{1} -\mathcal H_{-1}\bigr]
\end{align}
\begin{align}
 \mathcal B_{2,8}=&-\mathcal G_{1,1} +\mathcal G_{1,-\beta} +\mathcal G_{-1,1} -\mathcal G_{-1,-\beta} -\mathcal H_{1,0} -\mathcal H_{1,1} +2\mathcal H_{1,-1} +\mathcal H_{-1,0} -\mathcal H_{-1,1} +\log 2\bigl[\mathcal G_{1} \notag\\
 &-\mathcal G_{-1} -\mathcal H_{1} +\mathcal H_{-1}\bigr] -i\pi\bigl[\mathcal G_{-1} -\mathcal G_{-\beta} -\mathcal H_{-1}\bigr] -i\pi\log 2 +\mathcal G_{1}\bigl[\mathcal H_{0} +\mathcal H_{1} -2\mathcal H_{-1}\bigr] \notag\\
 &-\mathcal G_{-1}\bigl[\mathcal H_{0} -\mathcal H_{1}\bigr] -2\mathcal G_{-\beta}\bigl[\mathcal H_{1} -\mathcal H_{-1}\bigr]
\end{align}
\begin{align}
 \mathcal B_{2,9}=&\mathcal G_{0,1} -\mathcal G_{0,-1} +\mathcal G_{0,\beta} -4\mathcal G_{1,0} +4\mathcal G_{1,1} +\mathcal G_{1,-1} -\mathcal G_{1,\beta} +5\mathcal G_{1,-\beta} +\mathcal G_{-1,0} -4\mathcal G_{-1,1} +\mathcal G_{-1,-\beta} \notag\\
 &-\mathcal G_{\beta,0} -\mathcal G_{\beta,1} +4\mathcal G_{\beta,-\beta} +4\mathcal G_{-\beta,0} -8\mathcal G_{-\beta,-\beta} +\mathcal H_{0,-1} +4\mathcal H_{1,1} -\mathcal H_{1,-1} -2\mathcal H_{-1,0} -\log 2\bigl[\mathcal G_{0} \notag\\
 &+5\mathcal G_{1} -4\mathcal G_{-1} +4\mathcal G_{\beta} -4\mathcal G_{-\beta} -\mathcal H_{0} +3\mathcal H_{1}\bigr] +2i\pi\bigl[\mathcal G_{-1} -\mathcal H_{-1}\bigr] +2\log^{2}2 -\tfrac{1}{3}(i\pi)^{2} \notag\\
 &+4\mathcal G_{1}\bigl[\mathcal H_{0} -\mathcal H_{1}\bigr] +\mathcal G_{-1}\bigl[\mathcal H_{0} -\mathcal H_{1}\bigr] +\mathcal G_{\beta}\bigl[\mathcal H_{0} +\mathcal H_{1}\bigr] -4\mathcal G_{-\beta}\bigl[\mathcal H_{0} -\mathcal H_{1}\bigr]
\end{align}
\begin{align}
 \mathcal B_{2,10}=&2\bigl[\mathcal G_{0,1} -\mathcal G_{0,-1} -\mathcal G_{1,1} +\mathcal G_{1,-1} -\mathcal H_{0,1} +\mathcal H_{0,-1} +\mathcal H_{1,1} -\mathcal H_{1,-1}\bigr] -i\pi\bigl[\mathcal G_{0} -\mathcal G_{1} -\mathcal H_{0} +\mathcal H_{1}\bigr]
\end{align}
\begin{align}
 \mathcal B_{2,11}=&-4\mathcal G_{1,0} +4\mathcal G_{1,1} +\mathcal G_{1,-1} -\mathcal G_{1,\beta} +5\mathcal G_{1,-\beta} -4\mathcal G_{-1,1} +\mathcal G_{-1,-\beta} -\mathcal G_{\beta,1} +4\mathcal G_{\beta,-\beta} +4\mathcal G_{-\beta,0} \notag\\
 &-8\mathcal G_{-\beta,-\beta} +\mathcal H_{0,1} +4\mathcal H_{1,1} -\mathcal H_{1,-1} -\mathcal H_{-1,0} -\log 2\bigl[5\mathcal G_{1} -4\mathcal G_{-1} +4\mathcal G_{\beta} -4\mathcal G_{-\beta} +3\mathcal H_{1}\bigr] \notag\\
 &+i\pi\bigl[\mathcal G_{-1} -\mathcal H_{-1}\bigr] +2\log^{2}2 +4\mathcal G_{1}\bigl[\mathcal H_{0} -\mathcal H_{1}\bigr] +\mathcal G_{-1}\bigl[\mathcal H_{0} -\mathcal H_{1}\bigr] +\mathcal G_{\beta}\mathcal H_{1} -4\mathcal G_{-\beta}\bigl[\mathcal H_{0} \notag\\
 &-\mathcal H_{1}\bigr]
\end{align}
\begin{align}
 \mathcal B_{2,12}=&-2\bigl[\mathcal G_{1,1} -\mathcal G_{1,-1} -\mathcal H_{1,1} +\mathcal H_{1,-1}\bigr] +i\pi\bigl[\mathcal G_{1} -\mathcal H_{1}\bigr]
\end{align}
\begin{align}
 \mathcal B_{2,13}=&\tfrac{1}{2}\bigl[8\mathcal G_{1,0} -11\mathcal G_{1,1} -9\mathcal G_{1,-\beta} +7\mathcal G_{-1,1} +\mathcal G_{-1,-\beta} -8\mathcal G_{\beta,-\beta} -8\mathcal G_{-\beta,0} +16\mathcal G_{-\beta,-\beta} +\mathcal H_{1,0} \notag\\
 &-7\mathcal H_{1,1} -\mathcal H_{-1,0} +3\mathcal H_{-1,1}\bigr] +\tfrac{1}{2}\log 2\bigl[11\mathcal G_{1} -7\mathcal G_{-1} +8\mathcal G_{\beta} -8\mathcal G_{-\beta} +7\mathcal H_{1} -3\mathcal H_{-1}\bigr] \notag\\
 &-\tfrac{1}{2}i\pi\bigl[\mathcal G_{1} -\mathcal G_{-1} -\mathcal H_{1} +\mathcal H_{-1}\bigr] -2\log^{2}2 -\tfrac{9}{2}\mathcal G_{1}\bigl[\mathcal H_{0} -\mathcal H_{1}\bigr] +\tfrac{1}{2}\mathcal G_{-1}\bigl[\mathcal H_{0} -\mathcal H_{1}\bigr] +4\mathcal G_{-\beta}\bigl[\mathcal H_{0} \notag\\
 &-\mathcal H_{1}\bigr]
\end{align}
\begin{align}
 \mathcal B_{2,14}=&3\mathcal G_{1,0} -5\mathcal G_{1,1} -4\mathcal G_{1,-\beta} +\mathcal G_{-1,0} +3\mathcal G_{-1,1} -4\mathcal G_{\beta,-\beta} -4\mathcal G_{-\beta,0} +8\mathcal G_{-\beta,-\beta} +\mathcal H_{1,0} -3\mathcal H_{1,1} \notag\\
 &-\mathcal H_{-1,0} +\mathcal H_{-1,1} +\log 2\bigl[5\mathcal G_{1} -3\mathcal G_{-1} +4\mathcal G_{\beta} -4\mathcal G_{-\beta} +3\mathcal H_{1} -\mathcal H_{-1}\bigr] -i\pi\bigl[\mathcal G_{1} -\mathcal G_{-1} -\mathcal H_{1} \notag\\
 &+\mathcal H_{-1}\bigr] -2\log^{2}2 -4\mathcal G_{1}\bigl[\mathcal H_{0} -\mathcal H_{1}\bigr] +4\mathcal G_{-\beta}\bigl[\mathcal H_{0} -\mathcal H_{1}\bigr]
\end{align}
\begin{align}
 \mathcal B_{2,15}=&4\mathcal G_{1,0} -5\mathcal G_{1,1} -4\mathcal G_{1,-\beta} +3\mathcal G_{-1,1} -4\mathcal G_{\beta,-\beta} -4\mathcal G_{-\beta,0} +8\mathcal G_{-\beta,-\beta} -3\mathcal H_{1,1} +\mathcal H_{-1,1} \notag\\
 &+\log 2\bigl[5\mathcal G_{1} -3\mathcal G_{-1} +4\mathcal G_{\beta} -4\mathcal G_{-\beta} +3\mathcal H_{1} -\mathcal H_{-1}\bigr] -2\log^{2}2 -4\mathcal G_{1}\bigl[\mathcal H_{0} -\mathcal H_{1}\bigr] \notag\\
 &+4\mathcal G_{-\beta}\bigl[\mathcal H_{0} -\mathcal H_{1}\bigr]
\end{align}
\begin{align}
 \mathcal B_{2,16}=&-\tfrac{1}{2}\bigl[\mathcal G_{0,1} -2\mathcal G_{-1,0} +2\mathcal G_{\beta,0} -\mathcal H_{0,1} +2\mathcal H_{-1,0}\bigr] +\tfrac{1}{2}\log 2\bigl[\mathcal G_{0} +\mathcal H_{0}\bigr] +i\pi\bigl[\mathcal G_{-1} -\mathcal G_{-\beta} -\mathcal H_{-1}\bigr] \notag\\
 &+i\pi\log 2 -\tfrac{1}{6}(i\pi)^{2} +\mathcal G_{\beta}\mathcal H_{0} -\mathcal G_{-\beta}\mathcal H_{0}
\end{align}
\begin{align}
 \mathcal B_{2,17}=&-\mathcal G_{0,1} +\mathcal G_{0,-\beta} +\mathcal G_{-1,0} -\mathcal G_{\beta,0} +\mathcal H_{0,1} -\mathcal H_{-1,0} +i\pi\bigl[\mathcal G_{-1} -\mathcal H_{-1}\bigr] -\tfrac{1}{12}(i\pi)^{2} +\mathcal G_{\beta}\mathcal H_{0}
\end{align}
\begin{align}
 \mathcal B_{2,18}=&\mathcal G_{0,0} -\mathcal G_{1,0} -\mathcal H_{0,0} +\mathcal H_{1,0} +i\pi\bigl[\mathcal G_{0} -\mathcal G_{1} -\mathcal H_{0} +\mathcal H_{1}\bigr]
\end{align}

At weight three, $\mathcal B_{3,3}$ is cubic in the same
logarithms $\ell_2$ and $\ell_3$,
\begin{equation}
 \mathcal B_{3,3}=\tfrac16\ell_2^3+2\ell_2\ell_3^2 .
\end{equation}
Equation~\eqref{eq:3pm-fiber-example} gives $\mathcal B_{3,7}$.
The remaining five functions are
\begin{align}
 \mathcal B_{3,1}=&-2\mathcal G_{1,0,1} +2\mathcal G_{1,0,-1} +2\mathcal G_{1,1,0} -12\mathcal G_{1,1,1} +11\mathcal G_{1,1,-1} +\mathcal G_{1,1,\beta} -4\mathcal G_{1,1,-\beta} -2\mathcal G_{1,-1,0} \notag\\
 &+15\mathcal G_{1,-1,1} -13\mathcal G_{1,-1,-1} +2\mathcal G_{1,-1,-\beta} +2\mathcal G_{1,\beta,0} +3\mathcal G_{1,\beta,1} -2\mathcal G_{1,\beta,-1} +\mathcal G_{1,\beta,\beta} -6\mathcal G_{1,\beta,-\beta} \notag\\
 &-2\mathcal G_{1,-\beta,0} -2\mathcal G_{1,-\beta,1} -2\mathcal G_{1,-\beta,\beta} +8\mathcal G_{1,-\beta,-\beta} -2\mathcal G_{-1,0,1} +2\mathcal G_{-1,0,-1} -6\mathcal G_{-1,1,0} +11\mathcal G_{-1,1,1} \notag\\
 &-7\mathcal G_{-1,1,-1} +2\mathcal G_{-1,1,\beta} +6\mathcal G_{-1,1,-\beta} +6\mathcal G_{-1,-1,0} -9\mathcal G_{-1,-1,1} +4\mathcal G_{-1,-1,-1} -3\mathcal G_{-1,-1,\beta} \notag\\
 &-4\mathcal G_{-1,-1,-\beta} -2\mathcal G_{-1,\beta,0} -\mathcal G_{-1,\beta,-1} -\mathcal G_{-1,\beta,\beta} +6\mathcal G_{-1,\beta,-\beta} +2\mathcal G_{-1,-\beta,0} +2\mathcal G_{-1,-\beta,1} \notag\\
 &+2\mathcal G_{-1,-\beta,\beta} -8\mathcal G_{-1,-\beta,-\beta} +\mathcal G_{\beta,1,1} +\mathcal G_{\beta,1,\beta} -2\mathcal G_{\beta,1,-\beta} +2\mathcal G_{\beta,-1,1} -3\mathcal G_{\beta,-1,-1} -\mathcal G_{\beta,-1,\beta} \notag\\
 &+2\mathcal G_{\beta,-1,-\beta} +\mathcal G_{\beta,\beta,1} -\mathcal G_{\beta,\beta,-1} +4\mathcal G_{-\beta,0,1} -4\mathcal G_{-\beta,0,-1} -4\mathcal G_{-\beta,1,0} -4\mathcal G_{-\beta,1,1} +4\mathcal G_{-\beta,1,-1} \notag\\
 &+8\mathcal G_{-\beta,1,-\beta} +4\mathcal G_{-\beta,-1,0} -8\mathcal G_{-\beta,-1,-\beta} -4\mathcal G_{-\beta,\beta,1} +4\mathcal G_{-\beta,\beta,-1} -\mathcal H_{0,0,1} +\mathcal H_{0,0,-1} -3\mathcal H_{0,1,0} \notag\\
 &+5\mathcal H_{0,1,1} +2\mathcal H_{0,1,-1} +3\mathcal H_{0,-1,0} -8\mathcal H_{0,-1,1} +\mathcal H_{0,-1,-1} -\mathcal H_{1,0,0} +\mathcal H_{1,0,1} +3\mathcal H_{1,1,0} \notag\\
 &+4\mathcal H_{1,1,1} -13\mathcal H_{1,1,-1} -2\mathcal H_{1,-1,0} -3\mathcal H_{1,-1,1} +11\mathcal H_{1,-1,-1} +\mathcal H_{-1,0,0} -\mathcal H_{-1,0,-1} -9\mathcal H_{-1,1,1} \notag\\
 &+11\mathcal H_{-1,1,-1} -\mathcal H_{-1,-1,0} +11\mathcal H_{-1,-1,1} -12\mathcal H_{-1,-1,-1} -6G(0,1,1;1) +24G(0,1,-1;1) \notag\\
 &+12G(0,-1,1;1) +18G(0,-1,-1;1) +6G(-1,0,1;1) +6G(-1,0,-1;1) \notag\\
 &-10G(-1,1,-1;1) -4G(-1,-1,1;1) +\log 2\bigl[\mathcal G_{1,1} -2\mathcal G_{1,-1} +3\mathcal G_{1,\beta} -2\mathcal G_{1,-\beta} -4\mathcal G_{-1,1} \notag\\
 &+5\mathcal G_{-1,-1} -3\mathcal G_{-1,\beta} +2\mathcal G_{-1,-\beta} -\mathcal G_{\beta,1} +\mathcal G_{\beta,-1} -7\mathcal H_{0,1} +7\mathcal H_{0,-1} -\mathcal H_{1,0} +9\mathcal H_{1,1} -8\mathcal H_{1,-1} \notag\\
 &+\mathcal H_{-1,0} -2\mathcal H_{-1,1} +\mathcal H_{-1,-1}\bigr] +\tfrac{1}{2}i\pi\bigl[2\mathcal G_{1,0} +12\mathcal G_{1,1} -13\mathcal G_{1,-1} +\mathcal G_{1,\beta} -4\mathcal G_{1,-\beta} +2\mathcal G_{-1,0} \notag\\
 &-5\mathcal G_{-1,1} +2\mathcal G_{-1,-1} -\mathcal G_{-1,\beta} +\mathcal G_{\beta,1} -\mathcal G_{\beta,-1} -4\mathcal G_{\beta,-\beta} -4\mathcal G_{-\beta,0} +4\mathcal G_{-\beta,1} -8\mathcal G_{-\beta,-1} \notag\\
 &-4\mathcal G_{-\beta,\beta} +16\mathcal G_{-\beta,-\beta} -5\mathcal H_{0,1} +9\mathcal H_{0,-1} +\mathcal H_{1,0} -6\mathcal H_{1,1} +3\mathcal H_{1,-1} -\mathcal H_{-1,0} +11\mathcal H_{-1,1} \notag\\
 &-12\mathcal H_{-1,-1}\bigr] -\zeta_3 +\tfrac{1}{2}\log^{2}2\bigl[\mathcal G_{1} -\mathcal G_{-1} -\mathcal H_{1} +\mathcal H_{-1}\bigr] +\tfrac{1}{2}i\pi\log 2\bigl[\mathcal G_{1} +3\mathcal G_{-1} +4\mathcal G_{\beta} -4\mathcal G_{-\beta} \notag\\
 &-4\mathcal H_{0} +3\mathcal H_{1} +\mathcal H_{-1}\bigr] -\tfrac{1}{6}(i\pi)^{2}\bigl[7\mathcal G_{1} -7\mathcal G_{-1} +4\mathcal G_{-\beta} -7\mathcal H_{1} +7\mathcal H_{-1}\bigr] +\tfrac{7}{3}\log^{3}2 \notag\\
 &-2i\pi\log^{2}2 -2(i\pi)^{2}\log 2 +\tfrac{1}{6}(i\pi)^{3} +\tfrac{1}{2}\mathcal G_{1}\bigl[2\mathcal H_{0,0} +2\mathcal H_{0,1} -4\mathcal H_{0,-1} -2\mathcal H_{1,0} +6\mathcal H_{1,1} \notag\\
 &-8\mathcal H_{-1,1} +4\mathcal H_{-1,-1} +2\log 2\mathcal H_{0} -3i\pi\mathcal H_{0} -6\log 2\mathcal H_{1} -3i\pi\mathcal H_{1} +4\log 2\mathcal H_{-1} +6i\pi\mathcal H_{-1}\bigr] \notag\\
 &-\tfrac{1}{2}\mathcal G_{-1}\bigl[2\mathcal H_{0,0} -2\mathcal H_{0,-1} -8\mathcal H_{1,1} +4\mathcal H_{1,-1} -2\mathcal H_{-1,0} +8\mathcal H_{-1,1} -2\mathcal H_{-1,-1} +2\log 2\mathcal H_{0} \notag\\
 &+i\pi\mathcal H_{0} +4\log 2\mathcal H_{1} +4i\pi\mathcal H_{1} -6\log 2\mathcal H_{-1} -5i\pi\mathcal H_{-1}\bigr] -\tfrac{1}{2}\mathcal G_{\beta}\bigl[2\mathcal H_{0,1} -2\mathcal H_{0,-1} -2\mathcal H_{1,0} \notag\\
 &-2\mathcal H_{1,1} +4\mathcal H_{1,-1} +2\mathcal H_{-1,0} -2\mathcal H_{-1,-1} -2\log 2\mathcal H_{1} +i\pi\mathcal H_{1} +2\log 2\mathcal H_{-1} -i\pi\mathcal H_{-1}\bigr] \notag\\
 &-2\mathcal G_{-\beta}\bigl[2\mathcal H_{0,1} -2\mathcal H_{0,-1} +4\mathcal H_{1,1} -2\mathcal H_{1,-1} -4\mathcal H_{-1,1} +2\mathcal H_{-1,-1} -2i\pi\mathcal H_{0} -2\log 2\mathcal H_{1} \notag\\
 &-2i\pi\mathcal H_{1} +2\log 2\mathcal H_{-1} +3i\pi\mathcal H_{-1}\bigr] -\mathcal H_{0}\bigl[3\mathcal G_{1,1} -2\mathcal G_{1,-1} +3\mathcal G_{1,\beta} -4\mathcal G_{1,-\beta} -8\mathcal G_{-1,1} \notag\\
 &+7\mathcal G_{-1,-1} -3\mathcal G_{-1,\beta} +4\mathcal G_{-1,-\beta} +\mathcal G_{\beta,1} -\mathcal G_{\beta,-1} -8\mathcal G_{-\beta,1} +8\mathcal G_{-\beta,-1}\bigr] +\mathcal H_{1}\bigl[\mathcal G_{1,1} -2\mathcal G_{1,-1} \notag\\
 &-3\mathcal G_{1,\beta} +4\mathcal G_{1,-\beta} -4\mathcal G_{-1,1} +4\mathcal G_{-1,-1} -\mathcal G_{\beta,1} -2\mathcal G_{\beta,-1} -\mathcal G_{\beta,\beta} +4\mathcal G_{\beta,-\beta} +8\mathcal G_{-\beta,-1} +8\mathcal G_{-\beta,\beta} \notag\\
 &-16\mathcal G_{-\beta,-\beta}\bigr] +\mathcal H_{-1}\bigl[2\mathcal G_{1,1} +4\mathcal G_{1,\beta} -6\mathcal G_{1,-\beta} -4\mathcal G_{-1,1} +3\mathcal G_{-1,-1} -\mathcal G_{-1,\beta} +2\mathcal G_{-1,-\beta} +2\mathcal G_{\beta,1} \notag\\
 &+\mathcal G_{\beta,-1} +\mathcal G_{\beta,\beta} -4\mathcal G_{\beta,-\beta} -8\mathcal G_{-\beta,1} -8\mathcal G_{-\beta,\beta} +16\mathcal G_{-\beta,-\beta}\bigr]
\end{align}
\begin{align}
 \mathcal B_{3,2}=&2\mathcal G_{1,1,0} -\mathcal G_{1,1,-1} -\mathcal G_{1,1,\beta} -2\mathcal G_{1,1,-\beta} -2\mathcal G_{1,-1,0} +\mathcal G_{1,-1,-1} +\mathcal G_{1,-1,\beta} +2\mathcal G_{1,-1,-\beta} -2\mathcal G_{-1,1,0} \notag\\
 &-3\mathcal G_{-1,1,1} +4\mathcal G_{-1,1,-1} +\mathcal G_{-1,1,\beta} +2\mathcal G_{-1,1,-\beta} +2\mathcal G_{-1,-1,0} +3\mathcal G_{-1,-1,1} -4\mathcal G_{-1,-1,-1} \notag\\
 &-\mathcal G_{-1,-1,\beta} -2\mathcal G_{-1,-1,-\beta} -\mathcal G_{\beta,1,1} +\mathcal G_{\beta,1,-1} +\mathcal G_{\beta,-1,1} -\mathcal G_{\beta,-1,-1} +\mathcal H_{0,1,1} -\mathcal H_{0,1,-1} \notag\\
 &-\mathcal H_{0,-1,1} +\mathcal H_{0,-1,-1} +\mathcal H_{1,1,0} -4\mathcal H_{1,1,1} +\mathcal H_{1,1,-1} -\mathcal H_{1,-1,0} +4\mathcal H_{1,-1,1} -\mathcal H_{1,-1,-1} \notag\\
 &-\mathcal H_{-1,1,0} +3\mathcal H_{-1,1,1} +\mathcal H_{-1,-1,0} -3\mathcal H_{-1,-1,1} -4G(0,1,1;1) +5G(0,1,-1;1) \notag\\
 &+5G(0,-1,1;1) -2G(0,-1,-1;1) +3G(-1,0,1;1) +4G(-1,1,1;1) \notag\\
 &-4G(-1,1,-1;1) -4G(-1,-1,1;1) +\log 2\bigl[\mathcal G_{1,1} -\mathcal G_{1,-1} -\mathcal G_{-1,1} +\mathcal G_{-1,-1} +3\mathcal H_{1,1} \notag\\
 &-3\mathcal H_{1,-1} -3\mathcal H_{-1,1} +3\mathcal H_{-1,-1}\bigr] -\tfrac{1}{2}i\pi\bigl[2\mathcal G_{1,1} -3\mathcal G_{1,-1} -\mathcal G_{1,\beta} +2\mathcal G_{1,-\beta} -5\mathcal G_{-1,1} +6\mathcal G_{-1,-1} \notag\\
 &+\mathcal G_{-1,\beta} -2\mathcal G_{-1,-\beta} -\mathcal G_{\beta,1} +\mathcal G_{\beta,-1} +\mathcal H_{0,1} -\mathcal H_{0,-1} -\mathcal H_{1,0} -4\mathcal H_{1,1} +5\mathcal H_{1,-1} +\mathcal H_{-1,0} \notag\\
 &+3\mathcal H_{-1,1} -4\mathcal H_{-1,-1}\bigr] +\tfrac{5}{2}\zeta_3 -\tfrac{1}{2}i\pi\log 2\bigl[\mathcal G_{1} -\mathcal G_{-1} -\mathcal H_{1} +\mathcal H_{-1}\bigr] +\tfrac{1}{6}(i\pi)^{2}\bigl[\mathcal G_{1} -\mathcal G_{-1} \notag\\
 &-3\mathcal G_{-\beta} -\mathcal H_{1} +\mathcal H_{-1}\bigr] +\tfrac{2}{3}\log^{3}2 +\tfrac{1}{2}\mathcal G_{1}\bigl[2\mathcal H_{0,1} -2\mathcal H_{0,-1} +2\mathcal H_{1,1} -2\mathcal H_{1,-1} -4\mathcal H_{-1,1} \notag\\
 &+4\mathcal H_{-1,-1} -i\pi\mathcal H_{0} -i\pi\mathcal H_{1} +2i\pi\mathcal H_{-1}\bigr] -\tfrac{1}{2}\mathcal G_{-1}\bigl[2\mathcal H_{0,1} -2\mathcal H_{0,-1} -4\mathcal H_{1,1} +4\mathcal H_{1,-1} \notag\\
 &+2\mathcal H_{-1,1} -2\mathcal H_{-1,-1} -i\pi\mathcal H_{0} +2i\pi\mathcal H_{1} -i\pi\mathcal H_{-1}\bigr] +\tfrac{1}{2}\mathcal G_{\beta}\bigl[2\mathcal H_{1,1} -2\mathcal H_{1,-1} -2\mathcal H_{-1,1} \notag\\
 &+2\mathcal H_{-1,-1} -i\pi\mathcal H_{1} +i\pi\mathcal H_{-1}\bigr] -2\mathcal G_{-\beta}\bigl[2\mathcal H_{1,1} -2\mathcal H_{1,-1} -2\mathcal H_{-1,1} +2\mathcal H_{-1,-1} -i\pi\mathcal H_{1} \notag\\
 &+i\pi\mathcal H_{-1}\bigr] -3\mathcal H_{0}\bigl[\mathcal G_{1,1} -\mathcal G_{1,-1} -\mathcal G_{-1,1} +\mathcal G_{-1,-1}\bigr] +\mathcal H_{1}\bigl[\mathcal G_{1,1} -2\mathcal G_{1,-1} -\mathcal G_{1,\beta} +2\mathcal G_{1,-\beta} \notag\\
 &-\mathcal G_{-1,1} +2\mathcal G_{-1,-1} +\mathcal G_{-1,\beta} -2\mathcal G_{-1,-\beta}\bigr] +\mathcal H_{-1}\bigl[2\mathcal G_{1,1} -\mathcal G_{1,-1} +\mathcal G_{1,\beta} -2\mathcal G_{1,-\beta} -2\mathcal G_{-1,1} \notag\\
 &+\mathcal G_{-1,-1} -\mathcal G_{-1,\beta} +2\mathcal G_{-1,-\beta}\bigr]
\end{align}
\begin{align}
 \mathcal B_{3,4}=&\tfrac{1}{2}\bigl[\mathcal G_{1,0,0} -2\mathcal G_{1,0,1} -\mathcal G_{1,0,\beta} +2\mathcal G_{1,0,-\beta} +\mathcal G_{1,1,\beta} -\mathcal G_{1,1,-\beta} -\mathcal G_{1,-1,0} +2\mathcal G_{1,-1,1} -\mathcal G_{1,\beta,0} +\mathcal G_{1,\beta,1} \notag\\
 &+\mathcal G_{1,\beta,-\beta} +\mathcal G_{1,-\beta,0} +\mathcal G_{1,-\beta,1} +\mathcal G_{1,-\beta,\beta} -4\mathcal G_{1,-\beta,-\beta} +\mathcal G_{-1,0,0} -2\mathcal G_{-1,0,1} -\mathcal G_{-1,0,\beta} \notag\\
 &+2\mathcal G_{-1,0,-\beta} -\mathcal G_{-1,1,0} +\mathcal G_{-1,1,1} +\mathcal G_{-1,1,\beta} +\mathcal G_{-1,-1,1} -\mathcal G_{-1,-1,-\beta} -\mathcal G_{-1,\beta,0} +\mathcal G_{-1,\beta,1} \notag\\
 &+\mathcal G_{-1,\beta,-\beta} +\mathcal G_{-1,-\beta,0} +\mathcal G_{-1,-\beta,1} +\mathcal G_{-1,-\beta,\beta} -4\mathcal G_{-1,-\beta,-\beta} -\mathcal G_{\beta,1,0} +\mathcal G_{\beta,1,1} +\mathcal G_{\beta,1,-\beta} \notag\\
 &-\mathcal G_{\beta,-1,0} +\mathcal G_{\beta,-1,1} +\mathcal G_{\beta,-1,-\beta} +2\mathcal G_{\beta,\beta,-\beta} +2\mathcal G_{\beta,-\beta,0} +2\mathcal G_{\beta,-\beta,1} +2\mathcal G_{\beta,-\beta,\beta} -8\mathcal G_{\beta,-\beta,-\beta} \notag\\
 &-2\mathcal G_{-\beta,0,0} +4\mathcal G_{-\beta,0,1} +2\mathcal G_{-\beta,0,\beta} -4\mathcal G_{-\beta,0,-\beta} +2\mathcal G_{-\beta,1,0} -2\mathcal G_{-\beta,1,1} +2\mathcal G_{-\beta,1,\beta} -4\mathcal G_{-\beta,1,-\beta} \notag\\
 &+2\mathcal G_{-\beta,-1,0} -4\mathcal G_{-\beta,-1,-\beta} +6\mathcal G_{-\beta,\beta,0} +2\mathcal G_{-\beta,\beta,1} +2\mathcal G_{-\beta,\beta,\beta} -16\mathcal G_{-\beta,\beta,-\beta} -8\mathcal G_{-\beta,-\beta,0} \notag\\
 &-8\mathcal G_{-\beta,-\beta,1} -8\mathcal G_{-\beta,-\beta,\beta} +32\mathcal G_{-\beta,-\beta,-\beta} -\mathcal H_{0,1,1} +2\mathcal H_{0,-1,0} -3\mathcal H_{0,-1,1} -\mathcal H_{1,-1,0} \notag\\
 &+2\mathcal H_{1,-1,1} +\mathcal H_{-1,1,1} -\mathcal H_{-1,-1,0} +\mathcal H_{-1,-1,1}\bigr] +G(0,1,1;1) -\tfrac{9}{4}G(0,1,-1;1) \notag\\
 &-\tfrac{17}{4}G(0,-1,1;1) +2G(0,-1,-1;1) -\tfrac{25}{4}G(-1,0,1;1) -\tfrac{3}{2}G(-1,0,-1;1) \notag\\
 &-\tfrac{1}{2}G(-1,1,1;1) -G(-1,1,-1;1) -\tfrac{1}{2}G(-1,-1,1;1) +\tfrac{1}{2}\log 2\bigl[\mathcal G_{1,0} -2\mathcal G_{1,-1} -\mathcal G_{1,\beta} \notag\\
 &+\mathcal G_{1,-\beta} +\mathcal G_{-1,0} -\mathcal G_{-1,1} -\mathcal G_{-1,-1} -\mathcal G_{-1,\beta} +\mathcal G_{-1,-\beta} -\mathcal G_{\beta,1} -\mathcal G_{\beta,-1} -2\mathcal G_{\beta,\beta} +2\mathcal G_{\beta,-\beta} \notag\\
 &-2\mathcal G_{-\beta,0} +2\mathcal G_{-\beta,1} +10\mathcal G_{-\beta,\beta} -8\mathcal G_{-\beta,-\beta} -2\mathcal H_{0,0} +\mathcal H_{0,1} +3\mathcal H_{0,-1} +\mathcal H_{1,0} -2\mathcal H_{1,-1} \notag\\
 &+\mathcal H_{-1,0} -\mathcal H_{-1,1} -\mathcal H_{-1,-1}\bigr] +\tfrac{1}{4}i\pi\bigl[\mathcal G_{1,0} +\mathcal G_{1,1} -2\mathcal G_{1,-1} -\mathcal G_{1,-\beta} +\mathcal G_{-1,0} +\mathcal G_{-1,1} -2\mathcal G_{-1,-1} \notag\\
 &-\mathcal G_{-1,-\beta} -2\mathcal G_{\beta,-\beta} -2\mathcal G_{-\beta,0} +2\mathcal G_{-\beta,1} -4\mathcal G_{-\beta,-1} -2\mathcal G_{-\beta,\beta} +8\mathcal G_{-\beta,-\beta} -2\mathcal H_{0,1} +4\mathcal H_{0,-1} \notag\\
 &+\mathcal H_{1,1} -2\mathcal H_{1,-1} +\mathcal H_{-1,1} -2\mathcal H_{-1,-1}\bigr] -2\zeta_3 +\tfrac{1}{2}\log^{2}2\bigl[\mathcal G_{1} +\mathcal G_{-1} +2\mathcal G_{\beta} -3\mathcal G_{-\beta} -2\mathcal H_{0} \notag\\
 &+\mathcal H_{1} +\mathcal H_{-1}\bigr] +\tfrac{1}{4}i\pi\log 2\bigl[\mathcal G_{1} +\mathcal G_{-1} +2\mathcal G_{\beta} -2\mathcal G_{-\beta} -2\mathcal H_{0} +\mathcal H_{1} +\mathcal H_{-1}\bigr] +\tfrac{1}{24}(i\pi)^{2}\bigl[\mathcal G_{1} \notag\\
 &+\mathcal G_{-1} -2\mathcal G_{\beta} +3\mathcal G_{-\beta} +2\mathcal H_{0} -\mathcal H_{1} -\mathcal H_{-1}\bigr] -\tfrac{1}{6}\log^{3}2 -\tfrac{1}{2}i\pi\log^{2}2 +\tfrac{1}{2}(i\pi)^{2}\log 2 +\tfrac{1}{24}(i\pi)^{3} \notag\\
 &-\tfrac{1}{4}\mathcal G_{1}\bigl[2\mathcal H_{0,0} -2\mathcal H_{-1,0} +i\pi\mathcal H_{0} +i\pi\mathcal H_{1} -2i\pi\mathcal H_{-1}\bigr] -\tfrac{1}{4}\mathcal G_{-1}\bigl[2\mathcal H_{0,0} -2\mathcal H_{1,1} -2\mathcal H_{-1,0} \notag\\
 &+2\mathcal H_{-1,1} +i\pi\mathcal H_{0} +2\log 2\mathcal H_{1} +i\pi\mathcal H_{1} -2\log 2\mathcal H_{-1} -2i\pi\mathcal H_{-1}\bigr] -\tfrac{1}{2}\mathcal G_{\beta}\bigl[2\mathcal H_{0,1} -\mathcal H_{1,1} \notag\\
 &-\mathcal H_{-1,1} -2\log 2\mathcal H_{0} +\log 2\mathcal H_{1} +\log 2\mathcal H_{-1}\bigr] +\tfrac{1}{2}\mathcal G_{-\beta}\bigl[4\mathcal H_{0,0} -2\mathcal H_{0,1} -2\mathcal H_{1,1} -2\mathcal H_{-1,0} \notag\\
 &+2i\pi\mathcal H_{0} +2\log 2\mathcal H_{1} +i\pi\mathcal H_{1} -2i\pi\mathcal H_{-1}\bigr] +\tfrac{1}{2}\mathcal H_{0}\bigl[\mathcal G_{1,\beta} -2\mathcal G_{1,-\beta} +\mathcal G_{-1,1} -\mathcal G_{-1,-1} +\mathcal G_{-1,\beta} \notag\\
 &-2\mathcal G_{-1,-\beta} +\mathcal G_{\beta,1} +\mathcal G_{\beta,-1} -4\mathcal G_{\beta,-\beta} -2\mathcal G_{-\beta,1} -4\mathcal G_{-\beta,-1} -8\mathcal G_{-\beta,\beta} +16\mathcal G_{-\beta,-\beta}\bigr] -\tfrac{1}{2}\mathcal H_{1}\bigl[\mathcal G_{1,\beta} \notag\\
 &-\mathcal G_{1,-\beta} +\mathcal G_{-1,1} -\mathcal G_{-1,-1} +\mathcal G_{-1,\beta} -\mathcal G_{-1,-\beta} +\mathcal G_{\beta,1} +\mathcal G_{\beta,-1} -2\mathcal G_{\beta,-\beta} -2\mathcal G_{-\beta,1} -4\mathcal G_{-\beta,-1} \notag\\
 &-2\mathcal G_{-\beta,\beta} +8\mathcal G_{-\beta,-\beta}\bigr]
\end{align}
\begin{align}
 \mathcal B_{3,5}=&\mathcal G_{0,0,0} -\mathcal G_{0,0,1} -\mathcal G_{0,0,-1} -\mathcal G_{0,0,\beta} +2\mathcal G_{0,0,-\beta} +2\mathcal G_{0,1,0} -4\mathcal G_{0,1,1} +3\mathcal G_{0,1,-1} +\mathcal G_{0,1,\beta} -4\mathcal G_{0,1,-\beta} \notag\\
 &-2\mathcal G_{0,-1,0} +5\mathcal G_{0,-1,1} -2\mathcal G_{0,-1,-1} +\mathcal G_{0,-1,\beta} +\mathcal G_{0,\beta,0} +2\mathcal G_{0,\beta,1} +\mathcal G_{0,\beta,\beta} -6\mathcal G_{0,\beta,-\beta} -2\mathcal G_{0,-\beta,0} \notag\\
 &-2\mathcal G_{0,-\beta,1} -2\mathcal G_{0,-\beta,\beta} +8\mathcal G_{0,-\beta,-\beta} -\mathcal G_{\beta,0,0} +\mathcal G_{\beta,0,1} +\mathcal G_{\beta,0,-1} +\mathcal G_{\beta,0,\beta} -2\mathcal G_{\beta,0,-\beta} +\mathcal G_{\beta,\beta,0} \notag\\
 &-\mathcal H_{0,0,0} +\mathcal H_{0,1,0} +2\mathcal H_{0,1,1} -5\mathcal H_{0,1,-1} +\mathcal H_{0,-1,0} -3\mathcal H_{0,-1,1} +4\mathcal H_{0,-1,-1} -5G(0,1,1;1) \notag\\
 &-G(0,1,-1;1) +G(0,-1,1;1) -9G(0,-1,-1;1) -4G(-1,0,1;1) -4G(-1,0,-1;1) \notag\\
 &+\log 2\bigl[\mathcal G_{0,0} +\mathcal G_{0,1} -3\mathcal G_{0,-1} +3\mathcal G_{0,\beta} -2\mathcal G_{0,-\beta} -\mathcal G_{\beta,0} -\mathcal H_{0,0} +3\mathcal H_{0,1} -\mathcal H_{0,-1}\bigr] +2i\pi\bigl[\mathcal G_{0,1} \notag\\
 &-\mathcal G_{0,-1} -\mathcal H_{0,1} +\mathcal H_{0,-1}\bigr] +\tfrac{19}{4}\zeta_3 +\tfrac{1}{2}\log^{2}2\bigl[\mathcal G_{0} -\mathcal H_{0}\bigr] -\tfrac{1}{6}(i\pi)^{2}\bigl[\mathcal G_{0} +\mathcal G_{\beta} -2\mathcal H_{0}\bigr] \notag\\
 &+(i\pi)^{2}\log 2 +\mathcal G_{\beta}\bigl[\mathcal H_{0,0} -\mathcal H_{0,1} -\mathcal H_{0,-1} +\log 2\mathcal H_{0}\bigr] -\mathcal H_{0}\bigl[3\mathcal G_{0,1} -\mathcal G_{0,-1} +2\mathcal G_{0,\beta} -4\mathcal G_{0,-\beta} \notag\\
 &+\mathcal G_{\beta,\beta}\bigr] +\mathcal H_{1}\bigl[\mathcal G_{0,1} -\mathcal G_{0,\beta}\bigr] +\mathcal H_{-1}\bigl[2\mathcal G_{0,1} -\mathcal G_{0,-1} +\mathcal G_{0,\beta} -2\mathcal G_{0,-\beta}\bigr]
\end{align}
\begin{align}
 \mathcal B_{3,6}=&2\bigl[\mathcal G_{0,0,1} -\mathcal G_{0,0,-1} +2\mathcal G_{0,1,0} -3\mathcal G_{0,1,1} +2\mathcal G_{0,1,-1} -\mathcal G_{0,1,\beta} -2\mathcal G_{0,1,-\beta} -2\mathcal G_{0,-1,0} +2\mathcal G_{0,-1,1} \notag\\
 &-\mathcal G_{0,-1,-1} +\mathcal G_{0,-1,\beta} +2\mathcal G_{0,-1,-\beta} -\mathcal G_{\beta,0,1} +\mathcal G_{\beta,0,-1} +\mathcal H_{0,1,0} +\mathcal H_{0,1,1} -4\mathcal H_{0,1,-1} -\mathcal H_{0,-1,0} \notag\\
 &+3\mathcal H_{0,-1,-1}\bigr] +2G(0,1,-1;1) +10G(0,-1,1;1) -24G(0,-1,-1;1) +2G(-1,0,1;1) \notag\\
 &-8G(-1,0,-1;1) +2\log 2\bigl[\mathcal G_{0,1} -\mathcal G_{0,-1} +3\mathcal H_{0,1} -3\mathcal H_{0,-1}\bigr] -i\pi\bigl[\mathcal G_{0,0} -\mathcal G_{0,1} -\mathcal G_{0,-1} \notag\\
 &-\mathcal G_{0,\beta} +2\mathcal G_{0,-\beta} -\mathcal G_{\beta,0} -\mathcal H_{0,0} +\mathcal H_{0,1} +\mathcal H_{0,-1}\bigr] +14\zeta_3 -i\pi\log 2\bigl[\mathcal G_{0} -\mathcal H_{0}\bigr] -\tfrac{2}{3}(i\pi)^{2}\bigl[\mathcal G_{0} \notag\\
 &-\mathcal H_{0}\bigr] +(i\pi)^{2}\log 2 -\tfrac{1}{6}(i\pi)^{3} +\mathcal G_{\beta}\bigl[2\mathcal H_{0,1} -2\mathcal H_{0,-1} -i\pi\mathcal H_{0}\bigr] -6\mathcal H_{0}\bigl[\mathcal G_{0,1} -\mathcal G_{0,-1}\bigr] \notag\\
 &+2\mathcal H_{1}\bigl[\mathcal G_{0,1} -2\mathcal G_{0,-1} -\mathcal G_{0,\beta} +2\mathcal G_{0,-\beta}\bigr] +2\mathcal H_{-1}\bigl[2\mathcal G_{0,1} -\mathcal G_{0,-1} +\mathcal G_{0,\beta} -2\mathcal G_{0,-\beta}\bigr]
\end{align}
\endgroup

\subsection{Factorized remainder through 2PM}
\label{app:remainder}

To evaluate the nine weight-two functions $F_j$ in
Eq.~\eqref{eq:remainder-2pm}, we take the logarithms of
Eq.~\eqref{eq:explicit-logarithms} and the variables $\alpha,\beta$
at $(x,\widetilde t)$. Four of the $F_j$ involve only products of
logarithms,
\begingroup
\setlength{\jot}{2pt}
\begin{subequations}\label{eq:remainder-function-basis}
\begin{align}
 F_1=&\ell_4\Big[\ell_4-\tfrac12(\ell_5+\ell_6+\ell_7+\ell_8)\Big]
   -\tfrac18\Big[(\ell_5-\ell_8)^2+(\ell_6-\ell_7)^2
                  +\ell_2(\ell_5+\ell_6)\Big],\\
 F_5=&\ell_2(\ell_7-\ell_4),\qquad
 F_6=\ell_2(\ell_8-\ell_4),\qquad F_7=\ell_2^2 .
\end{align}
\end{subequations}
In terms of the GPLs of Eq.~\eqref{eq:fiber-GPLs}, the other five are
\begin{align}
 F_2=&\mathcal G_{0,0} -\tfrac{5}{2}\mathcal G_{0,1} -\tfrac{1}{2}\mathcal G_{0,-1} +2\mathcal G_{0,-\beta} -\tfrac{1}{2}\mathcal G_{1,0} +2\mathcal G_{1,1} -\tfrac{3}{2}\mathcal G_{1,-\beta} -\tfrac{1}{2}\mathcal G_{-1,0} +\mathcal G_{-1,1} -\tfrac{1}{2}\mathcal G_{-1,-\beta} \notag\\
 &-\tfrac{1}{2}\mathcal G_{-\beta,1} +\tfrac{1}{2}\mathcal G_{-\beta,-1} +\mathcal G_{0}\mathcal H_{0} -\tfrac{3}{2}\mathcal G_{0}\mathcal H_{1} +\tfrac{1}{2}\mathcal G_{0}\mathcal H_{-1} -\tfrac{1}{2}\mathcal G_{1}\mathcal H_{0} +\tfrac{1}{2}\mathcal G_{1}\mathcal H_{1} -\tfrac{1}{2}\mathcal G_{-1}\mathcal H_{0} +\tfrac{1}{2}\mathcal G_{-1}\mathcal H_{1} \notag\\
 &+\tfrac{1}{2}\mathcal G_{-\beta}\mathcal H_{1} -\tfrac{1}{2}\mathcal G_{-\beta}\mathcal H_{-1} -3\mathcal H_{0,0} +\tfrac{7}{2}\mathcal H_{0,1} -\tfrac{1}{2}\mathcal H_{0,-1} +\tfrac{5}{2}\mathcal H_{1,0} -3\mathcal H_{1,1} +\tfrac{1}{2}\mathcal H_{1,-1} +\tfrac{1}{2}\mathcal H_{-1,0} \notag\\
 &-\tfrac{1}{2}\mathcal H_{-1,1} +2i\pi\mathcal G_{0} +2\log 2\mathcal G_{0} -i\pi\mathcal G_{1} -\log 2\mathcal G_{1} -i\pi\mathcal G_{-1} -\log 2\mathcal G_{-1} -2i\pi\mathcal H_{0} -2\log 2\mathcal H_{0} \notag\\
 &+i\pi\mathcal H_{1} +\log 2\mathcal H_{1} +i\pi\mathcal H_{-1} +\log 2\mathcal H_{-1} -\tfrac{1}{6}\pi^2, \\
 F_3=&2\mathcal G_{1,1} -\tfrac{3}{2}\mathcal G_{1,-\beta} +\mathcal G_{-1,1} -\tfrac{1}{2}\mathcal G_{-1,-\beta} -\tfrac{1}{2}\mathcal G_{-\beta,1} +\tfrac{1}{2}\mathcal G_{-\beta,-1} -\tfrac{3}{2}\mathcal G_{1}\mathcal H_{0} +\tfrac{1}{2}\mathcal G_{1}\mathcal H_{1} -\tfrac{1}{2}\mathcal G_{-1}\mathcal H_{0} \notag\\
 &+\tfrac{1}{2}\mathcal G_{-1}\mathcal H_{1} +\tfrac{1}{2}\mathcal G_{-\beta}\mathcal H_{1} -\tfrac{1}{2}\mathcal G_{-\beta}\mathcal H_{-1} +\tfrac{1}{2}\mathcal H_{0,1} -\tfrac{1}{2}\mathcal H_{0,-1} +\tfrac{3}{2}\mathcal H_{1,0} -3\mathcal H_{1,1} +\tfrac{1}{2}\mathcal H_{1,-1} +\tfrac{1}{2}\mathcal H_{-1,0} \notag\\
 &-\tfrac{1}{2}\mathcal H_{-1,1} -\tfrac{3}{2}i\pi\mathcal G_{1} -\log 2\mathcal G_{1} -\tfrac{1}{2}i\pi\mathcal G_{-1} -\log 2\mathcal G_{-1} +\tfrac{3}{2}i\pi\mathcal H_{1} +\log 2\mathcal H_{1} +\tfrac{1}{2}i\pi\mathcal H_{-1} \notag\\
 &+\log 2\mathcal H_{-1}, \\
 F_4=&-\mathcal G_{1,1} +\mathcal G_{1,-1} +\mathcal G_{1,-\beta} -\mathcal G_{-1,-\beta} +\mathcal G_{-\beta,1} -\mathcal G_{-\beta,-1} +\mathcal G_{1}\mathcal H_{0} -\mathcal G_{1}\mathcal H_{-1} -\mathcal G_{-1}\mathcal H_{0} +\mathcal G_{-1}\mathcal H_{1} \notag\\
 &-\mathcal G_{-\beta}\mathcal H_{1} +\mathcal G_{-\beta}\mathcal H_{-1} -\mathcal H_{0,1} +\mathcal H_{0,-1} -\mathcal H_{1,0} +\mathcal H_{1,1} -\mathcal H_{1,-1} +\mathcal H_{-1,0} +i\pi\mathcal G_{1} -i\pi\mathcal G_{-1} \notag\\
 &-i\pi\mathcal H_{1} +i\pi\mathcal H_{-1}, \\
 F_8=&-\tfrac{1}{2}\mathcal G_{1,1} -\tfrac{1}{2}\mathcal G_{1,-\beta} +\tfrac{1}{2}\mathcal G_{-1,1} +\tfrac{1}{2}\mathcal G_{-1,-\beta} -\tfrac{1}{2}\mathcal G_{1}\mathcal H_{0} +\tfrac{1}{2}\mathcal G_{1}\mathcal H_{1} +\tfrac{1}{2}\mathcal G_{-1}\mathcal H_{0} -\tfrac{1}{2}\mathcal G_{-1}\mathcal H_{1} +\tfrac{1}{2}\mathcal H_{1,0} \notag\\
 &-\tfrac{1}{2}\mathcal H_{1,1} -\tfrac{1}{2}\mathcal H_{-1,0} +\tfrac{1}{2}\mathcal H_{-1,1} -\tfrac{1}{2}i\pi\mathcal G_{1} +\tfrac{1}{2}\log 2\mathcal G_{1} +\tfrac{1}{2}i\pi\mathcal G_{-1} -\tfrac{1}{2}\log 2\mathcal G_{-1} +\tfrac{1}{2}i\pi\mathcal H_{1} \notag\\
 &+\tfrac{1}{2}\log 2\mathcal H_{1} -\tfrac{1}{2}i\pi\mathcal H_{-1} -\tfrac{1}{2}\log 2\mathcal H_{-1}, \\
 F_9=&-\mathcal G_{1,0} +\mathcal G_{-1,0} +\mathcal H_{1,0} -\mathcal H_{-1,0} -i\pi\mathcal G_{1} +i\pi\mathcal G_{-1} +i\pi\mathcal H_{1} -i\pi\mathcal H_{-1}.
\end{align}
\endgroup

\subsubsection{Rational coefficients for the $(2,0)$ mode}

For $m=0$ we omit the superscript $(0)$, so $C_j$ multiplies $F_j$
in Eq.~\eqref{eq:remainder-2pm}. We factor out $N_1$ at 1PM and
$N_2$ at 2PM,
\begin{equation}
 N_1=-\frac{3(1+x^2)^3}{4x^5},\qquad
 N_2=-\frac{3(1+x^2)^3}{16x^8}.
\end{equation}
Bars denote complex conjugation for real $x$ and $\widetilde t$.

\begingroup
\small
\setlength{\jot}{2pt}
\allowdisplaybreaks[2]

At 1PM, $A_0$ is the rational term. The coefficients $A_1,\ldots,A_4$
multiply $\ell_2$, $\ell_4-\ell_7-\ell_8$, $\ell_5-\ell_8$ and
$\ell_6-\ell_7$, respectively.
\begin{align}
 \frac{A_0}{N_1}=&\frac{1}{768\widetilde t (1+\widetilde t^2) k^2(x^2+\widetilde t^2)^2(1+x^2\widetilde t^2)^2}\Big[ 3x^4(1+\widetilde t^{12})(125-52x^2+110x^4-52x^6+125x^8) \notag\\
 &+2\widetilde t^2x^2(1+\widetilde t^8) (373-397x^2+2263x^4-2174x^6+2263x^8-397x^{10}+373x^{12}) \notag\\
 &+\widetilde t^4(1+\widetilde t^4) (487-1832x^2+10301x^4-12348x^6+18304x^8\notag\\
 &\qquad -12348x^{10}+10301x^{12}-1832x^{14}+487x^{16}) \notag\\
 &-2\widetilde t^6 (249-2542x^2+4530x^4-12666x^6+13178x^8\notag\\
 &\qquad -12666x^{10}+4530x^{12}-2542x^{14}+249x^{16}) \Big], \\[2pt]
 \frac{A_1}{N_1}=&-\frac{\widetilde t}{2(1+\widetilde t^2) k^3} \big[\widetilde t^2(1+x^{10}) +x^2(1+x^6)(2-3\widetilde t^2) -2x^4(1+x^2)(3+\widetilde t^2)\big], \\
 \frac{A_2}{N_1}=&\frac{(1+\widetilde t^4)(1+x^4)+4\widetilde t^2x^2}{\widetilde t (1+\widetilde t^2)}, \\
 \frac{A_3}{N_1}=&-\frac{1}{512x \widetilde t^2(1+\widetilde t^2) k^3}\Big[ -ix^2(1+\widetilde t^6)(125-52x^2+110x^4-52x^6+125x^8) \notag\\
 &+128\widetilde t x(1-3x^2+10x^4-6x^6+9x^8-3x^{10}) \notag\\
 &+i\widetilde t^2(1+\widetilde t^2)(45-461x^2+351x^4+1410x^6+351x^8-461x^{10}+45x^{12}) \notag\\
 &+1024\widetilde t^3x^3k^3 \notag\\
 &+128\widetilde t^5x(3-9x^2+6x^4-10x^6+3x^8-x^{10})\Big], \\
 \frac{A_4}{N_1}=&\overline{A_3/N_1}.
\end{align}

At 2PM the rational term $B_0$ and the coefficients of the
logarithms in Eq.~\eqref{eq:remainder-2pm} are
\begin{align}
 \frac{B_0(x,\widetilde t)}{N_2}=&\frac{30264x^{14}-145825x^{12}+352421x^{10}-462190x^8+418690x^6-225149x^4+85105x^2-12996}{1260k^2(1+\widetilde t^2)} \notag\\*
 &-\frac{27421x^{10}-126573x^8+192602x^6-214658x^4+86297x^2-18849}{840(1+\widetilde t^2)^2} \notag\\
 &+\frac{575x^{10}-2815x^8+4742x^6-5630x^4+2539x^2-563}{36(1+\widetilde t^2)^3} \notag\\
 &+\frac{x^2(41903x^{10}-143059x^8+266582x^6-116822x^4-141781x^2+3577)}{26880(x^2+\widetilde t^2)} \notag\\
 &+\frac{x^4(2337x^{10}-12235x^8+77650x^6-243390x^4+195885x^2-20247)}{13440(x^2+\widetilde t^2)^2} \notag\\
 &-\frac{x^6(6257x^{10}-19105x^8+38210x^6-46330x^4+23165x^2-2197)}{3360(x^2+\widetilde t^2)^3} \notag\\
 &+\frac{112161x^{10}-1147813x^8+1334714x^6-935274x^4+368053x^2-641}{80640(1+x^2\widetilde t^2)} \notag\\
 &-\frac{79711x^{10}-766365x^8+1255310x^6-925810x^4+466995x^2-109841}{40320(1+x^2\widetilde t^2)^2} \notag\\
 &+\frac{8621x^{10}-79645x^8+159290x^6-134930x^4+67465x^2-20801}{10080(1+x^2\widetilde t^2)^3} \notag\\*
 &-\frac{7315x^{10}-5259x^8+5742x^6-3654x^4+5007x^2+65}{768}.
\end{align}
\begin{align}
 \frac{B_2(x,\widetilde t)}{N_2}=&\frac{x^2(61x^{10}-125x^8-270x^6+950x^4-895x^2+279)}{384(x^2+\widetilde t^2)} \notag\\
 &+\frac{x^4(89x^{10}-615x^8+1570x^6-1910x^4+1125x^2-259)}{192(x^2+\widetilde t^2)^2} +\frac{29x^6k^5}{48(x^2+\widetilde t^2)^3} \notag\\
 &-\frac{1}{210k^3(1+\widetilde t^2)}\bigl(1260x^{16}-7879x^{14}+19554x^{12}-26625x^{10}\notag\\
 &\qquad +11280x^8-2265x^6-6486x^4+5281x^2-840\bigr) \notag\\
 &+\frac{319x^{12}-5414x^{10}+16825x^8-6100x^6+2545x^4+1306x^2-521}{140k(1+\widetilde t^2)^2} \notag\\
 &-\frac{319x^{12}-4854x^{10}+14865x^8-6660x^6+3105x^4+186x^2-241}{210k(1+\widetilde t^2)^3} \notag\\
 &-\frac{837x^{10}-2685x^8-498x^6+1002x^4+125x^2-61}{384(1+x^2\widetilde t^2)} \notag\\
 &+\frac{777x^{10}-3375x^8+2622x^6+502x^4-615x^2+89}{192(1+x^2\widetilde t^2)^2} \notag\\
 &-\frac{29(3x^{10}-15x^8+18x^6-2x^4-5x^2+1)}{48(1+x^2\widetilde t^2)^3} \notag\\
 &+\frac{1}{13440k^3}\bigl(32037x^{16}-157362x^{14}+228882x^{12}-157742x^{10}\notag\\
 &\qquad -165960x^8+69058x^6-218698x^4+187038x^2-32293\bigr), \\[2pt]
 \frac{B_4(x,\widetilde t)}{N_2}=&\frac{x^2(61x^{10}-125x^8-270x^6+950x^4-895x^2+279)}{96} \left(\frac{1}{(x^2+\widetilde t^2)}-\frac{\widetilde t^2}{(1+x^2\widetilde t^2)}\right) \notag\\
 &+\frac{x^4(89x^{10}-615x^8+1570x^6-1910x^4+1125x^2-259)}{48} \left(\frac{1}{(x^2+\widetilde t^2)^2}-\frac{\widetilde t^4}{(1+x^2\widetilde t^2)^2}\right) \notag\\
 &+\frac{29x^6k^5}{12} \left(\frac{1}{(x^2+\widetilde t^2)^3}-\frac{\widetilde t^6}{(1+x^2\widetilde t^2)^3}\right) \notag\\
 &+\frac{2(12x^{10}-31x^8+63x^6-45x^4+37x^2-12)(1-\widetilde t^2)}{3(1+\widetilde t^2)} \notag\\
 &-\frac{(x^{10}-35x^8+82x^6-70x^4+29x^2-7)(1-\widetilde t^4)}{(1+\widetilde t^2)^2} \notag\\
 &+\frac{2(x^{10}-35x^8+82x^6-70x^4+29x^2-7)(1-\widetilde t^6)}{3(1+\widetilde t^2)^3}.
\end{align}
We express the coefficients $B_6$, $B_7$ and $B_8$ in terms of $B_5$.
\begin{align}
 \frac{B_5(x,\widetilde t)}{N_2}=&-\frac{ix(65x^{14}-4123x^{12}-859x^{10}+393x^8-6237x^6+5551x^4-8393x^2+1315)}{1536k^3\widetilde t} \notag\\
 &+\frac{29ix^3k^5}{192(\widetilde t -ix)^3} -\frac{ix(63x^{10}-305x^8+430x^6-90x^4-205x^2+107)}{384(\widetilde t -ix)} \notag\\
 &-\frac{x^2(x^{10}-90x^8+350x^6-520x^4+345x^2-86)}{192(\widetilde t -ix)^2} \notag\\
 &-\frac{i(107x^{10}-205x^8-90x^6+430x^4-305x^2+63)}{384(x \widetilde t -i)} \notag\\
 &+\frac{86x^{10}-345x^8+520x^6-350x^4+90x^2-1}{192(x \widetilde t -i)^2} \notag\\
 &-\frac{1}{13440k^3}\bigl(3179x^{16}-45954x^{14}+255194x^{12}-470874x^{10}\notag\\
 &\qquad +734400x^8-589734x^6+517414x^4-223614x^2+35029\bigr) \notag\\
 &-\frac{ix \widetilde t (2815x^{14}-4517x^{12}+9499x^{10}-3273x^8+3357x^6+3089x^4-247x^2+1565)}{1536k^3} \notag\\
 &-\frac{29ik^5}{192(x \widetilde t -i)^3} +\frac{4(6x^{10}+75x^8-150x^6+80x^4-40x^2+29)}{35(1+\widetilde t^2)^3} \notag\\
 &-\frac{2(53x^{10}+120x^8-380x^6+310x^4-225x^2+122)}{35(1+\widetilde t^2)^2} \notag\\
 &-\frac{2(35x^{10}-93x^8+384x^6-314x^4+373x^2-105)}{35(1+\widetilde t^2)} \notag\\
 &-\frac{ix \widetilde t (31x^8-94x^6+96x^4-34x^2+1)}{8(1+\widetilde t^2)} +\frac{4ix\widetilde t k^4}{(1+\widetilde t^2)^2}, \\[2pt]
 \frac{B_6(x,\widetilde t)}{N_2}=&\overline{\frac{B_5(x,\widetilde t)}{N_2}}, \\
 \frac{B_7(x,\widetilde t)}{N_2}=&-\frac{B_5(x,-\widetilde t)}{N_2} -\frac{2(12x^{10}-37x^8+87x^6-51x^4+49x^2-12)}{3(1+\widetilde t^2)} \notag\\
 &+\frac{x^{10}-41x^8+82x^6-58x^4+29x^2-13}{(1+\widetilde t^2)^2} \notag\\
 &-\frac{2(x^{10}-41x^8+82x^6-58x^4+29x^2-13)}{3(1+\widetilde t^2)^3} \notag\\
 &+\frac{23x^{10}-33x^8+92x^6-44x^4+69x^2-11}{6}, \\
 \frac{B_8(x,\widetilde t)}{N_2}=&\overline{\frac{B_7(x,\widetilde t)}{N_2}}.
\end{align}

The coefficients of the nine weight-two functions $F_j$ are
\begin{align}
 \frac{C_1}{N_2}=&-\frac{4}{(1+\widetilde t^2)^3} \big[(1-\widetilde t^6)(1-3x^2+4x^4-4x^6+3x^8-x^{10}) \notag\\
 &+\widetilde t^2(1-\widetilde t^2)(3-13x^2+24x^4-24x^6+13x^8 -3x^{10})\big], \\
 \frac{C_2}{N_2}=&-\frac{1}{128\widetilde t}\big[ 64\widetilde t (1-3x^2-2x^4-2x^6-3x^8+x^{10}) \notag\\
 &+ix(125-52x^2+110x^4-52x^6+125x^8)(1-\widetilde t^2)\big], \\
 \frac{C_3}{N_2}=&\overline{C_2/N_2}, \\
 \frac{C_4}{N_2}=&-\frac{1-6x^2+4x^4+14x^6+6x^8+14x^{10}+4x^{12}-6x^{14}+x^{16}}{k^3}, \\
 \frac{C_5}{N_2}=&-\frac{1}{256\widetilde t (1+\widetilde t^2)^3k^3}\Big[ 64\widetilde t (3+9\widetilde t^2-3\widetilde t^4-\widetilde t^6) \notag\\
 &-ix(125-427x^2-859x^4+461x^6-865x^8+423x^{10}-1281x^{12}+375x^{14}) (1+2\widetilde t^2-2\widetilde t^6-\widetilde t^8) \notag\\
 &-128x^2 \widetilde t (9+31\widetilde t^2-13\widetilde t^4-3\widetilde t^6) +128x^4\widetilde t (3+33\widetilde t^2-39\widetilde t^4-5\widetilde t^6) \notag\\
 &+128x^6\widetilde t (31+81\widetilde t^2+21\widetilde t^4+3\widetilde t^6) -512x^8\widetilde t (6+38\widetilde t^2-47\widetilde t^4-9\widetilde t^6) \notag\\
 &+128x^{10}\widetilde t (49+279\widetilde t^2-213\widetilde t^4-27\widetilde t^6) -1152x^{12}\widetilde t (3+17\widetilde t^2-23\widetilde t^4 -5\widetilde t^6) \notag\\
 &+384x^{14}\widetilde t (3+13\widetilde t^2-31\widetilde t^4-9\widetilde t^6) -192x^{16}\widetilde t (1+3\widetilde t^2-9\widetilde t^4-3\widetilde t^6)\Big], \\
 \frac{C_6}{N_2}=&\overline{C_5/N_2}, \\
 \frac{C_7}{N_2}=&-\frac{\widetilde t^2}{2(1+\widetilde t^2)^3k^3}\Big[ \widetilde t^2(1-3x^{16})(3+\widetilde t^2) +2x^2(1-3x^{12})(1-10\widetilde t^2-3\widetilde t^4) \notag\\
 &-4x^4(3-15\widetilde t^2-4\widetilde t^4) +2x^6(15-54\widetilde t^2-13\widetilde t^4) -2x^8(20-11\widetilde t^2+3\widetilde t^4) \notag\\
 &-2x^{10}(21-18\widetilde t^2+\widetilde t^4) +12x^{12}(3-9\widetilde t^2-2\widetilde t^4)\Big], \\
 \frac{C_8}{N_2}=&-\frac{2}{(1+\widetilde t^2)^3}\Big[(1-3x^2)(1+\widetilde t^2)^3 -2x^4(1+3\widetilde t^2-15\widetilde t^4-5\widetilde t^6) -2x^6(1-9\widetilde t^2+21\widetilde t^4+3\widetilde t^6) \notag\\
 &-x^8(3+17\widetilde t^2-35\widetilde t^4-9\widetilde t^6) +x^{10}(1+3\widetilde t^2-9\widetilde t^4-3\widetilde t^6)\Big], \\
 \frac{C_9}{N_2}=&\frac{1}{128\widetilde t (1+\widetilde t^2)^3k^3}\Big[64\widetilde t (1-6x^2)(1+\widetilde t^2)^3 \notag\\
 &-ix(125-427x^2-109x^4-101x^6-101x^8-109x^{10}-427x^{12}+125x^{14}) (1+2\widetilde t^2-2\widetilde t^6-\widetilde t^8) \notag\\
 &+512x^4\widetilde t (2+6\widetilde t^2+15\widetilde t^4+5\widetilde t^6) -128x^6\widetilde t (13+15\widetilde t^2+183\widetilde t^4+53\widetilde t^6) \notag\\
 &-128x^8\widetilde t (3+89\widetilde t^2-251\widetilde t^4-57\widetilde t^6) -128x^{10}\widetilde t (1-93\widetilde t^2+291\widetilde t^4+65\widetilde t^6) \notag\\
 &-512x^{12}\widetilde t (3+21\widetilde t^2-42\widetilde t^4-10\widetilde t^6) +128x^{14}\widetilde t (9+35\widetilde t^2-53\widetilde t^4 -15\widetilde t^6) \notag\\
 &-64x^{16}\widetilde t (3+9\widetilde t^2-15\widetilde t^4-5\widetilde t^6)\Big].
\end{align}
\endgroup
\clearpage

\section{The outgoing solution at 5PM and 6PM}
\label{sec:outgoing}

Substituting Eq.~\eqref{eq:normalized-branch-kernel} into the
strain integral~\eqref{eq:strain-source-integral}, we see that
$R^{\rm up}$ enters with the coefficient
$(C^{\rm trans}/\mathcal W_-)(B_{\rm in}/A_{\rm in})$.
The horizon boundary condition fixes the ratio $B_{\rm in}/A_{\rm in}$.
To extract it, define
$\mathcal W[f,g]=(f\partial_r g-g\partial_r f)/\Delta$.
Taking Wronskians in Eq.~\eqref{eq:regular-outgoing-decomposition}
gives $\mathcal W[R_-,R^{\rm in}]=B_{\rm in}\mathcal W_-$ and
$\mathcal W[R^{\rm in},R^{\rm up}]=A_{\rm in}\mathcal W_-$.
Dividing these equations and using Eq.~\eqref{eq:cipriani-connection},
we find
\begin{equation}
 \frac{B_{\rm in}}{A_{\rm in}}
 =-\frac{\beta_{\rm H}\,\mathcal W[R_-,R_+]}
              {\mathcal W_- -\beta_{\rm H}\,\mathcal W[R_+,R^{\rm up}]}.
\end{equation}
For the quadrupole this ratio starts at $X^5$, where $X=4iGM\omega$.
Thus the 5PM term requires only the flat-space outgoing solution
and the source on the straight-line orbit. To reach 6PM we need
one further order in $X$ at fixed $Y=2i\omega r$. We write
$R^{\rm up}=R^{\rm up}_0+X R^{\rm up}_1+\mathcal O(X^2)$
and fix the normalization by requiring
$R^{\rm up}\sim e^{Y/2}Y^3(-Y)^{X/2}/24$ at infinity.

At $X=0$ the outgoing and regular solutions satisfy
\begin{equation}\label{eq:outgoing-flat}
 R^{\rm up}_0=\frac{e^{Y/2}}{Y}\sum_{j=0}^4\frac{(-Y)^j}{j!},
 \qquad
 R_-(Y,0)=120\left(R^{\rm up}_0-\frac{e^{-Y/2}}{Y}\right).
\end{equation}
The second identity follows by integrating $\sigma^4e^{Y\sigma}$
in Eq.~\eqref{eq:euler-kummer}. It allows us to evaluate the 5PM
contribution in two ways. For a particle moving with constant
velocity $\bm v$, the time integral in the flat-space radiation
amplitude in the direction $\hat n$ gives
\begin{equation}
 \int_{-\infty}^{\infty}\dd t_{\rm p}\,
 e^{i\omega(1-\hat n\cdot\bm v)t_{\rm p}}
 =2\pi\delta\big(\omega(1-\hat n\cdot\bm v)\big).
\end{equation}
Since $v<1$, this has support only at $\omega=0$. The projection
onto the regular mode $R_-(Y,0)$ therefore vanishes at nonzero
frequency, and the factor $X^5$ removes the zero-frequency
contribution. In the 5PM source integral we may thus use either
$R^{\rm up}_0$ or $e^{-Y/2}/Y$.

In both representations the radial exponential combines with the
source and Fourier phases to give
$e^{i\omega(t_{\rm p}-u)}e^{\pm Y/2}=e^{-i\bar\omega A_\pm}$,
where $\bar\omega=b\omega$. The delays are the values of $A$ in
Eq.~\eqref{eq:phase} at $\sigma=1$ and $\sigma=0$, respectively,
\begin{equation}
 A_\pm=\frac{U}{\gamma v}-\frac{T_{\rm orb}}{v}\mp R_{\rm orb},\qquad
 A_+(xt)=0,\qquad A_-(t/x)=0.
\end{equation}
Indeed, $A_+=2R_{\rm orb}(\sigma_*-1)$ and $A_-=2R_{\rm orb}\sigma_*$, so
Eqs.~\eqref{eq:sigma-star} and~\eqref{eq:sigma-star-1} give the
unique positive root in each case.

At 5PM the remaining frequency dependence is polynomial in
$-i\bar\omega$. The Fourier integral of $e^{-i\bar\omega A_\pm}$
gives $\delta(A_\pm)$, and each power of $-i\bar\omega$ acts as
$\gamma v\partial_U$ since $\gamma v\partial_U A_\pm=1$.
Thus for any coefficient
$f(y)$ independent of $U$, the orbital integral reduces to
\begin{equation}
 \int_0^\infty\!\dd y\, f(y)\,\delta^{(j)}(A_\pm)
 =(\gamma v\partial_U)^j\frac{f(y_\pm)}{|A_\pm'(y_\pm)|},
 \qquad y_+=xt,\quad y_-=t/x .
\end{equation}
Here the prime denotes a derivative with respect to $y$.
Evaluating the first representation at $y=xt$ and the second at
$y=t/x$ gives the same rational function of $x$ and $t$.

At 6PM we include the first corrections to the orbit, the source,
the outgoing solution and the prefactor
$(C^{\rm trans}/\mathcal W_-)(B_{\rm in}/A_{\rm in})$.
Expanding Eq.~\eqref{eq:teuk} with
zero source to first order in $X$ gives
\begin{equation}
 \left(Y^2\partial_Y^2-2Y\partial_Y-\frac{Y^2}{4}-2Y-4\right)R^{\rm up}_1
 =\left(Y\partial_Y^2-\partial_Y+\frac{Y}{4}-1\right)R^{\rm up}_0 .
\end{equation}
We solve this equation by variation of parameters using
$R^{\rm up}_0$ and $e^{-Y/2}/Y$ as the two homogeneous solutions.
Imposing the outgoing boundary condition and the normalization
at infinity gives
\begin{equation}\label{eq:outgoing-first}
 R^{\rm up}_1=e^{Y/2}\left(\frac{1}{2Y^2}+\frac18-\frac{Y}{16}\right)
   +\frac12 R^{\rm up}_0\log(-Y)
   +\frac{e^{-Y/2}}{2Y} E_1(-Y).
\end{equation}
Here $E_1(-Y)=\int_1^\infty e^{Yz}\,\dd z/z$ for
$\operatorname{Im}\omega>0$.

The logarithm and the exponential integral extend the support of
the Fourier transform away from $y=xt$. To see this, write
$\log(-Y)=\log(2R_{\rm orb})+\log(-i\bar\omega+0)$.
The first term is independent of frequency. By
Eq.~\eqref{eq:fourier}, the second gives
$-\partial_\varepsilon K_\varepsilon(A_+)|_{\varepsilon=0}$,
which equals $-1/A_+$ for $A_+>0$ and vanishes for $A_+<0$.
For the exponential integral, we perform the Fourier transform
under the $z$ integral,
\begin{equation}\label{eq:outgoing-tail}
 \int\frac{\dd\bar\omega}{2\pi}\,e^{-i\bar\omega A_-} E_1(-Y)
 =\int_1^\infty\!\frac{\dd z}{z}\,\delta(A_--2R_{\rm orb}z)
 =\frac{\Theta(A_+)}{A_-}.
\end{equation}
The delta function fixes $z=A_-/(2R_{\rm orb})=\sigma_*(y)$. The lower
limit $z=1$ therefore requires $\sigma_*(y)\geq1$, or equivalently
$A_+\geq0$. By Eq.~\eqref{eq:sigma-star-1} both transforms have
support on $0<y\leq xt$.

Additional powers of $-i\bar\omega$ act as $\gamma v\partial_U$ on the
entire transform, including the step function. The derivatives
of the step function give terms at $y=xt$. In the interior
$0<y<xt$, both $-1/A_+$ and $1/A_-$ are rational in $y$, as
are the straight-line source factors multiplying them. We can
therefore integrate the tails by partial fractions. We keep the
regulator in Eq.~\eqref{eq:fourier} at $y=xt$ until we combine
the endpoint and tail terms. Their sum contains only rational
functions and single logarithms of the letters in
Eq.~\eqref{eq:alphabet_xt}.

\end{document}